\documentclass[11pt,a4paper]{article}
\usepackage{MySty}
\let\originaltableofcontents\tableofcontents
\renewcommand{\tableofcontents}{\begingroup
    \linespread{0.95}\selectfont
    \originaltableofcontents
    \endgroup
}
\let\originalbeforetochook\beforetochook
\renewcommand{\beforetochook}{\originalbeforetochook
    \vspace*{-1cm}\enlargethispage{1cm}}
\usepackage{amsmath,amsfonts,amssymb,graphics}

\usepackage[normalem]{ulem}
\usepackage{url}
\usepackage{graphicx}
\usepackage{cancel}
\usepackage{mathrsfs}
\usepackage{bbm}
\usepackage{pifont}
\usepackage{braket}
\usepackage{siunitx}
\usepackage{slashed}
\usepackage{mathtools}
\usepackage{xspace}
\usepackage{booktabs}
\usepackage{csquotes}
\usepackage[dvipsnames,svgnames]{xcolor}
\usepackage{tikz}
\usetikzlibrary{positioning,shapes,arrows}
\usetikzlibrary{decorations.pathmorphing} 
\usetikzlibrary{decorations.markings}
\usepackage{standalone}
\usepackage{blkarray}
\usepackage{url}
\usepackage{orcidlink}
\usepackage{comment}

\usepackage{tikz-feynman}
\tikzfeynmanset{compat=1.1.0}
\usetikzlibrary{arrows}
\tikzset{
    vertex/.style={circle,draw, minimum size=1.5em},
    edge/.style={->,> = latex'}
}
\tikzset{
  small dot/.style={dot, minimum size=3pt, inner sep=0pt}, 
}

\usepackage[normalem]{ulem}

\def\a {\alpha}

\def\b {\beta}

\def\bar {\overline}
\def\p {\partial}

\newcommand{\bmt}{\begin{pmatrix}}
\newcommand{\emt}{\end{pmatrix}}
\newcommand{\ba}{\begin{array}{c}}
\newcommand{\ea}{\end{array}}
\newcommand{\be}{\begin{equation}}
\newcommand{\ee}{\end{equation}}
\newcommand{\bea}{\begin{eqnarray}}
\newcommand{\eea}{\end{eqnarray}}

\newcommand{\bi}{\begin{itemize}}
\newcommand{\ei}{\end{itemize}}

\newcommand{\baz}{\begin{array}{cc}}
\newcommand{\mathsym}[1]{{}}

\newcommand{\bt}{\begin{tabular}}
\newcommand{\et}{\end{tabular}}

\newcommand{\benu}{\begin{enumerate}}
\newcommand{\eenu}{\end{enumerate}}

\newcommand{\est}[2]{{\left(\frac{#1}{#2}\right)}}

\newcommand{\estsq}[2]{{\sqrt{\frac{#1}{#2}}}}

\preprint{CERN-TH-2026-372}

\begin{document}

\title{\Huge Rise of the Lepto-axion \\ \Large Dark Matter and Baryogenesis with Lepton Flavor Instantons, Monopoles and Sphalerons}

\author[a,b]{Maximilian Berbig\,\orcidlink{0000-0002-8585-6099},}
\affiliation[a]{Instituto de Física Corpuscular (IFIC), CSIC-Universitat de València,
Parc Científic UV, C/\allowbreak Catedrático José Beltrán, 2, E-46980 Paterna, Spain}
\affiliation[b]{Departament de Física Teòrica, Universitat de València, 46100 Burjassot, Spain}
\emailAdd{berbig@ific.uv.es}

\author[c,d]{Seth Koren\,\orcidlink{0000-0003-2409-4171}}
\affiliation[c]{Department of Physics and Astronomy, University of Notre Dame, South Bend, IN 46556, United States of America}
\affiliation[d]{Theoretical Physics Department, CERN, 1211 Geneva, Switzerland}
\emailAdd{seth.koren@cern.ch}

\date{\today}
\abstract{
With three right-handed neutrinos, the leptons of the Standard Model can enjoy their own $SU(N_c=3)$ gauge interactions with $N_f=2$. It seems only fair that they should have an axion too.
The lepto-axion controls the relative phase between two contributions to the Dirac neutrino mass, from a Type II Seesaw built into the DFSZ structure and from lepton flavor instantons. Their interference generates a potential for the lepto-axion, which can constitute the dark matter via misalignment. 
We find examples both in the ultralight regime and, thanks to dilution following a transient epoch of lepton flavor monopole domination, around 100 keV.
For even heavier lepto-axions, we explore spontaneous Dirac leptogenesis through lepton flavor sphalerons or through the same four-fermion interaction that enters the instanton potential.
Entropy release from confined monopole annihilation or lepto-axion decay can reconcile three thermalized right-handed neutrinos with bounds on dark radiation. In the former case, the Universe can undergo an isothermal transition from matter to radiation domination.
We also give a pedagogical construction of the field space of a multi-axion effective theory directly from the geometry of the ultraviolet theory.
}

\maketitle

\section{Introduction}\label{sec:intro}

\begin{figure}[t!]
 \centering
  \tikzset{
  blackline/.style={thin, draw=black, postaction={decorate},
    decoration={markings, mark=at position 0.6 with {\arrow[black]{triangle 45}}}}
}

\begin{tikzpicture}[font=\small,thick]
 
 \node[draw,
   circle,
   minimum size = 1 cm,
    fill=gray
] (bubble1) {$\text{U}(1)_Y$};

 \node[draw,
   circle,
   minimum size = 1 cm,
    fill=gray,
    below = of bubble1
] (bubble2) {$\text{SU}(2)_L$};

 \node[draw,
   circle,
   minimum size = 0.8 cm,
    fill=white,
    left = of bubble2
] (bubblePQ) {$\text{U}(1)_\text{PQ}$};

 \node[draw,
   circle,
   minimum size = 0.5 cm,
    fill=white,
    right = of bubble2
] (bubblelPQ) {$\text{U}(1)_\text{LPQ}$};

 \node[draw,
   circle,
   minimum size = 1.5 cm,
    fill=red,
    below left = of bubblePQ
] (bubbleq) {$\text{SU}(3)_c$};

 \node[draw,
   circle,
   minimum size = 1.5 cm,
    fill=green,
    below right = of bubblelPQ
] (bubblel) {$\text{SU}(3)_H$};

\draw[-,red] (bubble1) -- (bubblePQ)  node[right,below,midway]{};
 
\draw[-,red] (bubbleq) -- (bubblePQ)  node[right,below,midway]{};

\draw[-,green] (bubble1) -- (bubblelPQ)  node[right,below,midway]{};
 
\draw[-,green] (bubblel) -- (bubblelPQ)  node[right,below,midway]{};

\coordinate[above  = 0.5 cm of bubblePQ, label = below: $\sigma_q$] (PQsig);
\coordinate[above  = 0.5 cm of bubblelPQ, label = below: $\sigma_l$] (lPQsig);

\coordinate[left  = 1.5 cm of bubblePQ, label = below: \textcolor{red}{quarks}] (quarks);
\coordinate[right  = 1.5 cm of bubblelPQ, label = below: \textcolor{green}{leptons}] (leptons);

\coordinate[below = 0.5 cm of quarks, label = below: $\textcolor{red}{q \;\overline{u}\;\overline{d}}$] (quarks2);
\coordinate[below = 0.5 cm of leptons, label = below: $\textcolor{green}{l \;\overline{\nu}\;\overline{e}}$] (leptons2);

\coordinate[below = 0.5 cm of bubble1, label = below: $\textcolor{red}{H_u\; H_d} \quad \textcolor{green}{H_\nu\; H_e}$] (leptons2);

\end{tikzpicture}
  \caption{Graphical representation of the relation between the different groups of our model. Colored circles correspond to gauge symmetries, empty circles correspond to global symmetries, and colored lines indicate ABJ anomalies.}
  \label{fig:model}
\end{figure}
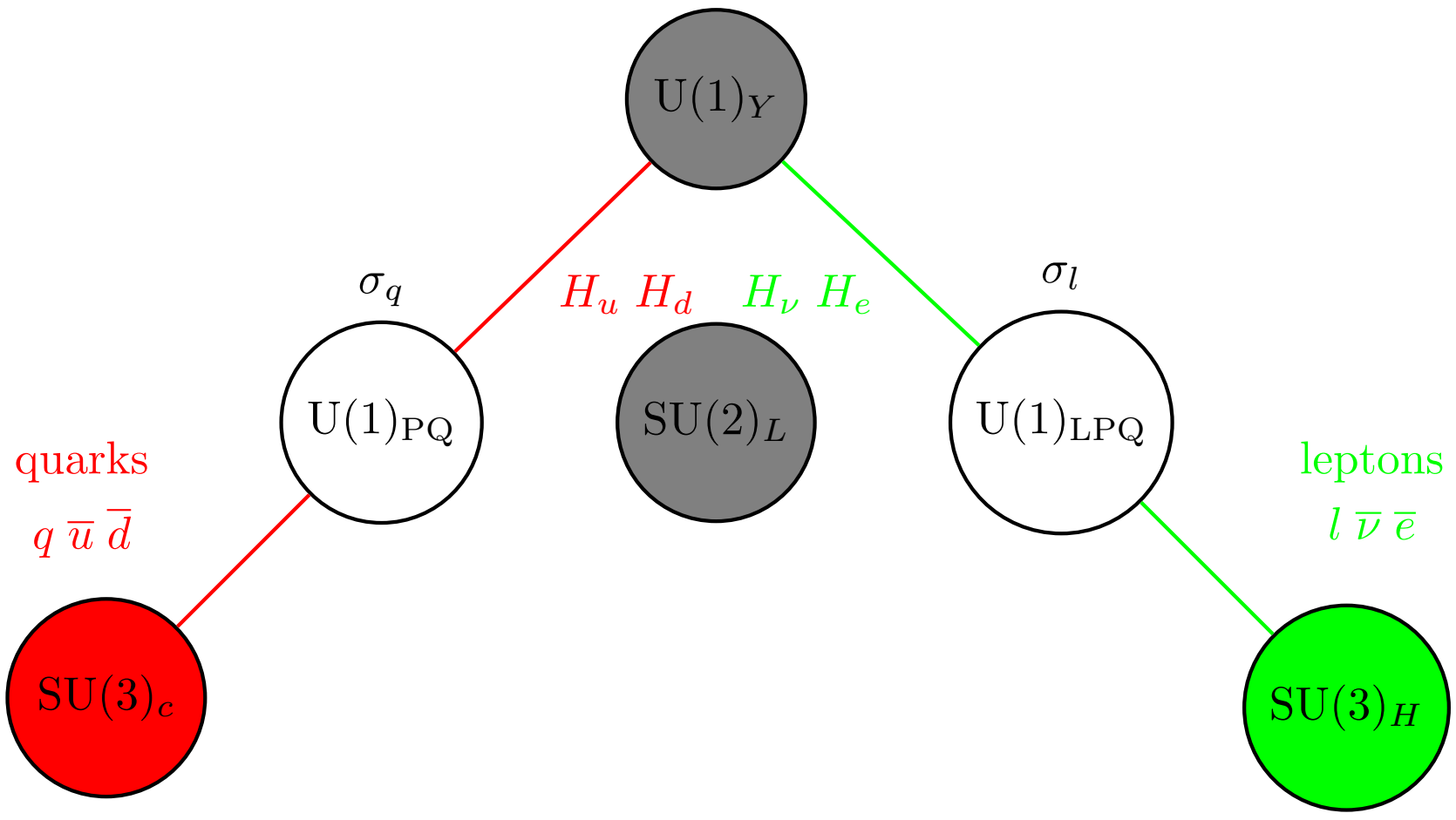

How interested should we be in a contribution to the neutrino masses a million times too small to explain the observations?

For Dirac neutrinos we are perfectly well within our rights as effective field theorists to write down Yukawa couplings of order $10^{-13}$ and be done with it. Between the two of us we have nevertheless gone to some trouble to explain this small number in two ways. In one proposal the neutrinos couple to a very heavy Higgs doublet $H_\nu$ with a tiny induced vev~\cite{Gu:2006dc,Davidson:2009ha,Bonilla:2016zef,Berbig:2022hsm}. In the other, instantons of a gauge theory of lepton flavor generate an exponentially small neutrino Yukawa coupling to the Higgs which gives mass to the charged leptons~\cite{Cordova:2022fhg}. Ordinarily we might like an experiment to distinguish these possibilities. Here the signal we have in mind depends, in the simplest case, on both of us being right.

Suppose that the relative phase between these two contributions to the neutrino mass is a dynamical field. Their interference then gives rise to a potential for this field, which we will call the \emph{lepto-axion}. In the simplest realization the neutrino mass depends on the sum of the two contributions and the lepto-axion mass squared on their product. We might thus be perfectly justified in neglecting one of the contributions in calculating the neutrino mass and make a hundred percent error in calculating the mass of the lepto-axion.

The Type II Dirac Seesaw already suggests a candidate for this field. Having induced a small vev $v_\nu$, we must ensure that the neutrino couples only to this particular Higgs. We can charge $H_\nu$ and the right-handed neutrino under a $U(1)$ symmetry whose spontaneous breaking induces $v_\nu$, leaving all the Standard Model (SM) fields neutral. The resulting Goldstone boson has variously been called the Diron~\cite{Roncadelli:1983ty}, Diracon~\cite{Bonilla:2016zef} or Diraxion~\cite{Berbig:2023uzs}. Its coupling to neutrinos is suppressed by the very mass whose smallness we set out to explain. In the Type II model the coupling of a light Diraxion of mass $m$ to photons is further suppressed by both $(v_\nu/v_{\rm EW})^2$ and $(m/m_e)^2$. The mass itself requires an additional source of explicit symmetry breaking.

Consider by comparison the QCD axion~\cite{Peccei:1977hh,Peccei:1977ur,Weinberg:1977ma,Wilczek:1977pj}. The very gauge dynamics which motivated us to introduce the symmetry allow us to calculate the mass of the Goldstone boson. Even if we gave the axion no coupling to photons in the ultraviolet, the light quarks would generate one for us in the infrared~\cite{GrillidiCortona:2015jxo}. One might quite reasonably conclude that in explaining the smallness of neutrino masses we ought to make use of the Peccei--Quinn symmetry we wanted anyway to solve the strong CP problem~\cite{Ballesteros:2016xej,Berbig:2022pye}. Could we have done as well for the Goldstone boson of the leptons had we never heard of the strong CP problem?

Consider first the coupling to photons. In the case of the usual singlet Majoron~\cite{Chikashige:1980ui,Schechter:1981cv} we have broken lepton number, under which the left- and right-handed electrons have precisely the same charge, so we get no electromagnetic anomaly~\cite{Heeck:2019guh}.\footnote{One can also arrange for a Majoron to have an electromagnetic anomaly (see, e.g.,~\cite{Liang:2024vnd}).} Of course the quark analogue of lepton number is baryon number, which would have served us just as poorly.

With Dirac neutrinos we are already interested in a chiral symmetry. But why should a symmetry we introduced to explain the neutrino mass act only on the neutrino? Let us charge the right-handed electron as well. In left-handed notation give $\bar e$ charge $+1$ and leave the doublet $\ell$ neutral, and do this for all three generations. As far as the electromagnetic anomaly is concerned we can give $\bar\nu$ any charge we like. But the Higgs $H_e$ which gives mass to the electron must have charge $-1$. Were we to give $\bar\nu$ charge $-1$ as well, the neutrino could simply use the conjugate of $H_e$ and we would be back to explaining a small Yukawa coupling.

Let us instead give $\bar\nu$ charge $+1$ and borrow the DFSZ construction~\cite{Zhitnitsky:1980tq,Dine:1981rt} from the quarks. Both $H_e$ and $H_\nu$ have charge $-1$, so with a singlet $\sigma_\ell$ of charge $+1$ we can write $\sigma_\ell^2 H_\nu H_e$ to induce $v_\nu$ once $\sigma_\ell$ and $H_e$ condense. Indeed $H_e$ can itself be heavy and acquire its vev $v_e$ by mixing with the light Higgs. The Goldstone boson of this Lepto-Peccei--Quinn (LPQ) symmetry is our lepto-axion $b$. Writing $\sigma_\ell\propto e^{ib/f_b}$, we find at low energies
\begin{equation}
 g_{b\gamma\gamma}=2(1^2+1^2+1^2)\frac{\alpha_{\rm EM}}{2\pi f_b}.
\end{equation}
Neither $v_\nu/v_{\rm EW}$ nor $m_b/m_e$ appears anywhere in this result.

The electromagnetic anomaly alone gives us no potential. In the DFSZ model the very quarks in the triangle diagram participate in a second gauge interaction which does this for us. Suppose we tried to give the electron strong interactions of its own. Where would we find the other two colors of the electron?

\begin{figure}[t]
    \centering
    \includegraphics[width=1\linewidth]{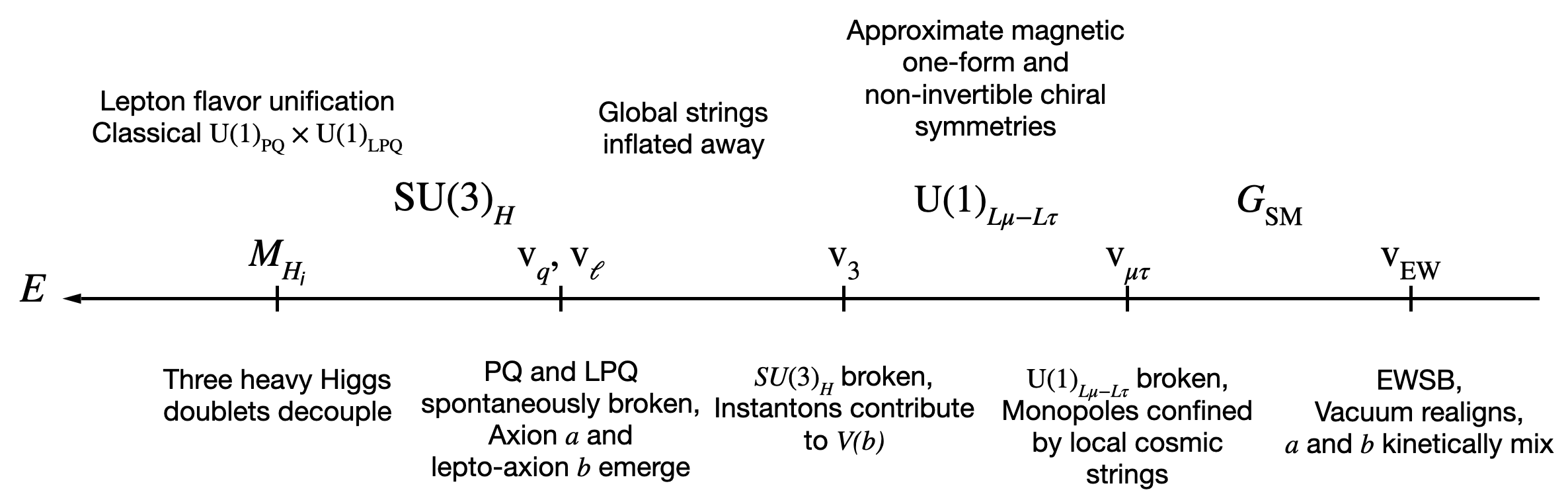}
    \caption{The model as the energy scale $E\sim T$ decreases, beginning in the symmetric lepton flavor unification theory in the ultraviolet with good Peccei-Quinn symmetries, and tracking the breaking of these symmetries and the emergence of the axions.}
    \label{fig:timeline}
\end{figure}

We have just counted them both in calculating the coupling to photons. With the three right-handed neutrinos we wanted anyway we can consistently gauge the $SU(3)_H$ which rotates the electron, muon and tau into one another and likewise their neutrinos~\cite{Alonso-Alvarez:2021ktn,Cordova:2022fhg}. From the point of view of these strong interactions we have three colors and \emph{two} flavors, the charged lepton and the neutrino.
We will Higgs this theory at a high scale $v_3$ so we may study its instantons at weak coupling~\cite{tHooft:1976snw,Affleck:1980mp}. Another good reason to Higgs this theory is that the electron and muon have quite different masses. In Sec.~\ref{sec:model} we discuss how to communicate flavor breaking to the Yukawas and how a discrete subgroup of $B-L$ could keep the neutrinos Dirac. The various scales of symmetry breaking are illustrated in Fig.~\ref{fig:timeline}.

To see what the strong interactions of the leptons do for us, consider a single $SU(3)_H$ instanton. There is one fermion zero mode for each weak component of the triplet $\ell$ and one apiece for the antitriplets $\bar e,\bar\nu$, giving us schematically the 't~Hooft vertex
\begin{equation}
 \ell\,\bar e\,\ell\,\bar\nu .
 \label{eq:twoVertex}
\end{equation}
Using the conjugate charged-lepton Yukawa to turn the first two fermions into a Higgs, we generate precisely the coupling to the conjugate of $H_e$ we went to such trouble to forbid. The exponential suppression of the instanton amplitude now explains why this coupling is so much smaller than the charged-lepton Yukawa~\cite{Cordova:2022fhg}.

What would become of the lepto-axion mass if we now dispensed with the Type II Dirac Seesaw? We could give $\bar\nu$ charge $-1$ after all. Without the Yukawa coupling to $H_\nu$ we are free to accompany our symmetry transformation by an independent rotation of $\bar\nu$. We shift the phase of $\sigma_\ell$ just as before and calculate precisely the same coupling to photons. But now the four fermions in Eq.~\eqref{eq:twoVertex} have total charge zero. Even the instantons respect this shift of the lepto-axion and give it no mass at all.

One might have thought to use the neutrino mass we have just generated to close off the last two fermions in Eq.~\eqref{eq:twoVertex}. But we would have to use its complex conjugate and would undo the very phase dependence we were after. As in the massless quark solution to the strong CP problem~\cite{Georgi:1981be,Choi:1988sy,Cordova:2024ypu}, we can remove the vacuum angle by a change of variables even though the fermion acquires a mass.

With both contributions, omitting a common phase and flavor indices, we have
\begin{equation}
 m_\nu(\theta_b)=m_\nu^{\rm inst.}+m_\nu^{\rm T2}e^{-2i\theta_b},\qquad \theta_b=b/f_b.
\end{equation}
Since $H_\nu$ and the conjugate of $H_e$ have opposite charges, we have succeeded in making the relative phase between our two explanations for the smallness of the neutrino mass dynamical. Given how small both contributions to the neutrino mass are, we might worry that the lepto-axion will be extraordinarily light. Consider for instance the contribution to the potential from neutrino loops with momenta of order $m_\nu$. For two comparable contributions to the neutrino mass we would get a variation in the vacuum energy of order $m_\nu^4/(16\pi^2)$ \cite{Frieman:1995pm}. Even dropping the loop suppression this would give $m_b\sim m_\nu^2/f_b\simeq 2.5\times10^{-25}\,\mathrm{eV}$ for $m_\nu=0.05\,\mathrm{eV}$ and $f_b=10^{13}\,\mathrm{GeV}$.

But we needed no Higgs vevs to see that the neutrino had two ways of getting a mass. Could we have given a mass to the lepto-axion \emph{before} giving one to the neutrino? Returning to Eq.~\eqref{eq:twoVertex}, we can use the charged-lepton Yukawa to turn two fermions into a Higgs and the perturbative neutrino Yukawa to turn the other two into a second Higgs. We have already introduced precisely the interaction $\sigma_\ell^2 H_\nu H_e$ we need to join the two Higgs lines. Neither doublet need have a vev and the loop momenta can be of order $v_3$.

For illustration let both mechanisms contribute to the mass of the same neutrino. Taking $H_e,H_\nu$ heavy compared to $v_3$ and $v_\nu$ induced by $\sigma_\ell^2 H_\nu H_e$ alone, we find parametrically
\begin{equation}
 m_b^2 \ \propto\ \frac{|m_\nu^{\rm inst.}m_\nu^{\rm T2}|}{v_e^2}\,\frac{v_3^4}{f_b^2 },
 \qquad v_e=\sqrt{2}\,|\langle H_e^0\rangle|.
 \label{eq:introScale}
\end{equation}
The dependence on the mass of $H_\nu$ is already contained in $m_\nu^{\rm T2}$. We see that the smallness of the neutrino masses can be compensated by the large scale of lepton flavor breaking.

In arriving at a second axion we have had no occasion to ask why the strong interactions of the leptons should conserve CP. Indeed we have no particular reason to believe that they should. We retain an independent QCD axion, as giving it this additional potential could spoil the solution to strong CP. In Sec.~\ref{sec:leptoAxion} we identify both axions in the presence of mixing, revisit the argument for the lepto-axion potential using non-invertible chiral symmetry~\cite{Choi:2022jqy,Cordova:2022ieu,Cordova:2022fhg} and estimate the lepto-axion mass.

We have thus recovered a fair amount of the particle physics of the QCD axion. How much of its cosmology have we acquired along the way? The process of relaxing the QCD vacuum angle can itself account for the dark matter~\cite{Preskill:1982cy,Abbott:1982af,Dine:1982ah}. Of course for this purpose it matters very little whether we had any objection to the initial value of the angle. A lepto-axion displaced from its minimum will likewise begin to oscillate when the Hubble rate falls to order $m_b$, and once the mass is constant the energy in small oscillations redshifts just like cold dark matter.

For the QCD axion, specifying the decay constant fixes the mass. Here, even at fixed decay constant and with both contributions to the neutrino mass in hand, we still have the freedom to decide when the lepto-axion starts oscillating by choosing the scale at which to break lepton flavor. Take the same $f_b=10^{13}\,\mathrm{GeV}$ and let instantons account for just the one part in a million with which we began. Already for $v_3$ of order a few PeV we can have a lepto-axion of mass a few $\mu\mathrm{eV}$. In radiation domination an initial angle of order one can then give us all the dark matter. And having charged the right-handed electron we can even look for it with the microwave cavities built to find the QCD axion~\cite{Sikivie:1983ip,ADMX:2018gho}.

\begin{figure}[t]
    \centering
    \includegraphics[width=1\linewidth]{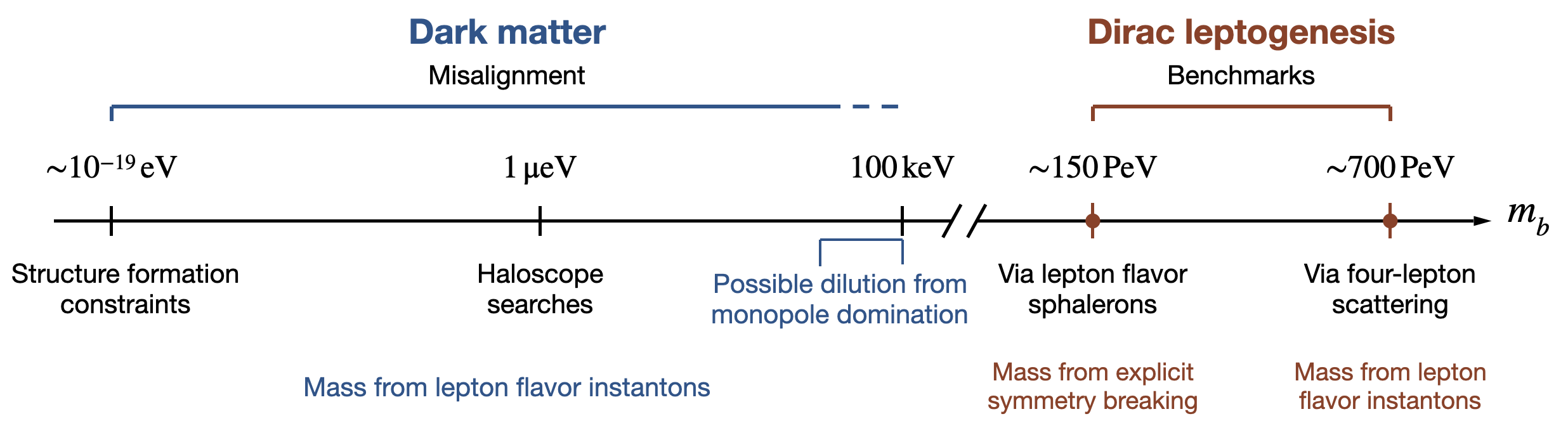}
    \caption{Regimes of lepto-axion mass whose cosmological effects are discussed in this work. We will explore a light lepto-axion as dark matter produced from misalignment, whose abundance may have interesting interplay with lepton flavor monopoles. We will explore the role of a heavy lepto-axion in Dirac leptogenesis, where the lepton flavor sphalerons may play an important role.}
    \label{fig:leptoAxionMassRange}
\end{figure}

But in deciding when to break lepton flavor we may have changed rather more than the mass of the lepto-axion. In Higgsing $SU(3)_H$ to $U(1)_{L_\mu-L_\tau}$ we can produce enough magnetic monopoles~\cite{tHooft:1974kcl,Polyakov:1974ek} to dominate the energy density of the Universe. These are magnetic monopoles of lepton flavor and carry no magnetic charge under electromagnetism. When we subsequently Higgs $U(1)_{L_\mu-L_\tau}$ the flux is confined into strings which pull monopoles and antimonopoles together to annihilate~\cite{Langacker:1980kd}. No free monopoles survive to be subject to late-time bounds.

How hot can we reheat the Universe by annihilating the monopoles? Were we to heat the plasma above the temperature at which the strings formed, the strings would disappear and we would lose our means of bringing the monopoles together.\footnote{See also the brief discussion of this effect in Ref.~\cite{Dixit:1991ym}.} As the Universe expands, just enough monopoles can annihilate to keep it from cooling. In Sec.~\ref{sec:mono-dom} we study this curious period of \emph{isothermal expansion} during which the Universe can go from matter domination to radiation domination and generate a great deal of entropy without appreciably changing its temperature.

If the lepto-axion begins oscillating well into monopole domination, the fraction of the energy density stored in its oscillations at $H\sim m_b$ is of order $\theta_i^2 f_b^2/M_{\rm Pl}^2$, independent of the very mass we have gone to such trouble to calculate. Both components subsequently redshift as matter until appreciable monopole annihilation takes place. In Sec.~\ref{sec:darkMatter} we find that with the resulting entropy dilution even a lepto-axion of mass $100\,\mathrm{keV}$ might constitute the dark matter.

What if the lepto-axion does not survive until the present day? Could we nevertheless have some evidence today that it was once in motion? The QCD axion has long been considered a possible source of the baryon asymmetry~\cite{Kuzmin:1992up,Servant:2014bla,Co:2019wyp}. By the time QCD sets it moving, however, the electroweak sphalerons have long since shut off, motivating a variety of modifications to the cosmological history~\cite{Croon:2019ugf,Servant:2014bla,Co:2019wyp}. The lepto-axion can quite naturally begin to roll well before the electroweak phase transition.

We would like to make use of this motion to do Dirac leptogenesis~\cite{Dick:1999je,Murayama:2002je}. Leave some $B-L$ in right-handed neutrinos and the SM has the opposite $B-L$ for the electroweak sphalerons to reprocess into baryon number~\cite{Kuzmin:1985mm}. One might worry that we have rather spoiled the usual Dirac leptogenesis scenario by giving the right-handed neutrinos eight gauge bosons. But no number of pairs produced by gauge boson exchange will give us an asymmetry. Nor, for precisely the same reason, will their annihilations wash one out.

Let us cut the four fermion lines in the diagram which gave us Eq.~\eqref{eq:introScale} and keep the half \emph{without} the instanton. Below the masses of the two Higgses we find
\begin{equation}
 \mathcal L\supset G_6\,e^{-2i\theta_b}(\ell\bar\nu)(\ell\bar e)+\mathrm{h.c.}
\end{equation}
Each reaction transfers one unit of lepton number to or from the right-handed neutrinos. As the lepto-axion rolls, the time dependence of the phase biases the reaction in one direction~\cite{Cohen:1987vi,Cohen:1988kt,Domcke:2020kcp}. So the same diagram which tells us what sets the lepto-axion in motion also tells us how to separate lepton number between the two sectors. When the lepto-axion turns around the bias reverses. We want appreciable transfer on the first roll and little enough subsequently that the asymmetry survives until electroweak sphalerons shut off. Hence our interest in $m_b(T)/H(T)$ while the transfer is effective.

In Sec.~\ref{sec:baryog} we study two realizations of spontaneous Dirac leptogenesis~\cite{Chakraborty:2021fkp,Berbig:2023uzs} with a heavy lepto-axion. At sufficiently high temperatures we have another means of transferring lepton number at our disposal. The lepton flavor sphalerons obey the selection rule of Eq.~\eqref{eq:twoVertex} and can rapidly communicate an asymmetry produced by the charged-lepton Yukawa to the right-handed neutrinos. But they shut off when we Higgs $SU(3)_H$. To get the lepto-axion moving this early we allow an additional source of explicit symmetry breaking in Sec.~\ref{sec:SPh}.

On the other hand the four-fermion interaction can remain effective after the flavor sphalerons shut off. In Sec.~\ref{sec:DWO} we estimate that the observed asymmetry can then be obtained with the instanton potential alone, at a price. To enhance both $G_6$ and the potential we make the contribution to the neutrino mass from $\sigma_\ell^2 H_\nu H_e$ much larger than the observed mass. We tune it against a second Seesaw contribution and the remainder against the instanton contribution.

We have been a little cavalier about the pair production of right-handed neutrinos from the new gauge interaction. It does no harm to the asymmetry, but the pairs themselves have an energy density. Even if all three right-handed neutrinos decouple while the entire SM is still relativistic, the subsequent heating of the plasma by SM particles alone leaves us with $\Delta N_{\rm eff}\simeq 0.14$, in some tension with the bounds we discuss in Sec.~\ref{sec:Neff}. Fortunately in both examples the very particle whose motion generated the baryon asymmetry lives long enough to dilute the right-handed neutrinos. Its decays through the tau Yukawa heat the SM plasma preferentially after they decouple, leaving $\Delta N_{\rm eff}\simeq 0.03$--$0.05$. We have of course allowed for the accompanying dilution of the baryon asymmetry. In the dark matter scenario with early monopole domination, only the right-handed electron neutrino has decoupled by the time the monopoles annihilate. Diluting just this one flavor proves sufficient, leaving $\Delta N_{\rm eff}\simeq 0.09$. For earlier work on entropy dilution in Dirac neutrino models, see Ref.~\cite{Biswas:2022fga}.

We set out to investigate whether the lepto-axion could constitute the dark matter. It would be quite interesting if instead it had long since decayed away and we owed to its motion the existence of the visible matter. The range of lepto-axion masses of interest for both possibilities is illustrated in Fig.~\ref{fig:leptoAxionMassRange}.

\section{The Model}\label{sec:model}

\subsection{Overview and global symmetries}
\begin{table}[t!]
    \centering
    \begin{tabular}{|c||c|c|c|c||c|c|}
        \hline
          Fields & $\text{SU}(3)_c$ &$\text{SU}(3)_H$ &  $\text{SU}(2)_L$ & $\text{U}(1)_Y$ & $\text{U}(1)_\text{PQ}$& $\text{U}(1)_\text{LPQ}$\\
          \hline
          \hline 
          $q$ & \textbf{3} & \textbf{1}&  \textbf{2} &  $\frac{1}{6}$ & $0$ & $0$\\
          $\overline{u}$& $\overline{\textbf{3}}$ & \textbf{1}&  \textbf{1} &  $-\frac{2}{3}$ & $1$ & $0$\\
          $\overline{d}$& $\overline{\textbf{3}}$& \textbf{1}&  \textbf{1} &  $\frac{1}{3}$ & $1$ & $0$\\
          \hline
          $H_u$ & \textbf{1} & \textbf{1}&  $\textbf{2}$ &  $\frac{1}{2}$ & $-1$ & $0$\\
          $H_d$ & \textbf{1} & \textbf{1}&  $\textbf{2}$ &  $-\frac{1}{2}$ & $-1$ & $0$\\
          $\sigma_q$ & \textbf{1} & \textbf{1}&  \textbf{1} &  $0$ & $1$ & $0$\\
          \hline 
          \hline 
          $l$ & \textbf{1} & \textbf{3}&  \textbf{2} &  $-\frac{1}{2}$ & $0$ & $0$\\
          $\overline{\nu}$& \textbf{1} & $\overline{\textbf{3}}$&  \textbf{1} &  $0$ & $0$ & $1$\\
          $\overline{e}$& \textbf{1} & $\overline{\textbf{3}}$&  \textbf{1} &  $1$ & $0$ & $1$\\
          \hline
          $H_\nu$ & \textbf{1} & \textbf{1}&  $\textbf{2}$ &  $\frac{1}{2}$ & $0$ & $-1$\\
          $H_e$ & \textbf{1} & \textbf{1}&  $\textbf{2}$ &  $-\frac{1}{2}$ & $0$ & $-1$\\
          $\sigma_\ell$ & \textbf{1} & \textbf{1}&  \textbf{1} &  $0$ & $0$ & $1$\\
      
          \hline
    \end{tabular}
    \caption{The gauge and relevant global symmetry charges of all fields. The left-handed Weyl fermions consist only of the SM fermions and three right-handed neutrinos. Both the quark and lepton sectors have their own DFSZ scalars.}
    \label{tab:fields}
\end{table}

In this work we add three right-handed neutrinos $\bar\nu_i$ to the Standard Model, and then gauge the $SU(3)_H$ vectorial lepton flavor symmetry to unify the three lepton generations, as in Tab.~\ref{tab:fields}. We enlarge the electroweak sector to a `democratic' four-Higgs-doublet model, with one Higgs doublet each for up-type quarks, down-type quarks, charged leptons and neutrinos.\footnote{Note that we introduce separate Higgs doublets for each fermion species and the generational structure will come from their Yukawa couplings. This is distinct from the models in Refs.~\cite{Altmannshofer:2015esa,Altmannshofer:2025pjj,Crivellin:2026trk} that have species-independent couplings to three Higgs doublets whose hierarchical vevs generate the generational structure.}

The Yukawa interactions read
\begin{align}\label{eq:Yuk}
    - \mathcal{L} \supset Y_\nu l H_\nu \overline{\nu} + Y_e l H_e \overline{e} +     Y_u q H_u \overline{u} + Y_d q H_d \overline{d} + \text{ h.c.}
\end{align}
and the electroweak scale is
\begin{align}
    v_\text{EW}^2 = (\SI{246}{\giga\electronvolt})^2 \equiv v_u^2 + v_d^2 + v_\nu^2 + v_e^2.
\end{align}
The democratic structure is enforced by the classical Peccei-Quinn (PQ) and Lepto-Peccei-Quinn (LPQ) symmetries, with charges shown in Tab.~\ref{tab:fields}. The ABJ anomalies of the classical continuous global symmetries are in Tab.~\ref{tab:ABJ}.

\begin{table}[t]
	\centering
	\begin{tabular}{|c||c|c|c|c|}
    \hline
		Symmetry
		& $\text{SU}(3)_c^2$
		& $\text{SU}(3)_H^2$
		& $\text{SU}(2)_L^2$
		& $\text{U}(1)_Y^2$ \\
		\hline
        \hline
		$B$            & $0$ & $0$ & $3$ & $-3/2$ \\
        \hline
		$L$            & $0$ & $0$ & $3$ & $-3/2$ \\
        \hline
		$\mathrm{PQ}$  & $6$ & $0$ & $0$ & $5$  \\
        \hline
		$\mathrm{LPQ}$ & $0$ & $2$ & $0$ & $3$\\
        \hline
	\end{tabular}
	\caption{
		Mixed ABJ anomaly coefficients of the classical global $U(1)$ symmetries. The two axionic directions are distinguished by the different color and horizontal anomalies. Horizontal instantons violate LPQ but conserve lepton number $L$. $B-L$ remains anomaly-free and unbroken in our model, while electroweak sphalerons will violate $B+L$ as usual.
	}
	\label{tab:ABJ}
\end{table}

We also introduce two gauge singlets $\sigma_q, \sigma_\ell$ with quartic couplings to the electroweak doublets of the Dine--Fischler--Srednicki--Zhitnitsky (DFSZ) form \cite{Zhitnitsky:1980tq,Dine:1981rt}. All of these scalars are lepton flavor singlets, and the scalar potential involving them includes all terms consistent with the PQ and LPQ symmetries, 
\begin{align}
    V &\supset \kappa_{\nu e} \sigma_\ell^2 H_\nu  H_e + \kappa_{u d} \sigma_q^2 H_u H_d \label{eq:DFSZ4} \\
    & + \kappa_{u e} \sigma_q \sigma_\ell H_u H_e + \kappa_{d \nu} \sigma_q \sigma_\ell H_d H_\nu \nonumber \\
    & + \kappa_{u \nu} \sigma_q^\dagger \sigma_\ell H_u^\dagger H_\nu + \kappa_{d e} \sigma_q^\dagger \sigma_\ell H_d^\dagger H_e \nonumber \\
    &+ \lambda_1 (H_u^\dagger H_d) (H_e^\dagger H_\nu) + \lambda_2 (H_u^\dagger H_\nu) (H_e^\dagger H_d) +\text{h.c.}  \nonumber 
\end{align}
We point out a $\mathbb{Z}_2$ symmetry under which only the singlets $\sigma_q,\sigma_\ell$ are charged, which is generated by simultaneous $\mathbb{Z}_2$ transformations of PQ, LPQ, $(-1)^F$, and $SU(2)_L$.
As standard in axion models, the singlet vevs $\langle \sigma_q \rangle = v_q/\sqrt{2}, \langle \sigma_\ell\rangle = v_\ell/\sqrt{2}$ are large, and we will see $v_q, v_\ell \gtrsim 10^9$ GeV from stellar cooling bounds. In this work we do not attempt to explain the origins of the electroweak scale, which is far below this.

For the doublets we will assume that only $H_u$ remains light and that its vev $v_u$ \textit{induces} the vevs of the $H_{d,e,\nu}$. Concretely we assume that the effective masses squared for $i=d,e,\nu$ are strictly positive 
\begin{align}
    M_{H_i}^2 \equiv \mu_{H_i}^2 + \frac{1}{2} \lambda_{i l}v_l^2 + \frac{1}{2}  \lambda_{i q} v_q^2 >0.
\end{align}
We will further take all of these masses to lie far above the electroweak scale. For simplicity we take the couplings in the scalar potential to be real and assume a CP-conserving vacuum with real vevs. 
Once $H_u$ condenses the potentials are slightly tilted via the $\kappa_{u i}$ couplings so that for $M_{H_i}^2\gg \kappa_{u i} f_a f_b$
\begin{align}
    v_e  \simeq - \frac{\kappa_{u e}  f_a f_b v_u}{2 M_{H_e}^2} = \mathcal{O}(m_\tau) \ll v_u ,\label{eq:ve}\\
    v_d \simeq - \frac{\kappa_{u d} f_a^2 v_u}{2 M_{H_d}^2}    = \mathcal{O}(m_b) \ll v_u.
\end{align}
Here we anticipated the definition of the axion decay constants from the singlet vevs $f_b \simeq v_\ell$ and $f_a \simeq v_q$. 
All pseudoscalars orthogonal to the lepto-axion and QCD axion can be sufficiently heavier than the electroweak scale.

In the Type II Seesaw framework the tiny induced vev of an electroweak triplet scalar was used for Majorana neutrino mass generation in Refs.~\cite{Lazarides:1980nt,Schechter:1980gr,Mohapatra:1980yp,PhysRevD.22.2860,Wetterich:1981bx} (see also Ref.~\cite{Berbig:2024uwm} for a variation of this theme).
Later this scheme was adapted to the electroweak doublet $H_\nu$  in Refs.~\cite{Ma:2000cc,Gu:2006dc,Davidson:2009ha,Bonilla:2016zef,Bonilla:2017ekt} and we discuss its application to Dirac neutrinos in the next section.

\subsubsection{Dirac neutrino masses}\label{sec:DiracMass}

\begin{figure}[t!]
 \centering
  \tikzset{
  blackline/.style={thin, draw=black, postaction={decorate},
    decoration={markings, mark=at position 0.6 with {\arrow[black]{triangle 45}}}},
     grayline/.style={thin, draw=gray, postaction={decorate},
    decoration={markings, mark=at position 0.6 with {\arrow[gray]{triangle 45}}}},
    blueline/.style={thin, draw=blue, postaction={decorate},
    decoration={markings, mark=at position 0.6 with {\arrow[blue]{triangle 45}}}},
    redline/.style={thin, draw=red, postaction={decorate},
    decoration={markings, mark=at position 0.6 with {\arrow[red]{triangle 45}}}},
    greenline/.style={thin, draw=green, postaction={decorate},
    decoration={markings, mark=at position 0.6 with {\arrow[green]{triangle 45}}}},    
    graydashed/.style={dashed, draw=gray, postaction={decorate},
    decoration={markings}},
   yellowdashed/.style={dashed, draw=orange, postaction={decorate},
    decoration={markings}},
    photon/.style={decorate, draw=red,
    decoration={coil,amplitude=12pt, aspect=0}},
  gluon/.style={dashed, decorate, draw=black,
    decoration={coil, segment length=5pt, amplitude=8pt}},
  line/.style={thick, draw=black, postaction={decorate},
    decoration={markings}}
}

\begin{tikzpicture}[node distance=1cm and 1cm]

\coordinate[label = left: $l$] (start);
\coordinate[right=4cm of start,label=right: $\overline{\nu}$] (end);

\coordinate[right=2cm of start, label = below: $Y_\nu$] (vertex);
\coordinate[above=1.7 cm of vertex, label = left: $\kappa_{\nu e}^*$] (vertex2);
\coordinate[above=1.5 cm of vertex2, label =  above: $\color{gray} \braket{H_e^\dagger}$] (vertex3);

\coordinate[above left =2cm of vertex2, label =  above: $\color{gray} \braket{\sigma_\ell^\dagger}$ ] (vev2);
\coordinate[above right =2cm of vertex2, label = above: $\color{gray} \braket{\sigma_\ell^\dagger}$ ] (vev3);

\fill (vertex) circle (2pt);
\fill[gray] (vertex2) circle (2pt);

\draw[blackline] (start)   -- (vertex);
\draw[blackline] (end)   -- (vertex);
\draw[graydashed] (vertex2) -- (vev2);
\draw[graydashed] (vertex2) -- (vev3);
\draw[graydashed] (vertex) -- node[midway,right,text=gray] {$H_\nu$} (vertex2);
\draw[graydashed] (vertex2) -- (vertex3);

\end{tikzpicture}
  \caption{Diagrammatic representation of the Type II Dirac Seesaw for small neutrino masses. In Fig.~\ref{fig:DWO6} we show how the vev of the neutral component of $H_e$ from Eq.~\eqref{eq:ve} can be obtained from a second Type II Seesaw involving $H_u$, and the combined diagram for the neutrino mass  can be observed on the right of Fig.~\ref{fig:Tree}.}
  \label{fig:TypeII}
\end{figure}
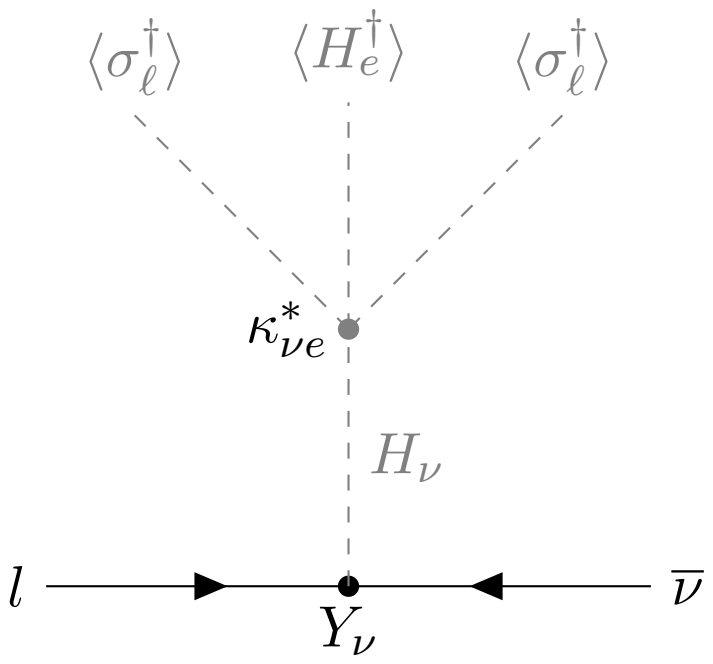

In this work we consider Dirac neutrinos, as the presence of the right-handed neutrino is demanded by the $SU(3)_H$ lepton flavor gauge theory, and the light right-handed neutrino plays an important role in cosmology and avoids washout of asymmetries by lepton-number-violating processes. 
With no new fermions, and with only the scalar content introduced above, there are still multiple ways for us to get tiny Dirac neutrino masses. 
Of course, the Yukawa coupling in Eq.~\eqref{eq:Yuk} could be very suppressed
 \begin{align}\label{eq:small}
 m_\nu^y \simeq \SI{0.05}{\electronvolt} \left(\frac{Y_\nu }{3\times 10^{-13}}\right)\left(\frac{v_\nu}{v_\text{EW}}\right),
 \end{align}
 and this is technically natural, so we are within our rights as effective field theorists to declare this. Throughout this work we use \SI{0.05}{\electronvolt} (roughly the sum of the neutrino masses for normal ordering with a massless lightest neutrino) as a proxy for the neutrino mass scale.
 
A more attractive alternative comes in the form of the aforementioned   Type-II Dirac Seesaw mechanism \cite{Gu:2006dc,Davidson:2009ha,Bonilla:2016zef,Bonilla:2017ekt}. Making use of the already-present DFSZ structure in Eq.~\eqref{eq:DFSZ4}, we take a large positive mass squared for the neutrino-Higgs, and to the extent $M_{H_\nu} \gg f_a, f_b$ this can induce a small vev for the $H_\nu$ doublet. This choice plays a double role in our model, as large $M_{H_\nu}$ will also be necessary for our baryogenesis mechanism in Sec.~\ref{sec:baryog} below. For a positive effective mass squared $M_{H_\nu}^2>0$ the small $H_\nu$ vev is induced by the coupling $\kappa_{\nu e}$ proportionally to $v_e$ and similarly by $\kappa_{d\nu}, \kappa_{u\nu}$ proportionally to $v_d, v_u$ (the $\lambda_{2}$ contribution is highly suppressed relative to these). 
In a general case we obtain  
\begin{align}\label{eq:smallall}
    v_\nu  \simeq  -\frac{f_b}{2 M_{H_\nu}^2}\left(\kappa_{\nu e} f_b  v_e +  f_a(\kappa_{d\nu} v_d + \kappa_{u\nu} v_u)\right)
\end{align}
A hierarchy $v_\nu \ll v_\text{EW}$ can arise from a large separation of scales $f_{a,b}\ll M_{H_\nu}$, small values for the different  $\kappa$, or even a cancellation between terms proportional to different Higgs vevs, depending on the phases of the $\kappa$ couplings. In one of the leptogenesis scenarios of Sec.~\ref{sec:baryog} we will have to rely on such a tuned cancellation to circumvent the tight connection between neutrino mass and lepto-axion mass we discuss at the end of Sec.~\ref{sec:leptoAxion}. In Secs.~\ref{sec:lfMonopoles} and \ref{sec:darkMatter} we will instead consider the simplifying case involving only $H_\nu$ and $H_e$ depicted in Fig.~\ref{fig:TypeII},
\begin{align}\label{eq:kappacond}
    |\kappa_{\nu e}| f_b^2 v_e \gg |\kappa_{u\nu, d\nu}| f_a f_b v_{u,d} ,\; |\lambda_{1,2}| v_u v_d  v_e,
\end{align}
so that 
\begin{align}\label{eq:TypeII}
    m_\nu^\text{T2} \simeq \SI{0.05}{\electronvolt}  \est{Y_\nu}{1.2\times 10^{-3}} \est{-\kappa_{\nu e}}{10^{-3}} \left(\frac{v_e}{m_\tau}\right) \left(\frac{f_b}{\SI{e12}{\giga\electronvolt}}\right)^2 \left(\frac{10^{14}\;\text{GeV}}{M_{H_\nu}}\right)^2.
\end{align}
Note that $\kappa_{\nu e}<0$ so that $v_\nu$ and the neutrino mass are positive.
We see the explanation for the smallness of the observed neutrino mass scale can be spread across the $Y_\nu$ and $\kappa_{\nu e}$ couplings being small, the smaller vev $v_e$, and/or a suppressed ratio $f_b / M_{H_\nu}$. Since the vev of the neutral component of $H_e$ arises from another Type II Seesaw itself (see the left diagram in Fig.~\ref{fig:DWO6}) this scenario actually corresponds to a Double Type II Seesaw \cite{Gu:2009hu,Gu:2019ogb} (see the right diagram in Fig.~\ref{fig:Tree}). This construction corresponds to a genuine tree-level seesaw mechanism as long as the loop correction from the closed $\sigma_{\ell}$ line is subdominant, which implies $M_{H_e}\lesssim 2\pi f_b$.

There exists an additional irreducible contribution to the neutrino masses from the $\text{SU}(3)_H$ 't Hooft vertices as in \cite{Cordova:2022fhg}, since the instantons generate a Dirac neutrino Yukawa with the electron-type Higgs.\footnote{An earlier proposal to explain the smallness of Dirac
neutrino masses through stringy instantons was made in
Ref.~\cite{Cvetic:2008hi}.} Defining
\begin{align}
    \alpha_3 = \frac{g_3^2}{4\pi},
\end{align}
we obtain the following independent contribution to the neutrino mass \cite{Agrawal:2017evu,Csaki:2023ziz}
\begin{align}\label{eq:inst}
m_\nu^\text{inst.} \simeq \frac{Y_e^* v_e}{\sqrt{2}}\times \frac{2\pi^2  C_3 \Gamma\left(\frac{b_H}{2}\right)}{3 (2\pi^2)^\frac{b_H}{2}}  \est{2\pi}{\alpha_3(v_3)}^6  e^{-\frac{2\pi}{\alpha_3(v_3)}},
\end{align}
where $C_3\simeq 1.3\times10^{-3}$ denotes the $\text{SU}(3)$ instanton density \cite{tHooft:1976snw} for our particle content of one real scalar adjoint, two scalar fundamentals and four fermionic fundamentals from Tab.~\ref{tab:fields}. The one-loop beta function of the $SU(3)_H$ gauge coupling reads for the same particle content
\begin{equation}\label{eq:betaRGE}
    b_H = \frac{53}{6},
\end{equation}
and we are safely asymptotically free. For $b_H>0$ the instanton integral is IR-dominated by the largest instanton radius $\rho$ and hence sensitive to the smallest energy scale. 
Due to the spontaneously broken $\text{SU}(3)_H$ we have to work in the constrained instanton picture \cite{Affleck:1980mp}, where a factor of $e^{-2\pi^2 \rho^2 v_3^2}$ appears in the instanton integral, up to group theory factors. 
This suppresses contributions from instantons with radii $\rho\gtrsim1/v_3$ and consequently the largest contribution comes from instantons of size $\rho\simeq 1/v_3$. The result in Eq.~\eqref{eq:inst} was computed with this Gaussian regulator, where we kept the RGE scale dependence in the exponent but not in the prefactor.
The exponentially suppressed Yukawa coupling would explain the entire observed neutrino mass scale for
\begin{align}\label{eq:YukawaInst}
    \alpha_3 \simeq 0.22,
\end{align}
where we used $m_\nu=\SI{0.05}{\electronvolt}$ as well as the mass of the tau lepton. 
In general the neutrino mass will be the sum of both contributions
\begin{align}
    m_\nu = m_\nu^\text{T2} + m_\nu^\text{inst.}(\alpha_3).
\end{align}
For smaller values of \(\alpha_3\) the bulk of the observed neutrino mass must come from the Type II Seesaw, while for larger values we require increasingly fine-tuned cancellations between the two contributions to keep the neutrinos light enough.

Our model possesses an accidental global $U(1)_{B-L}$ symmetry, as in the Standard Model. To address the \enquote{Dirac quality problem} of quantum gravity \cite{Berbig:2022pye}, we could gauge a discrete $\mathbb{Z}_N$ subgroup of this with $N>2$~\cite{Krauss:1988zc,Heeck:2013vha,
Craig:2018yvw,Koren:2022axd}. This can arise easily from a unification of gauged lepton flavor with quark color-flavor, which brings gauged $B-L$ for free and can be broken by a non-minimal scalar. 

This avoids the following operators:  At the renormalizable level Majorana neutrino masses for $\overline{\nu}$
\begin{align}
    Y_N \Omega\; \overline{\nu}\; \overline{\nu}
\end{align}
à la Type I Seesaw \cite{Minkowski:1977sc,Yanagida:1979as,Gell-Mann:1979vob,Glashow:1979nm,Yanagida:1980xy,PhysRevLett.44.912}   require the introduction of a scalar $\text{SU}(3)_H$ hexaplet $\Omega$ \cite{Alonso-Alvarez:2021ktn,Delgado:2026lwj}. 
At the non-renormalizable level  there exist dangerous operators that also explicitly break LPQ
\begin{align}
    \frac{1}{\Lambda_\text{UV}} (c_\phi \phi^2 + c_\chi \chi^2) \overline{\nu}\; \overline{\nu},
\end{align}
in terms of the UV cutoff $\Lambda_\text{UV}$ and the  $\text{SU}(3)_H$ triplet scalars $\phi, \chi$  that will be introduced in Sec.~\ref{sec:breaking} as part of the minimal field content for  viable $\text{SU}(3)_H$ breaking.

\begin{table}[t!]
    \centering
    \setlength{\tabcolsep}{5.5pt} \begin{tabular}{|c||c||c|c|c|c||c|c|}
        \hline
          model &Fields & $\text{SU}(3)_c$ &$\text{SU}(3)_H$ &  $\text{SU}(2)_L$ & $\text{U}(1)_Y$ & $\text{U}(1)_\text{PQ}$& $\text{U}(1)_\text{LPQ}$\\
          \hline 
          \hline
        all &  $\Sigma$ & \textbf{1} & \textbf{8} & \textbf{1} & $0$ & $0$ & $0$ \\
         &   $\phi, \chi$ & \textbf{1} & \textbf{3} & \textbf{1} & $0$ & $0$ & $0$ \\
          \hline
          \hline
       VL fermions   \cite{Alonso-Alvarez:2021ktn} & $E$ & \textbf{1} & \textbf{3} & \textbf{1} & $-1$ & 0 & $-1$ \\
       & $\overline{E}$ & \textbf{1} & $\overline{\textbf{3}}$ &\textbf{1} & 1 & 0 & 1 \\
       & $N$ & \textbf{1} & \textbf{3} & \textbf{1} & 0 & 0 & $-1$ \\
       &$\overline{N}$ & \textbf{1} & $\overline{\textbf{3}}$ & \textbf{1} & 0 & 0 &1\\
       &$\Sigma'$ & \textbf{1} & \textbf{8} & \textbf{1} & $0$ & $0$ & $0$ \\
        \hline 
        adjoint Higgses \cite{Cordova:2024ypu} & $\Sigma_\nu$ & \textbf{1} & \textbf{8} & $\textbf{2}$& $\frac{1}{2}$ & 0 & $-1$\\
        & $\Sigma_e$   & \textbf{1} & \textbf{8} & $\textbf{2}$& $-\frac{1}{2}$ & 0 & $-1$\\
        \hline
        loops \cite{Cordova:2024ypu,Delgado:2026lwj} & $\rho$ & \textbf{3} & \textbf{3} & \textbf{1} & $\frac{2}{3}$ & $-1$& $-1$\\
        \hline
    \end{tabular}
    \caption{Additional degrees of freedom to implement the spontaneous breaking of $\text{SU}(3)_H$ and realistic lepton flavor phenomenology.}
    \label{tab:breaking-fields}
\end{table}
\subsubsection{Electroweak scalars}

As far as the charged fermions are concerned, our electroweak doublets have the Yukawa structure of a `democratic' or Type-Z 3HDM \cite{Cree:2011uy}. As each type of charged fermion couples to a single Higgs doublet, this theory enjoys `natural flavor conservation' and there are no scalar-mediated tree-level FCNCs in this sector \cite{Glashow:1976nt,Paschos:1976ay}.

An attractive feature of inducing all three of $v_d,v_e,v_\nu$ by the Type II Seesaw mechanism is that we automatically approach the alignment limit as we take the additional doublets heavy. Indeed, to leading order in electroweak symmetry breaking the induced vevs are all proportional to $v_u$. A fluctuation in the light Higgs direction thus induces the same fractional change in each of these vevs, and we recover the SM relation between the fermion masses and their couplings to $h(125)$.

The main constraints on the scalar sector arise from the measured properties of $h(125)$ such as its couplings to fermions \cite{CMS:2026zxu}, as well as direct searches for additional scalars \cite{ATLAS:2024itc}, electroweak precision observables \cite{ParticleDataGroup:2026mpi}, and flavor processes especially $B \rightarrow X_s \gamma$ \cite{HeavyFlavorAveragingGroupHFLAV:2024ctg,Boto:2021qgu,Chakraborti:2021bpy,Akeroyd:2016ssd}. If the scalar couplings violate CP there are additional constraints from EDMs \cite{Logan:2020mdz,Boto:2024jgj}.

These constraints are readily accommodated in the decoupling regime we consider here. More generally, alignment can also be achieved without decoupling in the 3HDM \cite{Das:2019yad,Darvishi:2021txa}, and approximate custodial symmetry eases electroweak precision constraints \cite{Das:2022gbm}. It is possible to find acceptable spectra with additional scalars at hundreds of GeV (see, e.g.,~\cite{Chakraborti:2021bpy,Boto:2023nyi,Coleppa:2025qst,Batra:2025amk}). The allowed ranges depend on the details of the scalar potential.

We have thus far explained how to give different masses to the charged leptons and neutrinos, but have given precisely the same mass to the electron, muon and tau. To obtain the observed lepton masses and mixings we must spontaneously break $SU(3)_H$ and communicate this breaking to the Yukawa couplings. In the next section we introduce the scalars responsible for breaking $SU(3)_H$, which we can take to be neutral under both PQ and LPQ.

\subsection{Lepton flavor symmetry breaking}\label{sec:breaking}
Our scenario is based on the breaking pattern 
\begin{equation}\label{eq:transitions}
    \text{SU}(3)_H \overset{v_3}{\rightarrow} \text{U}(1)_{L_\mu - L_\tau} \overset{v_{\mu\tau}}{\rightarrow} \varnothing.
\end{equation}
We will achieve this with a real adjoint $\Sigma$ and two complex fundamentals $\phi, \chi$, with the vev structure, for example
\begin{equation} \label{eq:lfvevs}
    \langle \Sigma \rangle = v_3 \ \text{diag}(0,1,-1), \quad \langle \phi \rangle = v_3 \ (1,0,0)^T, \quad  \langle\chi\rangle = v_{\mu\tau} \ (0,0,1)^T,
\end{equation}
with $v_3 \gtrsim v_{\mu\tau}$, noting that much more general structures are allowed that lead to the same sequential pattern. The $\Sigma$ vev alone would only break $SU(3) \rightarrow U(1)^2$; the alignment of $\phi$ along the electron direction ensures only the $U(1)_{L_\mu - L_\tau}$ is unbroken, and is encouraged by a term $\phi^\dagger \Sigma^2 \phi = |\Sigma \phi|^2$ which vanishes if $\phi$ is an eigenvector of $\Sigma$ with zero eigenvalue. The orthogonality of $\chi$ with $\phi$ ensures it breaks the final $U(1)_{L_\mu - L_\tau}$ and is encouraged by the term $|\phi^\dagger \chi|^2$.

\subsubsection{Generating lepton textures} \label{sec:flav}

In the UV, lepton flavor unification implies that the Yukawa couplings $Y_\nu, Y_e$ are numbers, which equivalently means that the lowest-order Yukawa matrices are proportional to the identity. 
Our interest here is in the cosmological consequences of gauging
lepton flavor, and we will not commit to a particular mechanism
for communicating its spontaneous breaking to the leptons themselves.
For our numerical illustrations we use the minimal field content
and assume that the additional physics responsible for the lepton
textures does not qualitatively alter the instanton estimates or
introduce new interactions which substantially affect the thermal
history. We briefly discuss a few possible approaches toward a
realistic flavor model below.

\subsubsection*{Vector-like fermions}
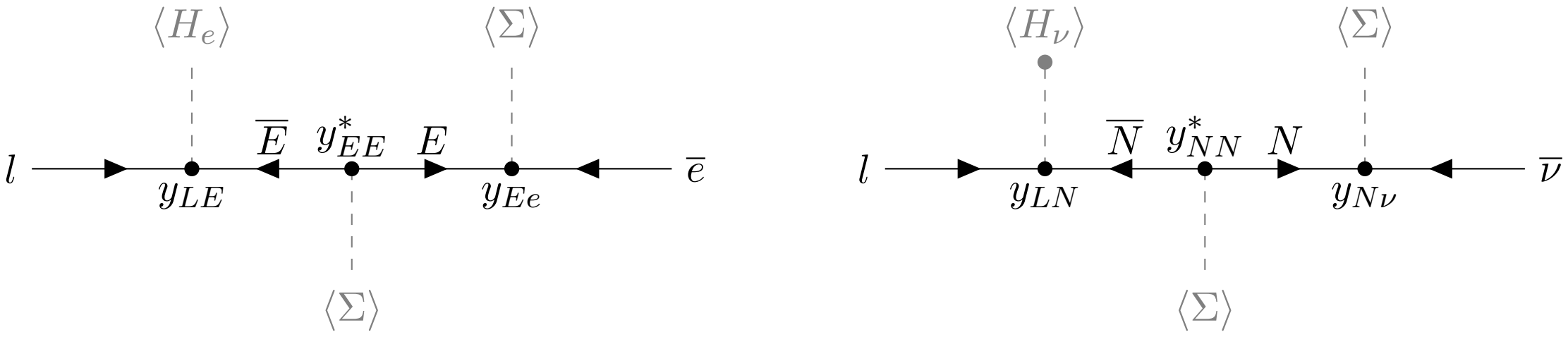
\begin{figure}[t!]
 \centering
  \tikzset{
  blackline/.style={thin, draw=black, postaction={decorate},
    decoration={markings, mark=at position 0.6 with {\arrow[black]{triangle 45}}}},
     grayline/.style={thin, draw=gray, postaction={decorate},
    decoration={markings, mark=at position 0.6 with {\arrow[gray]{triangle 45}}}},
    blueline/.style={thin, draw=blue, postaction={decorate},
    decoration={markings, mark=at position 0.6 with {\arrow[blue]{triangle 45}}}},
    redline/.style={thin, draw=red, postaction={decorate},
    decoration={markings, mark=at position 0.6 with {\arrow[red]{triangle 45}}}},
    greenline/.style={thin, draw=green, postaction={decorate},
    decoration={markings, mark=at position 0.6 with {\arrow[green]{triangle 45}}}},    
    graydashed/.style={dashed, draw=gray, postaction={decorate},
    decoration={markings}},
   yellowdashed/.style={dashed, draw=orange, postaction={decorate},
    decoration={markings}},
    photon/.style={decorate, draw=red,
    decoration={coil,amplitude=12pt, aspect=0}},
  gluon/.style={dashed, decorate, draw=black,
    decoration={coil, segment length=5pt, amplitude=8pt}},
  line/.style={thick, draw=black, postaction={decorate},
    decoration={markings}}
}

\begin{tikzpicture}[node distance=1cm and 1cm]

\coordinate[label = left: $l$] (start1);
\coordinate[right=6cm of start1,label=right: $\overline{e}$] (end);

\coordinate[right=1.5cm of start1, label=below: $y_{LE}$] (H1);
\coordinate[right=1.5cm of H1] (sigma1);
\coordinate[right=1.5cm of sigma1, label=below: $y_{Ee}$] (H2);

\coordinate[above=1cm of H1,label=above: $\color{gray} \braket{H_e}$] (vevH1);
\coordinate[above=1cm of H2, label = above: $\color{gray} \braket{\Sigma}$] (vevH2);
\coordinate[below=1cm of sigma1, label=below: $\color{gray} \braket{\Sigma}$] (vevH3);

\draw[blackline] (start1)   -- (H1);
\draw[blackline] (sigma1)   -- (H1);
\draw[blackline] (sigma1)   -- (H2);
\draw[blackline] (end)   -- (H2);

\draw[graydashed] (H1)   -- (vevH1);
\draw[graydashed] (H2)   -- (vevH2);
\draw[graydashed] (sigma1)   -- (vevH3);

\coordinate[right=0.75cm of H1, label=above: $\overline{E}$];
\coordinate[left=0.75cm of H2, label=above: $E$];

\fill (H1) circle (2pt);
\fill (H2) circle (2pt);
\fill (sigma1) circle (2pt);
\node[above,inner sep=3pt] at (sigma1) {$y_{EE}^*$};

\coordinate[right = 2 cm of end, label = left: $l$] (start2);
\coordinate[right=6cm of start2,label=right: $\overline{\nu}$] (end2);

\coordinate[right=1.5cm of start2, label=below: $y_{LN}$] (H1b);
\coordinate[right=1.5cm of H1b] (sigma1b);
\coordinate[right=1.5cm of sigma1b, label=below: $y_{N\nu}$] (H2b);

\coordinate[above=1cm of H1b,label = above: $\color{gray} \braket{H_\nu}$] (vevH1b);
\coordinate[above=1cm of H2b,label=above: $\color{gray} \braket{\Sigma}$] (vevH2b);
\coordinate[below=1cm of sigma1b,label=below: $\color{gray} \braket{\Sigma}$] (vevS1b);

\draw[blackline] (start2)   -- (H1b);
\draw[blackline] (sigma1b)   -- (H1b);
\draw[blackline] (sigma1b)   -- (H2b);
\draw[blackline] (end2)   -- (H2b);

\draw[graydashed] (H1b)   -- (vevH1b);
\draw[graydashed] (H2b)   -- (vevH2b);
\draw[graydashed] (sigma1b)   -- (vevS1b);

\coordinate[right=0.75cm of H1b, label=above: $\overline{N}$];
\coordinate[left=0.75cm of H2b, label=above: $N$];

\fill (H1b) circle (2pt);
\fill (H2b) circle (2pt);
\fill (sigma1b) circle (2pt);
\node[above,inner sep=3pt] at (sigma1b) {$y_{NN}^*$};
\fill[gray] (vevH1b) circle (2pt);

\end{tikzpicture}
  \caption{Diagrammatic representation of the correction to the charged  $(\textit{left})$ and neutral $(\textit{right})$ lepton masses from integrating out vector-like fermions in an illustrative extension of the mechanism of Ref.~\cite{Alonso-Alvarez:2021ktn}. Every insertion of $\braket{\Sigma}$ can also be replaced by a unit matrix in flavor space, or by the second adjoint $\braket{\Sigma'}$.}
  \label{fig:VL}
\end{figure}

Mixing with heavy vector-like fermions provides one way to communicate horizontal symmetry breaking to the lepton Yukawas. Ref.~\cite{Alonso-Alvarez:2021ktn} utilizes a triplet of vector-like right-handed charged leptons to transfer flavor breaking to the SM fermions at tree level, while obtaining neutrino masses and mixing through a separate Majorana sector. We can consider an analogous Dirac construction by introducing vector-like partners for both charged leptons and neutrinos, together with a second real adjoint $\Sigma'$ as listed in Tab.~\ref{tab:breaking-fields}. The two adjoints allow independent flavor structures in the charged and neutral sectors. To preserve the intermediate $U(1){L\mu-L_\tau}$ phase, both adjoint vevs must commute with its generator before the second transition; their misalignment can develop when this remaining symmetry is broken. The allowed interactions include
\begin{align}
    - \mathcal{L} &\supset E(\mu_{EE} \mathbf 1 + y_{EE} \Sigma+ y'_{EE} \Sigma') \bar E + E(\mu_{Ee} \mathbf 1 + y_{Ee} \Sigma + y'_{Ee} \Sigma') \bar e + y_{LE} H_e l \bar E    \\ &+ N(\mu_{NN} \mathbf 1 + y_{NN} \Sigma+ y_{NN}' \Sigma') \bar N + N(\mu_{N\nu} \mathbf 1 + y_{N\nu} \Sigma + y_{N\nu}' \Sigma') \bar \nu + y_{LN} H_\nu l \bar N  + \text{ h.c.} \nonumber
\end{align}
We call the quantities in parentheses, evaluated at the scalar vevs, $M_{EE}, M_{Ee}$, $M_{NN}, M_{N\nu}$, and we introduce $X_e = M_{EE}^{-1} M_{Ee}$ and $X_\nu = M_{NN}^{-1} M_{N\nu}$. Integrating out the heavy fermions at tree level and canonically normalizing the light fields gives the effective Yukawas coupling the light fermions to the Higgs as
\begin{align}
\mathcal Y_e
&=\left(Y_e\mathbf1-y_{LE}X_e\right)
  \left(\mathbf1+X_e^\dagger X_e\right)^{-\frac{1}{2}},\\[2mm]
\mathcal Y_\nu
&=\left(Y_\nu\mathbf1-y_{LN}X_\nu\right)
  \left(\mathbf1+X_\nu^\dagger X_\nu\right)^{-\frac{1}{2}},
\end{align}
to lowest order in electroweak vevs over heavy fermion scales.
For sufficiently general noncommuting adjoint vevs, these expressions allow charged-lepton mass hierarchies and nontrivial PMNS mixing. This illustrates a possible mechanism for generating lepton textures; we do not construct the requisite scalar potential nor perform a fit to the observed flavor parameters here.

With the charge assignments in Tab.~\ref{tab:breaking-fields}, the additional vectorlike pairs leave the PQ and LPQ anomaly coefficients unchanged. Their masses and interactions would nevertheless enter the matching of instanton effects and the finite-temperature dynamics. Quantifying these effects would require specifying a particular flavor completion and lies beyond the scope of this illustrative discussion.

\subsubsection*{Adjoint Higgses}

Another possibility to generate flavor significantly departing from the identity is to embed the Higgs bosons themselves in the flavor group as singlets plus adjoints, adapting the suggestion in Ref.~\cite{Cordova:2024ypu}. Introducing the adjoint doublets $\Sigma_e,\Sigma_\nu$ with the charges in Tab.~\ref{tab:breaking-fields} permits
\begin{equation}
-\mathcal L\supset
l\left(Y_e H_e\mathbf1+Y_e^{(8)}\Sigma_e\right)\bar e
+
l\left(Y_\nu H_\nu\mathbf1+Y_\nu^{(8)}\Sigma_\nu\right)\bar\nu
+\mathrm{h.c.},
\end{equation}
where all four Yukawa coefficients are flavor-independent numbers. The resulting mass matrices are
\begin{equation}
m_f=Y_f\langle H_f^0\rangle\mathbf1
+Y_f^{(8)}\langle\Sigma_f^0\rangle,
\qquad f=e,\nu.
\end{equation}
Couplings to the horizontal symmetry-breaking scalars can select nontrivial flavor orientations for the direction of the light electron-type Higgs. Suitable orientations and coefficients could accommodate hierarchical masses and lepton mixing, although neither follows automatically from the field content.

To retain the Type-II Dirac suppression of neutrino masses, the entire $H_\nu$--$\Sigma_\nu$ sector must have positive, large mass-squared eigenvalues and acquire only induced vevs. For example, the allowed terms
\begin{equation}
V\supset M_{\Sigma_\nu}^2
\text{Tr}(\Sigma_\nu^\dagger\Sigma_\nu)
+\left[
\kappa_8\sigma_\ell^2
\text{Tr}(\Sigma_\nu\Sigma_e)
+\mathrm{h.c.}
\right]
\end{equation}
induce an adjoint vev suppressed by $|\kappa_8\langle\sigma_\ell\rangle^2|/M_{\Sigma_\nu}^2$ relative to the charged-lepton adjoint vev. Taking the neutrino-Higgs-sector masses sufficiently large therefore suppresses both contributions to $m_\nu$.

These interactions illustrate the mechanism rather than a complete flavor model. Determining the vev alignments and fitting the observed flavor parameters require a specified scalar potential. This extension can preserve the qualitative cosmological mechanisms considered below although thermal rates may change, so we leave a quantitative analysis to a dedicated flavor completion and use the minimal scalar content for the calculations below.

\subsubsection*{Loops}
 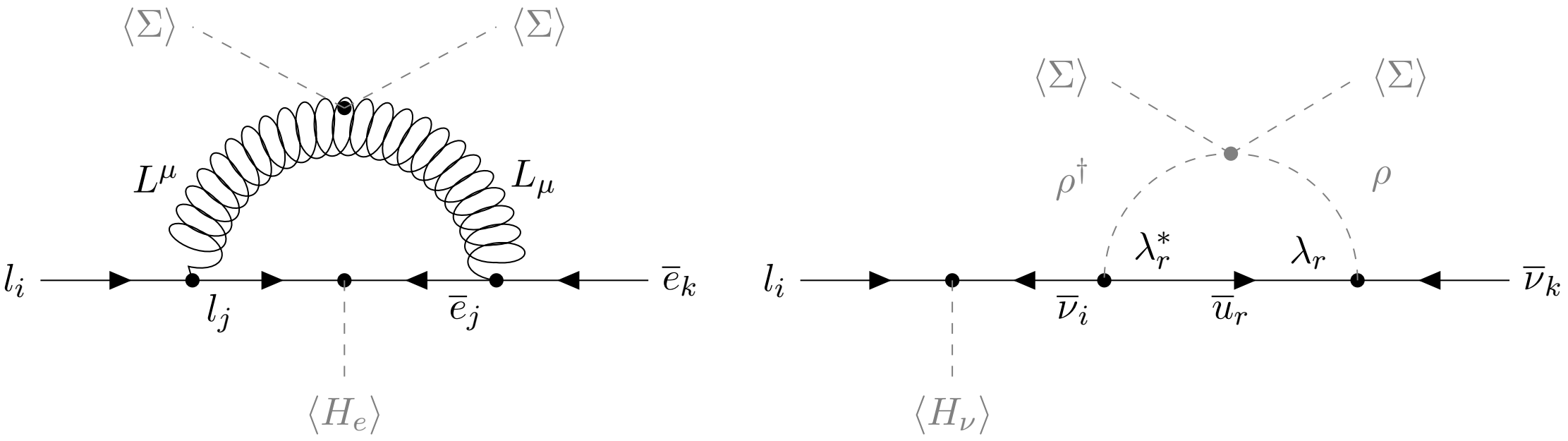
\begin{figure}[t!]
 \centering
  \scalebox{0.95}{\tikzset{
  blackline/.style={thin, draw=black, postaction={decorate},
    decoration={markings, mark=at position 0.6 with {\arrow[black]{triangle 45}}}},
    graydashedarrow/.style={dashed, draw=gray,  postaction={decorate},
    decoration={markings, mark=at position 0.6 with {\arrow[gray]{triangle 45}}}},
    graydashed/.style={dashed, draw=gray, postaction={decorate},decoration={markings}},
    photon/.style={decorate, draw=black,
    decoration={coil,amplitude=4pt, aspect=0}},
gluon/.style={decorate, draw=black,
    decoration={coil, segment length=5pt, amplitude=8pt}}
    }

\begin{tikzpicture}[node distance=1cm and 1cm]

\coordinate[label = left: $l_i$] (start1);
\coordinate[right=1.5cm of start1, label = below right :$l_j$] (vertex1);
\coordinate[right=1.5cm of vertex1] (vertex2);
\coordinate[right=1.5cm of vertex2, label = below left : $\overline{e}_j$] (vertex3);
\coordinate[right=1.5cm of vertex3,label =right: $ \overline{e}_k$] (end1);

\coordinate[above=1cm of vertex1, label = left :$L^\mu$] (H1);
\coordinate[above=1cm of vertex3, label = right :$L_{\mu}$] (H1);

\coordinate[below=1cm of vertex2, label = below: $\color{gray}\braket{H_e}$] (Higgs1);
\coordinate[above=1.7cm of vertex2] (vertex4);
\coordinate[above=2.5cm of vertex1, label = left: $\color{gray}\braket{\Sigma}$] (Higgs2);
\coordinate[above=2.5cm of vertex3, label = right: $\color{gray}\braket{\Sigma}$] (Higgs3);

\fill (vertex1) circle (2pt);
\fill (vertex2) circle (2pt);
\fill (vertex3) circle (2pt);
\fill (vertex4) circle (2pt);

\draw[blackline] (start1)   -- (vertex1);
\draw[blackline] (vertex1)   -- (vertex2);
\draw[blackline] (vertex3) -- (vertex2);
\draw[blackline] (end1) -- (vertex3);
\draw[gluon] (vertex3) arc[start angle=0, end angle=180, radius=1.5];

\draw[graydashed] (vertex2) -- (Higgs1);
\draw[graydashed] (vertex4) -- (Higgs2);
\draw[graydashed] (vertex4) -- (Higgs3);

\coordinate[right = 1.5 cm of end1, label = left: $l_i$] (start1b);
\coordinate[right=1.5cm of start1b] (vertex1b);
\coordinate[right=1.5cm of vertex1b, label = below left : $\overline{\nu}_i$] (vertex2b);
\coordinate[right=2.5cm of vertex2b] (vertex3b);

\coordinate[right=1.5cm of vertex3b, label = right: $\overline{\nu}_k$] (end1b);

\coordinate[right=1.25cm of vertex2b] (dummy1);
\coordinate[above=1.25 cm of dummy1] (vertex4b);

\coordinate[below= 1.25 cm of vertex4b, label = below: $\overline{u}_r$] (u1);

\coordinate[above=2 cm of vertex2b, label =left: $\color{gray} \braket{\Sigma}$] (Higgs2b);
\coordinate[above=2 cm of vertex3b, label = right: $\color{gray} \braket{\Sigma}$] (Higgs3b);

\coordinate[above=1 cm of vertex2b, label =left: $\color{gray} \rho^\dagger$] (rho1);
\coordinate[above=1cm of vertex3b, label = right: $\color{gray} \rho$] (rho2);

\coordinate[below=1cm of vertex1b, label = below: $\color{gray}\braket{H_\nu}$] (Higgs1b);

\fill (vertex1b) circle (2pt);
\fill (vertex2b) circle (2pt);
\fill (vertex3b) circle (2pt);
\node[above right,xshift=5pt,inner sep=3pt] at (vertex2b) {$\lambda_r^*$};
\node[above left,xshift=-5pt,inner sep=3pt] at (vertex3b) {$\lambda_r$};
\fill[gray] (vertex4b) circle (2pt);

\draw[blackline] (start1b)   -- (vertex1b);
\draw[blackline] (vertex2b)   -- (vertex1b);
\draw[blackline] (vertex2b)   -- (vertex3b);
\draw[blackline] (end1b)   -- (vertex3b);
\draw[graydashed] (vertex1b) -- (Higgs1b);
\draw[graydashed] (vertex3b) arc[start angle=0, end angle=180, radius=1.25];
\draw[graydashed] (vertex4b) -- (Higgs2b);
\draw[graydashed] (vertex4b) -- (Higgs3b);

\end{tikzpicture}}  

  \caption{Diagrammatic representation of the loop corrections needed to generate realistic lepton flavor in the model of Ref.~\cite{Cordova:2024ypu}. The \textit{left} diagram exists both for charged and neutral leptons and skews their Yukawa matrices away from the identity matrix via a loop of the lepton-flavor gauge bosons $L_\mu$. The \textit{right} diagram exists only for the neutral leptons and misaligns the neutrino and charged-lepton Yukawa matrices via the loop involving the colored scalar $\rho$, allowing an independent flavor structure and potentially leptonic CP violation.}
  \label{fig:flavor-loops}
\end{figure}

Finally, we can attempt to communicate spontaneous flavor breaking radiatively, without introducing additional fermions, and Ref.~\cite{Cordova:2024ypu} explored such a mechanism. Threshold corrections involving the heavy horizontal gauge bosons and symmetry-breaking scalars can generate nontrivial Yukawa textures. However, the leading purely horizontal gauge corrections act identically on the charged and neutral leptons and therefore do not by themselves generate the required misalignment.

An additional interaction distinguishing the two sectors can provide an independent flavor structure. For example, a colored scalar $\rho\sim(\mathbf3,\mathbf1,2/3;\mathbf3)$ can couple $\overline{\nu}$ to $\overline{u}$ as
\begin{align}
-\mathcal L &\supset
\sum_{r=1}^{3}\lambda_r,\rho^{ai}\bar u_{ra}\bar\nu_i
+\text{ h.c.},\\
V &\supset
(\rho^a)^\dagger
\mathcal M_\rho^2(\Sigma,\phi,\chi)\rho^a,
\end{align}
where $r$ labels quark generations, $a$ is a color index and $\mathcal M_\rho^2$ is a Hermitian matrix in lepton-flavor space. The $\rho$ interactions with the flavor-breaking sector can generate neutrino-specific threshold corrections, allowing misalignment and, with suitable complex flavor structures, leptonic CP violation. Such an interaction also arises naturally in quark-lepton color-flavor unification~\cite{Delgado:2026lwj}.

This construction illustrates a possible origin of flavor breaking, rather than a complete model of the observed lepton spectrum. In particular, small corrections to Yukawa matrices originally proportional to the identity cannot reproduce the charged-lepton hierarchy; doing so requires additional structure or effects beyond a small perturbative correction. The cosmological effects of the additional scalar, including its effects on right-handed-neutrino thermal contact, would also depend on the details of the implementation.

\subsubsection{Charged lepton flavor violation (CLFV)}

Here we briefly discuss the constraints on charged lepton flavor violation in our model. In the decoupling regime considered above the additional electroweak doublets can be sufficiently heavy that their contributions to low-energy flavor observables are negligible (see e.g.~Ref.~\cite{Bertuzzo:2015ada} for general constraints on neutrinophilic Higgs models). We therefore focus our discussion on the lepton flavor gauge bosons.

In the flavor basis of Eq.~\eqref{eq:lfvevs}, there are six off-diagonal $SU(3)_H$ generators forming three flavor-changing pairs, and two diagonal Cartan generators. As emphasized above, however, these vevs are not a full theory of flavor. We therefore consider heavy gauge boson exchange allowing for general couplings to the leptons, which can arise from mass mixing among the heavy vectors and/or misalignment of the lepton mass basis with the gauge boson mass basis.

We denote the heavy vectors by $A^A_\mu$, $A=1,\ldots,8$, with masses $M_A$ and couplings to the charged leptons
\begin{equation}
    \mathcal{L} \supset g_3 \sum_A A^A_\mu \bar L_i \gamma^\mu \left[(G_A^L)_{ij} P_L + (G_A^R)_{ij} P_R\right] L_j,
\end{equation}
where $L_i$, $i=e,\mu,\tau$, are now Dirac fermion mass eigenstates. The chiral couplings $G_A^{L,R}$ are Hermitian matrices containing the rotations of both the vectors and the leptons. For simplicity we take $v_{\mu\tau}=v_3$, so that all eight gauge bosons have masses of the same order. Integrating out the heavy vectors leads to generic four-Fermi interactions
\begin{gather}
    \mathcal{L} \supset -\frac{c^{X,Y}_{ij,kl}}{2v_3^2} (\bar L_i \gamma_\mu P_X L_j)(\bar L_k \gamma^\mu P_Y L_l), \qquad X,Y=L,R \\
    \text{where} \qquad c_{ij,kl}^{X,Y} = v_3^2 g_3^2 \sum_A \frac{1}{M_A^2} (G_A^X)_{ij}(G_A^Y)_{kl}.
\end{gather}
The factor of $1/2$ accounts for summing over both orderings of the currents. Analogous operators involving neutrinos arise as well.

In Sec.~\ref{sec:Neff} we will find that the contribution of the right-handed neutrinos to dark radiation motivates lepton flavor breaking scales of at least a few PeV if we wish them to decouple above the electroweak scale. We therefore evaluate the experimental constraints at the representative scale $v_3=v_{\mu\tau}=2$ PeV. This immediately puts us well beyond the reach of many of the usual probes of new leptonic interactions. For example, constraints on these operators from \texttt{LEP} searches \cite{ALEPH:2013dgf}, lepton flavor universality \cite{HeavyFlavorAveragingGroupHFLAV:2024ctg}, and electroweak precision observables \cite{ParticleDataGroup:2026mpi} probe scales of a few to order ten TeV \cite{Falkowski:2015krw,Buras:2021btx}, and the contribution to $(g-2)_\mu$ will be negligible \cite{Alonso-Alvarez:2021ktn}.

Searches for rare decays are considerably more sensitive. For example, comparing the four-Fermi operators mediating $\mu\rightarrow 3e$ to those responsible for ordinary muon decay, we find \cite{Buras:2021btx}
\begin{align}
    \text{Br}(\mu \rightarrow 3e) = \frac{C_{e\mu,ee}}{8G_F^2 v_3^4} \simeq 5 \times 10^{-17} \left(\frac{2\,\text{PeV}}{v_3}\right)^4 C_{e\mu,ee},
\end{align}
where $C_{e\mu,ee} = 2(|c^{L,L}_{e\mu,ee}|^2 + |c^{R,R}_{e\mu,ee}|^2) + |c^{L,R}_{e\mu,ee}|^2 + |c^{R,L}_{e\mu,ee}|^2$, with the relative factors of two accounting for identical particles in the final state. For $C_{e\mu,ee}=1$ this is safely below the current upper limit of $10^{-12}$ from \texttt{SINDRUM} \cite{SINDRUM:1987nra}, and a factor of twenty below the projected $10^{-15}$ Phase I sensitivity of \texttt{Mu3e} \cite{Amarinei:2025ntv}.

Another very sensitive probe is $\mu\rightarrow e\gamma$, where the dominant contribution can come from a loop with an internal heavy vector and tau lepton, with branching ratio \cite{Buras:2021btx}
\begin{align}
    \text{Br}(\mu \rightarrow e\gamma) \simeq \frac{3\alpha_{\rm EM}}{4\pi} \frac{m_\tau^2}{m_\mu^2} \frac{C_{e\tau,\tau\mu}}{G_F^2 v_3^4} \simeq 2 \times 10^{-16} \left(\frac{2\,\text{PeV}}{v_3}\right)^4 C_{e\tau,\tau\mu},
\end{align}
where $C_{e\tau,\tau\mu} = |c^{L,R}_{e\tau,\tau\mu}|^2 + |c^{R,L}_{e\tau,\tau\mu}|^2$. The presence of both left- and right-handed couplings allows the requisite chirality flip to occur on the internal tau line. For $C_{e\tau,\tau\mu}=1$ this is safely below the current upper limit of $1.5\times10^{-13}$ from \texttt{MEG II} \cite{Oya:2026qex,MEGII:2025gzr} and remains about an order of magnitude below the projected sensitivity of a few $\times10^{-15}$ of a proposed experiment at the \texttt{HIMB} facility \cite{Cattaneo:2025bnk}. Nuclear $\mu\rightarrow e$ conversion is suppressed as the lepton flavor gauge bosons do not couple directly to quarks, and is well below present limits \cite{Buras:2021btx,Crivellin:2017rmk,SINDRUMII:2006dvw}.

It is nevertheless interesting how close forthcoming generations of CLFV experiments come to probing the scales suggested by cosmology. Given the fourth-power dependence of these branching ratios on the flavor breaking scale, an order of magnitude in branching ratio amounts to less than a factor of two in $v_3$.

Finally we note that the same gauge boson loops can also give rise to an electron EDM if the couplings are complex. The leading contribution is \cite{Lavoura:2003xp}
\begin{align}
    d_e \simeq e\frac{m_\tau}{8\pi^2 v_3^2} \text{Im}[c^{L,R}_{e\tau,\tau e}] \simeq 1.1 \times 10^{-28}\,e\,\text{cm} \left(\frac{2\,\text{PeV}}{v_3}\right)^2 \text{Im}[c^{L,R}_{e\tau,\tau e}].
\end{align}
The stringent experimental constraint $|d_e|\lesssim 4\times10^{-30}\,e\,\text{cm}$ \cite{Roussy:2022cmp} thus imposes a nontrivial constraint even at such a high scale, $|\text{Im}[c^{L,R}_{e\tau,\tau e}]|\lesssim 0.036$ at $v_3=2$ PeV. So while we can readily accommodate the constraints on charged lepton flavor violation at the cosmologically interesting scale, we already have some reason to take an interest in the CP structure of our theory of lepton flavor.

\section{Lepto-axion} \label{sec:leptoAxion}

\subsection{Who are those axions?}\label{sec:2axions}

Our model has six neutral pseudoscalar modes, one each from the six scalars which condense $H_u, H_d, \sigma_q, H_\nu, H_e, \sigma_\ell$, which means that the relevant field space is the six-torus $T^6$. In this space of pseudoscalars, we want to understand which directions correspond to hypercharge, Peccei-Quinn, and Lepto-Peccei-Quinn transformations; which linear combinations of the pseudoscalar modes act as coordinates along these directions, to be identified with the longitudinal mode of the Z-boson $y$, the axion $a$, and the lepto-axion $b$, in addition to the three massive fields $\chi_r$; and which combinations are the light pseudoscalar mass eigenstates. 

We recently considered a covariant construction of the DFSZ axion mode in \cite{Choi:2026oqz} which relied on shortcuts present in the single-axion case to use ordinary Euclidean vector notation---what we called a `baby version' of field space. In the multi-axion and multi-anomaly case, the directions selected by the global symmetries may not be orthogonal. Then the coordinates which diagonalize the anomaly couplings to the instanton densities can undergo kinetic mixing, and differ from the mass eigenstates. In this section we wish to introduce some basic concepts needed to deal with this kinetic mixing using an `adolescent version' of field space, which will be more than we strictly need but we hope invites a more mature use of field space in studies of more general axion theories.

Our main requirement to distinguish $a$ and $b$ is that each controls one of the anomalous phases coupled to the instanton densities. PQ and LPQ transformations will act on the scalar field space 
\begin{equation} \label{eq:axionxforms}
    a \rightarrow a + \alpha_{\rm PQ} f_a, \qquad b \rightarrow b + \alpha_{\rm LPQ} f_b
\end{equation}
with $f_a, f_b$ the `decay constants' which characterize the size of the field space along these compact directions, in that $\oint (da/2\pi) \in f_a \mathbb{Z}$, $\oint (db/2\pi) \in f_b \mathbb{Z}$.\footnote{This relation can change when there is nontrivial global structure between the PQ symmetry and a gauge symmetry, as in \cite{Choi:2026oqz}. There is no nontrivial global structure in the quartic DFSZ models we consider here.} 

We want to find couplings of the pseudoscalars to the instanton densities as 
\begin{equation} \label{eq:axionphases}
    \mathcal{L} \supset  \frac{\text{Tr} G^{\mu\nu} \tilde{G}_{\mu\nu}}{16 \pi^2}\left(\mathcal{A}_{\rm PQ} \frac{a}{f_a} + \text{ heavy modes}\right)  + \frac{\text{Tr} H^{\mu\nu} \tilde H_{\mu\nu}}{16 \pi^2}\left(\mathcal{A}_{\rm LPQ} \frac{b}{f_b} + \text{ heavy modes}\right),
\end{equation}
where the axion fields couple through the quantized anomaly coefficients. We note that the couplings of the heavy modes to the instanton densities can be general real numbers, as the classically massive coordinates will in general point along irrational, effectively-noncompact directions on the field space torus.

In this language we will understand the symmetry generators in Eq.~\eqref{eq:axionxforms} as vectors, the anomalous phases in Eq.~\eqref{eq:axionphases} as covectors, and the field space metric as arising from the kinetic terms for the pseudoscalars. Pairings between vectors and covectors are independent of the metric, so give quantized couplings; the metric will allow us to identify the eaten Goldstone of the Z, to identify the decay constants $f_a, f_b$ and heavy pseudoscalar masses, and crucially to deal with kinetic mixing.

The geometry of scalar field space has received considerable attention in recent years \cite{Alonso:2016oah}, and the importance of the field space metric in understanding axion theories is well appreciated \cite{Choi:2019ahy,Fraser:2019ojt}. In studying an effective theory of several axions we might take as our starting point a set of periodic fields, their kinetic matrix and their couplings to the instanton densities. How are we to determine all these data given a UV theory with some large number of complex scalars? And having identified the space of light pseudoscalars, how are we to distinguish one axion from another?

Here we give a pedagogical account of the construction of the multi-axion field space directly from the geometry of the UV scalar field space. Our model will provide a sufficiently nontrivial example to illustrate the utility of distinguishing vectors from covectors. See the recent paper by Lei and Cui \cite{Lei:2026cbn} for a complementary treatment of axion identification in theories with multiple phases and a single light axion.

\subsubsection{The ultraviolet field space}
With our assumption of CP conservation in the scalar sector, the neutral pseudoscalars decouple from the radial modes at quadratic order. Fixing the latter to their vevs we can perform a polar decomposition
\begin{equation}
    H_u = \frac{v_u}{\sqrt{2}} e^{i \theta_u}, \ H_d = \frac{v_d}{\sqrt{2}} e^{i \theta_d}, \ \sigma_q = \frac{v_q}{\sqrt{2}} e^{i \theta_q}, \ H_\nu = \frac{v_\nu}{\sqrt{2}} e^{i \theta_\nu}, \ H_e = \frac{v_e}{\sqrt{2}} e^{i \theta_e}, \ \sigma_\ell = \frac{v_\ell}{\sqrt{2}} e^{i \theta_\ell}. 
\end{equation}
We arrange the dimension-one fields into coordinates on the field space of canonically normalized pseudoscalars
\begin{equation}
    \vartheta^i = (v_u \theta_u , v_d \theta_d, v_q \theta_q, v_\nu \theta_\nu, v_e \theta_e, v_\ell \theta_\ell)^i,
\end{equation}
where $\vartheta^i$ are locally Cartesian coordinates on the torus along the six scalar phases, with the origin at the vacuum. A small translation $\delta \vartheta^i$ is a vector giving a displacement in field space.

This allows us to write the neutral pseudoscalar kinetic terms compactly as 
\begin{equation}
    \mathcal{L}_{\rm kin} = \frac{1}{2} g_{ij}\partial_\mu \vartheta^i \partial^\mu \vartheta^j, \qquad g_{ij} = \delta_{ij}.
\end{equation}
Here we start with the diagonal Euclidean metric because our UV theory contains canonically normalized kinetic terms for each of the scalars. The metric $g_{ij}$ from the kinetic terms defines an inner product in the field space, giving notions of lengths and angles. Considering nonorthogonal basis vectors will lead to nondiagonal $g_{ij}$, and this will indeed be the case in the `anomaly basis' where the couplings to the instanton densities are diagonalized, although the geometry is still flat.

The symmetry transformations are implemented by displacement vectors of charges times vevs,
\begin{align} 
    Y^i &= \frac{1}{2}( v_u, -v_d, 0, v_\nu, -v_e, 0)^i,\\
    X^i &= (-  v_u, -v_d, v_q, 0,0,0)^i, \label{eq:Xvec} \\
    L^i &= (0,0,0, - v_\nu, - v_e, v _\ell)^i, \label{eq:Lvec} 
\end{align}
giving the transformations
\begin{equation}
    \vartheta^i \rightarrow \vartheta^i + \alpha_{Y} Y^i + \alpha_{\rm PQ} X^i + \alpha_{\rm LPQ} L^i.
\end{equation}
In the geometric language, we have e.g. $\delta \vartheta^i = X^i \delta \alpha_{\rm PQ}$ with $X^i$ indeed giving the direction and size of the displacement under a PQ transformation.

We want to find a more useful set of coordinates on the field space manifold with a clearer physical interpretation,
\begin{equation}
    \varphi^I = (y,a,b,\chi_1, \chi_2, \chi_3)^I,
\end{equation}
where we identify $y$ as the pseudoscalar eaten by the $Z$ boson, and $a, b$ as the axion and lepto-axion degrees of freedom, which appear in front of the $SU(3)_C$ and $SU(3)_H$ topological densities respectively. $\chi_r$ are the classically massive degrees of freedom. We'll refer to this as the `anomaly basis', and take the index $I = y,a,b,\chi_r$. 

\subsubsection{Identifying the axion directions}

\begin{figure}
    \centering
    \includegraphics[width=0.75\linewidth]{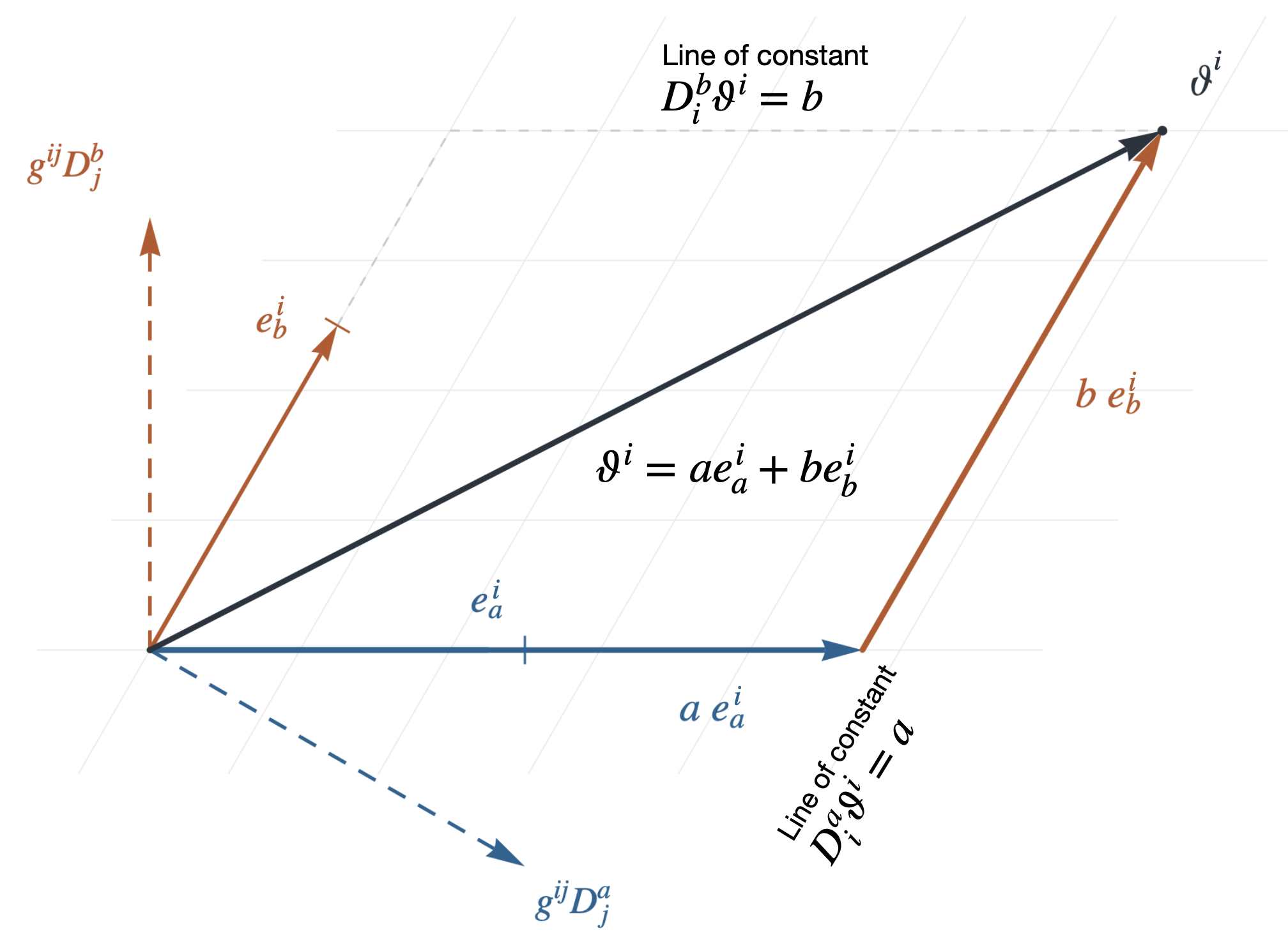}
    \caption{The displacement vector $\vartheta^i$ is decomposed along the $e^i_a$ and $e^i_b$ basis vectors, with the coordinates $a$ and $b$ respectively. The gray lines are lines of constant coordinate value. $D^I_j$ is the dual basis covector with the defining property $D^I_i E^i_J = \delta^I_J$ as in Eq.~\eqref{eq:dualbasis}. Raising the index of the dual basis covector $g^{ij} D_j^{a,b}$ gives the normal vector to surfaces of constant $a,b$ respectively. Thus they may be used to extract the coordinates $a,b$ from the displacement vector, $D^{a,b}_i \vartheta^i = a,b$ (Eq.~\eqref{eq:extraction}).}
    \label{fig:Extraction}
\end{figure}

To define these coordinates, we will construct a corresponding set of basis vectors in field space and write
\begin{equation}
\vartheta^i
=y e_y^i + a e_a^i + b e_b^i
+\sum_{r=1}^{3}\chi_r h_r^i
\end{equation}
Here $e_y^i,e_a^i,e_b^i$, and $h_r^i$ are the components of the new basis vectors expressed in the original coordinates, and the fields $y,a,b,\chi_r$ are the coefficients of the field configuration along those vectors. For example, changing $a$ while holding the other new coordinates fixed gives
\begin{equation}
\delta\vartheta^i=e_a^i\delta a.
\end{equation}
Thus $e_a^i$ specifies a direction in field space, while $a$ specifies the coordinate along that direction. See Fig.~\ref{fig:Extraction} for illustration. With nonorthogonal basis vectors, we cannot simply take an inner product $g_{ij} e^i_a \vartheta^j$ to find the coordinate $a$, as we could do in the single-axion case.

\begin{figure}
    \centering
    \includegraphics[width=0.75\linewidth]{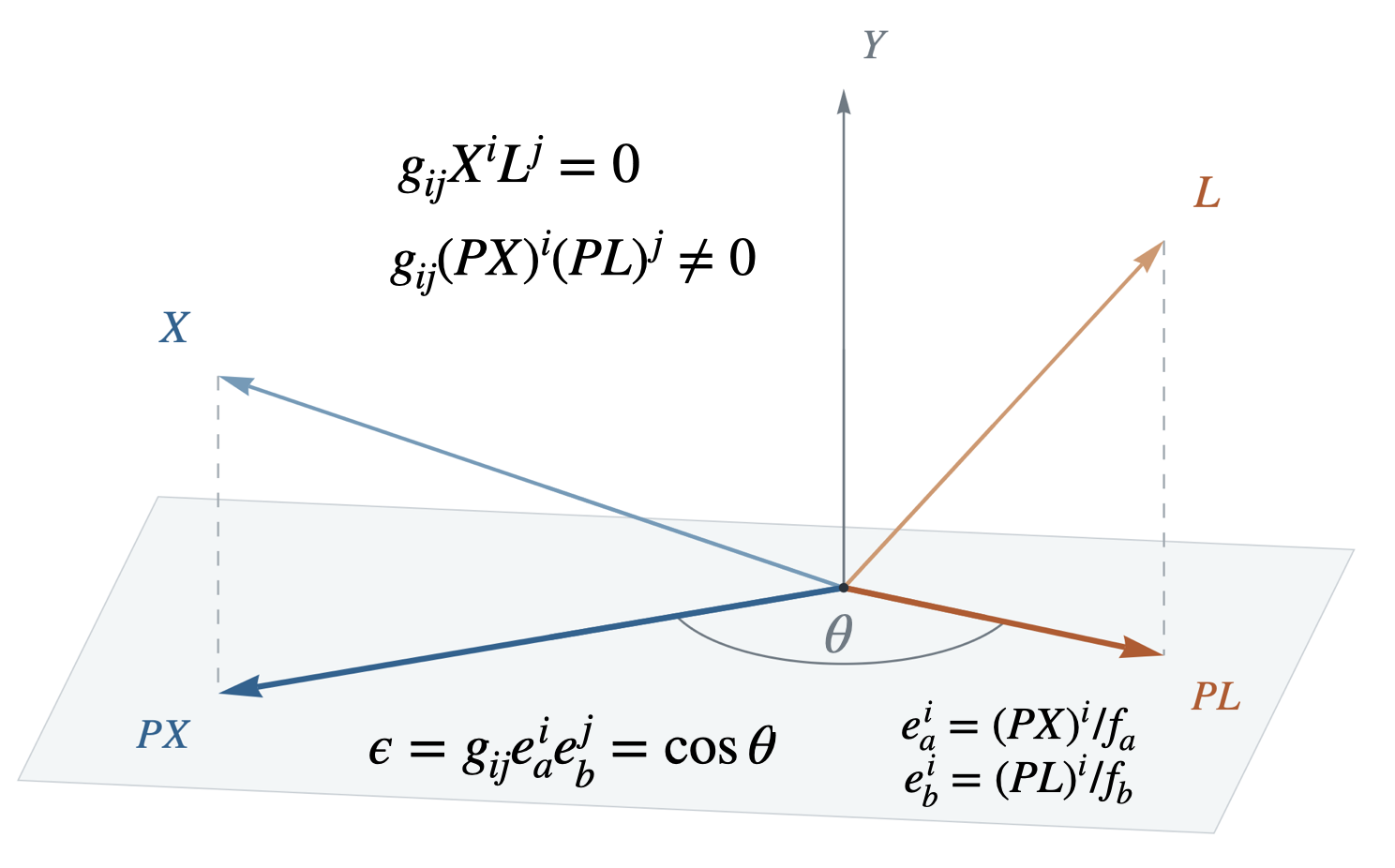}
    \caption{The PQ and LPQ vectors (Eqs.~\eqref{eq:Xvec} and \eqref{eq:Lvec}) are orthogonal, but the physical axionic directions are those projected away from the hypercharge vector (Eq.~\eqref{eq:axionicDirs}). Their overlap gives the kinetic mixing (Eq.~\eqref{eq:kinmixing}).}
    \label{fig:GaugeProjection}
\end{figure}

The structure of gauge symmetries is dictated by the couplings of fields to the gauge boson, so the unit vector in the field space direction of the Goldstone mode eaten by the $Z$ is fixed as
\begin{equation}
    e^i_y = \frac{Y^i}{|Y|}, \qquad |Y|^2 = g_{ij} Y^i Y^j.
\end{equation}
Then we can extract the coordinate field which has the following form
\begin{gather}
    y = g_{ij} e^{i}_y \vartheta^j = \frac{Z_\theta}{v_{\rm EW}}, \quad \text{defining } \ Z_\theta \equiv \left(v_u^2 \theta_u - v_d^2 \theta_d + v_\nu^2 \theta_\nu - v_e^2 \theta_e\right),
\end{gather}
For the axion and lepto-axion, we instead want to remove the part of the PQ and LPQ transformations which overlaps with the hypercharge direction, as we can always compensate for the transformation along this direction induced by a global symmetry transformation by using a gauge transformation. This will ensure the physical axionic directions are not charged under the continuous gauge symmetry. So we should form the orthogonal projector,
\begin{equation} \label{eq:projector}
    P^i_j = \delta^i_j - e_y^i e_{y,j}, \quad P^i_j e_y^j = 0, \quad P^i_k P^k_j = P^i_j,
\end{equation}
where $e_{y,j} = g_{ij} e_y^i$. Now we can find the unit vectors in the axion directions as 
\begin{equation} \label{eq:axionicDirs}
    e^i_a = \frac{1}{f_a} P^i_j X^j, \quad f_a^2 = g_{ij} (P^i_k X^k) (P^j_m X^m), \quad e^i_b = \frac{1}{f_b} P^i_j L^j, \quad f_b^2 = g_{ij} (P^i_k L^k) (P^j_m L^m),
\end{equation}
which is illustrated in Fig.~\ref{fig:GaugeProjection}, and note that this also ensures invariance of the description under reparametrizations of the global symmetries by the gauge symmetry e.g. $X^i \rightarrow X^i + c Y^i, c \in \mathbb{Z}$, which would be another equally good PQ symmetry. $f_a, f_b$, the axion `decay constants', are normalization scales for these symmetry directions ensuring that $e_a^i$ and $e_b^i$ are unit vectors. We define the auxiliary variables
\begin{equation}
    \Delta_Q^2 \equiv v_u^2 - v_d^2, \quad \Delta_L^2 \equiv v_\nu^2 - v_e^2
\end{equation}
to compactly give explicit formulae for the axion and lepto-axion directions,

\begin{alignat}{7}
    f_a e^i_a &= \Big( &&v_u \left[\frac{\Delta_Q^2}{v_{\rm EW}^2} - 1 \right], &  &- v_d \left[\frac{\Delta_Q^2}{v_{\rm EW}^2} + 1 \right], &  &v_q,  &  &v_\nu \frac{\Delta_Q^2}{v_{\rm EW}^2} , &  &- v_e \frac{\Delta_Q^2}{v_{\rm EW}^2}, &  &0\Big)^i, \\
    f_b e^i_b &= \Big( &&v_u \frac{\Delta_L^2}{v_{\rm EW}^2}, &  &-v_d \frac{\Delta_L^2}{v_{\rm EW}^2}, &  &0, &  &v_\nu \left[\frac{\Delta_L^2}{v_{\rm EW}^2} - 1\right], &  & -v_e \left[\frac{\Delta_L^2}{v_{\rm EW}^2} + 1\right], &  &v_\ell \Big)^i, \label{eq:leptoaxdir}
\end{alignat}
where 
\begin{equation}
    f_a^2 = v_q^2 + v_u^2 + v_d^2 - \frac{\Delta_Q^4}{v_{\rm EW}^2}, \qquad f_b^2 = v_\ell^2 + v_\nu^2 + v_e^2 - \frac{\Delta_L^4}{v_{\rm EW}^2}.
\end{equation}
Now we have identified the directions in field space along which the axionic fields alone are translated. This means these are the directions along which a PQ or LPQ symmetry transformation acts, after being compensated by a gauge transformation to remove the transformation along $e^i_y$. Note that when $\Delta_Q = 0$, $g_{ij} Y^i X^j = 0$ and so $P^i_k X^k = X^i$, and \textit{mutatis mutandis} for $\Delta_L = 0$. In these cases there is no gauge projection needed, so the PQ or LPQ directions remain quarkonic or leptonic respectively. Away from these special points, the gauge projection leads to an order-one coupling of the axion to the leptons and vice versa. As a result, the standard stellar cooling bounds will apply to the lepto-axion.

The basis is completed by three classically massive directions arising from explicit breaking terms in the scalar potential, which lead to a classical potential on the pseudoscalar field space. Each phase-dependent term in the scalar potential depends on a scalar function which is a sum of pseudoscalar phases, $\rho_{t,i} \vartheta^i$. This $\rho_{t,i}$ is naturally a covector, the coefficients of a linear function. Pairing this covector with a displacement vector gives the change of the function $\rho_{t,i} \delta \vartheta^i$, and note that this pairing does not require the metric. For example, the term $\kappa_{de} \sigma_q^\dagger \sigma_\ell H_d^\dagger H_e + \text{ h.c.}$ gives a term 
\begin{equation}
    V \supset V_{de} = \frac{1}{2} \kappa_{de} v_q v_\ell v_d v_e \cos(\rho_{de,i} \vartheta^i), \quad  \rho_{de,i}
=\left(0,-\frac1{v_d},-\frac1{v_q},0,\frac1{v_e},\frac1{v_\ell}\right)_i
\end{equation}
However for this exercise we care only about the quadratic fluctuations and we can compactly write the Hessian of the classical scalar potential around the vacuum.
\begin{equation}
\mathcal H_{\text{cl},ij}
\equiv\left.
\frac{\partial^2 V_{\rm cl}}
{\partial\vartheta^i\partial\vartheta^j}
\right|_{\rm vac} = \sum_t A_t \rho_{t,i} \rho_{t,j},
\end{equation}
where in the example above $A_{de} = -\frac{1}{2} \kappa_{de} v_q v_\ell v_d v_e$. 
The three preserved symmetry directions are zero modes of this Hessian as
\begin{equation}
\rho_{t i}Y^i
=\rho_{t i}X^i
=\rho_{t i}L^i=0 \ \forall t
\end{equation}
by the invariance of the potential under these symmetries. The classical potential lifts all three directions orthogonal to these, and the massive basis directions satisfy
\begin{equation}
\mathcal H_{ij}h_{r}^j
=m_r^2 g_{ij}h_{r}^j,
\qquad
g_{ij}h_{r}^i h_{s}^j=\delta_{rs}.
\end{equation}
We will not need the explicit massive components to identify the two axions. However, we must check that the smallest nonzero eigenvalue remains sufficiently large in the regime $v_\nu\ll v$, so that the small neutrino-sector vev does not introduce an additional pseudoscalar which is light compared to the electroweak scale. This can be checked numerically or by inspecting the $v_\nu \rightarrow 0$ limit of the Hessian to ensure the number of pseudoscalar zero modes does not change. This limit must be taken carefully, using the real and imaginary components of $H_\nu$ in order to avoid the coordinate singularity in the polar description. In our case, due to the large number of terms allowed in the potential Eq.~\eqref{eq:DFSZ4}, indeed this works out.

\subsubsection{Kinetic mixing and the axion fields}

Collecting these basis vectors as the columns of $E^i_I$, we can compactly write the change of variables into the new basis as
\begin{equation}
\vartheta^i=E^i_I\varphi^I.
\end{equation}
With the vevs fixed, this is simply a constant linear change of coordinates. If we plug into the kinetic terms we can find the metric in the new coordinates
\begin{equation}
    \mathcal{L}_{\rm kin} = \frac{1}{2} g_{IJ}\partial_\mu \varphi^I \partial^\mu \varphi^J, \qquad g_{IJ} = g_{ij} E^i_I E^j_J.
\end{equation}
In these coordinates the basis directions we constructed simply have Kronecker delta components, e.g. $e^I_a = \delta^I_a$.

While our scalar field spectrum contains the simplification that no fields have both PQ and LPQ charges and so $g_{ij} X^i L^j = 0$, this orthogonality is not true of their projections away from hypercharge, so they have a nonzero overlap,
\begin{equation}
\epsilon\equiv g_{ij}e_a^i e_b^j=g_{IJ} e^I_a e^J_b = g_{ab},
\end{equation}
see Fig.~\ref{fig:GaugeProjection} for illustration. $\epsilon$ is the off-diagonal component of the metric in the new $I,J$ basis, which means the kinetic terms of the axionic coordinates are 
\begin{equation}
    \mathcal{L}_{\rm kin}^{\rm axions} = \frac{1}{2} \partial_\mu a \partial^\mu a + \epsilon \partial_\mu a \partial^\mu b + \frac{1}{2} \partial_\mu b \partial^\mu b, \quad \text{ that is } g_{IJ} = \begin{pmatrix}
        1 & \epsilon \\ \epsilon & 1
    \end{pmatrix},
\end{equation}
in the $a,b$ subspace. The kinetic mixing is of size
\begin{equation} \label{eq:kinmixing}
    \epsilon = \frac{1}{f_a f_b} g_{ij} (PX)^i (PL)^j = - \frac{1}{f_a f_b |Y|^2} (g_{ij} Y^i X^j) (g_{lm} Y^l L^m) = - \frac{\Delta_Q^2 \Delta_L^2}{f_a f_b v_{\rm EW}^2}, 
\end{equation}
and we note $|\epsilon|\leq \frac{v_{\rm EW}^2}{v_q v_\ell}$ so it is small to the extent we have the usual singlet-doublet hierarchy.

Indeed, contracting the field expansion with the two unit vectors gives
\begin{equation}
g_{ij}e^i_a \vartheta^j=a+\epsilon b,
\qquad
g_{ij}e^i_b\vartheta^j=\epsilon a+b,
\end{equation}
so an inner product with one basis vector gives an admixture of both axionic coordinates, 
while the other components are absent by symmetry. The objects solving for one coordinate or the other are the covectors forming the so-called `dual basis' to the basis vectors $E^i_I$, collected into the rows of $D^I_i$ defined such that
\begin{equation} \label{eq:dualbasis}
    D^I_i E^i_J = \delta^I_J, \quad \varphi^I = D^I_i \vartheta^i.
\end{equation}
These have the property $D^a_i e^i_a = 1$ while for the other basis vectors e.g. $D^a_i e^i_b = 0$. $D^a_i \delta \vartheta^i$ measures the change in the coordinate $a$ along a displacement expressed in the Cartesian basis, so the constant $a$ surface lives along the other basis directions. We can solve for the dual basis simply using the metrics, $D^I_i = g^{IJ} g_{ij} E^j_J$, and find
\begin{equation}
    D^a_i = \frac{g_{ij}(e^i_a - \epsilon e^i_b)}{1 - \epsilon^2}, \quad D^b_i = \frac{g_{ij}(e^i_b - \epsilon e^i_a)}{1 - \epsilon^2},
\end{equation}
where by definition we then have 
\begin{equation} \label{eq:extraction}
    a = D^a_i \vartheta^i, \quad b = D^b_i \vartheta^i,
\end{equation}
which extract the axionic coordinates from a configuration vector (see Fig.~\ref{fig:Extraction}). We can use these to find the axionic fields in the original basis of pseudoscalar phases. When kinetic mixing vanishes ($\epsilon = 0$), simple inner products would instead suffice, so denote $a^{(0)} \equiv g_{ij} e^i_a \vartheta^j$, $b^{(0)} \equiv g_{ij} e^i_b \vartheta^j$. Explicitly the coordinates are
\begin{align}
a&=\frac{a^{(0)} - \epsilon b^{(0)}}{1-\epsilon^2} = a^{(0)} - \epsilon b^{(0)} + \mathcal{O} (\epsilon^2), \\ a^{(0)}  &= \frac{1}{f_a}  \left[v_q^2 \theta_q - v_u^2 \theta_u - v_d^2 \theta_d + (\Delta_Q^2 / v_{\rm EW}^2) Z_\theta \right] \\
b &=\frac{b^{(0)} - \epsilon a^{(0)}}{1-\epsilon^2} = b^{(0)} - \epsilon a^{(0)} + \mathcal{O} (\epsilon^2), \\ b^{(0)} &=  \frac{1}{f_b} \left[v_\ell^2 \theta_\ell - v_\nu^2 \theta_\nu - v_e^2 \theta_e + (\Delta_L^2 / v_{\rm EW}^2) Z_\theta \right]
\end{align}

\subsubsection{Anomaly phases}

Anomalous fermion field redefinitions move the pseudoscalar phases from the Yukawas to the topological terms and give
\begin{equation}
    \mathcal{L} \supset - N_g (\theta_u + \theta_d) \frac{\text{Tr} G^{\mu\nu} \tilde{G}_{\mu\nu}}{16\pi^2} - (\theta_\nu + \theta_e) \frac{\text{Tr} H^{\mu\nu} \tilde{H}_{\mu\nu}}{16\pi^2},
\end{equation}
with $H_{\mu\nu}$ the field strength of $SU(3)_H$. 

We can most easily find the components of these along the classically massless fields by working in the original coordinates and writing these phases as 
\begin{align}
    \Phi_C &= c_{Ci} \vartheta^i, \quad c_{Ci} = -N_g \left(\frac{1}{v_u}, \frac{1}{v_d}, 0, 0, 0, 0\right)_i \\
    \Phi_H &= c_{Hi} \vartheta^i, \quad c_{Hi} = -\left(0,0, 0, \frac{1}{v_\nu}, \frac{1}{v_e}, 0\right)_i   
\end{align}
where the $c_i$ are covectors measuring the changes under field displacements, with for example $c_{Ci} \delta \vartheta^i = c_{Ci} X^i \alpha_{\rm PQ}$ the response of the QCD anomalous phase under a Peccei-Quinn transformation by an angle $\alpha_{\rm PQ}$. The anomalous phases are of course independent of the field space coordinates so we can express $c_{Ci} \vartheta^i = c_{Ci} E^i_I \varphi^I \equiv c_{CI} \varphi^I$. Then we may simply calculate the couplings to the axions in our anomaly basis.

First note by gauge invariance $c_{Cy} = c_{Ci}e^i_y = 0$ and likewise for $c_{Hy}$. Then since the projected $(PX)^i, (PL)^i$ differ from the charge vectors only by a multiple of $e^i_y$, we have
\begin{align}
    c_{Ca} &= c_{Ci} e^i_a = \frac{1}{f_a} c_{Ci} P^i_j X^j = \frac{1}{f_a} c_{Ci} X^i = \frac{2 N_g}{f_a}, \\ c_{Cb} &= \frac{1}{f_b}c_{Ci} L^i = 0, \\ 
    c_{Ha} &= \frac{1}{f_a} c_{Hi} X^i = 0, \\  c_{Hb} &= c_{Hi} e^i_b = \frac{1}{f_b} c_{Hi} P^i_j L^j = \frac{1}{f_b} c_{Hi} L^i = \frac{2}{f_b}.
\end{align}
The full phases in the anomaly basis are then 
\begin{equation}
    \Phi_C = \frac{2N_g}{f_a} a + \sum_r(c_{Ci} h^i_r) \chi_r, \quad \Phi_H = \frac{2}{f_b} b + \sum_r(c_{Hi} h^i_r) \chi_r.
\end{equation}
Restricting to the axions, we have 
\begin{equation}
    \mathcal{L} \supset 6 \frac{a}{f_a} \frac{\text{Tr} G^{\mu\nu} \tilde{G}_{\mu\nu}}{16\pi^2} + 2 \frac{b}{f_b} \frac{\text{Tr} H^{\mu\nu} \tilde{H}_{\mu\nu}}{16\pi^2},
\end{equation}
with the expected integral anomaly coefficients. 

We note that these results are independent of our initial choice of PQ and LPQ charges. Restricted to the classically massless submanifold, any admixture of hypercharge is clearly taken care of by our projection, but furthermore $e_b$ is physically singled out as the direction in field space along which $\Phi_C$ remains invariant, and likewise $e_a$ is the direction along which $\Phi_H$ does not change. Then the dual covectors $D^a, D^b$, which determine the coordinates $a, b$, are also independent of the initial global symmetry parameterization. The fractions $\mathcal{A}_{\rm PQ}/f_a, \mathcal{A}_{\rm LPQ}/f_b$ are also invariant, although the individual factors may depend on the parameterization, as discussed in \cite{Choi:2026oqz}.

After the spontaneous breaking $\text{SU}(3)_H \rightarrow \text{U}(1)_{L_\mu - L_\tau}$, the leptonic topological term becomes
\begin{align}\label{eq:abelian-anomalies}
  \mathcal{L} \supset 4 \frac{b}{f_b}  \frac{L_{\mu\nu} \tilde{L}^{\mu\nu}}{16 \pi^2}
\end{align}
where the normalized $\mu - \tau$ gauge field is given by $L_\mu = H_\mu^3/2$ in terms of the non-Abelian $SU(3)_H$ fields, so that $\int \frac{L_{\mu\nu} \tilde{L}^{\mu\nu}}{16 \pi^2} \in \mathbb{Z}$. The anomaly coefficient in the $U(1)$ phase is double that in the non-Abelian phase because a non-Abelian fundamental fermion has one zero mode in an instanton background, and decomposes into a pair of Abelian $|\text{charge}|=1$ fermions which each have one zero-mode in an Abelian instanton background.

\subsubsection{Mass eigenstates}

The axion $a$ and lepto-axion $b$ defined above diagonalize the anomaly phases, but kinetically mix with each other. If we wish, we can canonically normalize the fields and diagonalize the mass matrix. These coordinates get a mass only through the nonperturbative gauge theory effects of $SU(3)_C, SU(3)_H$ respectively. To the extent the massive pseudoscalars are much heavier than the instanton scales, at leading order the potential in the light eigenspace is 
\begin{gather}
    V = V_C\left(6 \frac{a}{f_a}\right) + V_H\left(2 \frac{b}{f_b}\right), \label{eq:axpot}\\
    \mathcal{H}_{aa} = 36 \frac{\Lambda_{\rm QCD}^4}{f_a^2} \equiv \mu_a^2, \quad \mathcal{H}_{bb} = 4 \frac{\Lambda_{H}^4}{f_b^2} \equiv \mu^2_b, \quad \mathcal{H}_{ab} = 0,
\end{gather}
where $\mathcal{H}_{IJ} = E^i_I E^j_J \mathcal{H}_{ij}$ is the Hessian in the anomaly basis, and $\Lambda_{\rm QCD}^4 \equiv V''_C(0), \Lambda_H^4 \equiv V_H''(0)$. To find the massive modes $\tilde{a}, \tilde{b}$ we want to translate the coordinates into the mass basis $\varphi^I = y \delta^I_y + \tilde{a} e^I_{\tilde{a}} + \tilde{b} e^I_{\tilde{b}} + \cdots$. The linearized equations of motion for the axionic fields are $g_{IJ} \Box \varphi^J + \mathcal{H}_{IJ} \varphi^J = 0$, which gives us the eigenvalue equations
\begin{equation} \label{eq:esyst}
    \mathcal{H}_{IJ} e^J_{\alpha} = m^2_{\alpha} g_{IJ} e^J_{\alpha}, \quad g_{IJ} e^I_\alpha e^J_\beta = \delta_{\alpha\beta}
\end{equation}
where $\alpha,\beta = \tilde{a}, \tilde{b}$. $\det(\mathcal{H} - m^2 g) = 0$ gives us the eigenvalues
\begin{equation}
    m_{\pm}^2 = \frac{1}{2(1-\epsilon^2)}\left[(\mu_a^2 + \mu_b^2) \pm \sqrt{ (\mu_a^2 + \mu_b^2)^2 - 4 (1- \epsilon^2) \mu_a^2 \mu_b^2}\right].
\end{equation}
We label by continuity $m_{\tilde{a}}, m_{\tilde{b}}$ those that match to $\mu_a, \mu_b$ when $\epsilon \rightarrow 0$. For $\epsilon \ll 1$ and away from degeneracy $\epsilon \mu_a \mu_b / |\mu_a^2 - \mu_b^2| \ll 1$, we have to $\mathcal{O}(\epsilon^2)$
\begin{equation}
    m_{\tilde{a}}^2 = \mu_a^2 + \epsilon^2 \frac{\mu^4_a}{\mu^2_a - \mu^2_b}, \qquad m_{\tilde{b}}^2 = \mu_b^2 + \epsilon^2 \frac{\mu^4_b}{\mu^2_b - \mu^2_a}.
\end{equation}
Then we solve for the mass basis eigenvectors $e^I_\alpha$ using Eq.~\eqref{eq:esyst} to find the mass coordinates $\tilde{a} = g_{IJ} e^I_{\tilde{a}} \varphi^J$, $\tilde{b} = g_{IJ} e^I_{\tilde{b}} \varphi^J$,
\begin{equation}
    \tilde{a} = a + \epsilon \frac{\mu_b^2}{\mu_b^2 - \mu_a^2} b , \qquad \tilde{b} = b + \epsilon \frac{\mu_a^2}{\mu_a^2 - \mu_b^2} a,
\end{equation}
where these neglect $\mathcal{O}(\epsilon^2)$ terms. Each of these mass eigenstates will now couple to both instanton densities with real number coefficients $(6/f_a) e^a_\alpha$ and $2/f_b e^b_\alpha$.

\subsubsection{Strings and domain walls}

The topological defects in this theory are relatively simple, at least in their classification. The global symmetry-breaking pattern is $U(1)^2 \rightarrow \varnothing$, so there are $\mathbb{Z}^2$ cosmic strings labeled by two integers $(n_a, n_b)$. Taking $\phi$ as the angular coordinate around a cosmic string, the pseudoscalars evolve along a closed path $C$ as $\vartheta^i(\phi)$. We must now remember the field space contains global information as well as the local information used above: it looks like $\mathbb{R}^6$ only infinitesimally, but in fact began as the compact torus $T^6$ with $\vartheta^i \sim \vartheta^i + 2\pi v_i$ for each coordinate. 
The strings are characterized by winding numbers along the axionic directions 
\begin{align}
    n_a &= \frac{1}{2\pi f_a} \oint_C D^a_i d \vartheta^i = \frac{1}{2\pi f_a} \oint da,\\
    n_b &= \frac{1}{2\pi f_b} \oint_C D^b_i d \vartheta^i = \frac{1}{2\pi f_b} \oint db,
\end{align}
so for a given Cartesian coordinate the winding is (no sum on $i$)
\begin{align}
    n^i v_i &\equiv \frac{1}{2\pi} \oint_C d \vartheta^i = \frac{1}{2\pi} \oint_C E^i_I d \varphi^I \\
    &= n_a f_a e^i_a + n_b f_b e^i_b + \frac{\Delta y}{2\pi} e^i_y \\
    &= n_a X^i + n_b L^i + 2m Y^i,
\end{align}
where we have included the possibility also for $m$ units of electroweak dressing of the string (the factor of 2 is due to our normalization of hypercharges), and $\Delta y$ includes both this and the component projected out from the PQ and LPQ directions. The question of which $m$ gives the minimal energy string for a given $n_a, n_b$ depends on the details of the full string solutions as well as the kinetic mixing, and we do not tackle this here.

This Z boson winding leads to a fractional Z-magnetic flux through the string, which we can find by minimizing the gradient energy of the string
\begin{equation}
    E = \frac{1}{2} g_{ij} (\partial_\mu \vartheta^i + g_Z Y^i Z_\mu) (\partial^\mu \vartheta^j + g_Z Y^j Z^\mu) \ \Rightarrow \ \text{at large distances } Z_\mu = -\frac{1}{g_Z|Y|^2} g_{ij}Y^i \partial_\mu \vartheta^j.
\end{equation}
Then the Z-magnetic flux is 
\begin{equation}
    \Phi_Z = \oint_C Z_\mu dx^\mu = - \frac{2}{g_Z v_{\rm EW}} \Delta y =  \frac{4\pi}{g_Z} \left[ \frac{n_a \Delta_Q^2 + n_b \Delta_L^2}{v_{\rm EW}^2} - m\right].
\end{equation}
Note that this flux is in general fractional and has arisen because the axionic symmetry directions overlap with the broken gauge direction \cite{Dvali:1993sg,Abe:2020ure,Choi:2026oqz}. To be clear, this is the case for strings at temperatures below EWSB; at higher temperatures when only the singlets have condensed, there is no involvement of electroweak gauge symmetries. For a discussion of how information about the gauge flux carried by axion strings can be lost in passing to the low-energy axion effective theory see also Ref.~\cite{Lei:2026cbn}.

However, we've seen above that the gauge theory effects lead to the axionic potentials of Eq.~\eqref{eq:axpot}, which imply domain wall numbers for the elementary strings of $(1,0) \rightarrow 6$ and $(0,1) \rightarrow 2$, and so this model has domain wall problems \cite{Sikivie:1982qv} (see also Ref.~\cite{Berbig:2025nrt}). These could possibly be solved along the same lines as the strategy in \cite{Choi:2026oqz}, where the quartic DFSZ domain wall problem was solved in a version with gauged $SU(2)_R$ using non-invertible symmetry breaking. Here we will commit to pre-inflationary axion scenarios, with both of these symmetries broken early enough that inflation dilutes their defects, and the strings will have negligible abundance below when we consider the cosmology.

\subsubsection{Time-dependent scalar vevs}

In the cosmological setting below, the scalar vevs are not constant but rather evolve with time. We'll treat $v_i(t)$ as the background values of the radial modes and assume that this evolution is unaffected by the motion of the axions. 
We can understand the structure of field space at a given time in the same way as before, just including the instantaneous values of the vevs, e.g. $a = D^a_i(t) \vartheta^i$, $b = D^b_i(t) \vartheta^i$. 

However, to understand the evolution of the fields it is better to change variables to cleanly separate the pseudoscalar motion from the changing normalization of these modes. Consider a complex scalar $\sigma = (v/\sqrt{2}) \exp(i \theta)$ and define $\vartheta = v \theta$. The kinetic term is 
\begin{equation}
    |\partial_\mu \sigma|^2 = \frac{1}{2} (\partial_\mu v)^2 + \frac{1}{2} v^2 (\partial_\mu \theta)^2 = \frac{1}{2} (\partial_\mu v)^2 + \frac{1}{2} (\partial_\mu \vartheta - \vartheta \partial_\mu \ln v)^2,
\end{equation}
and we see that the geometric interpretation is clearer parametrizing the phase motion in $\theta$ with the changing vev in the metric. Then in this section we introduce the dimensionless coordinates 
\begin{equation}
    \alpha = \frac{a}{f_a}, \qquad \beta = \frac{b}{f_b},
\end{equation}
as a change of variables on the axionic submanifold of the field space. At a fixed time, a configuration in the axionic plane
\begin{equation}
    \vartheta^i = a e^i_a + b e^i_b = \alpha (PX)^i + \beta (PL)^i,
\end{equation}
so that $\alpha,\beta$ measure displacements along the gauge-projected symmetry directions, and this meaning does not change as the vevs evolve. Instead we have a time-dependent metric, 
\begin{equation}
    \mathcal{L}_{\rm kin} = \frac{1}{2} \tilde g_{IJ}(t) \partial_\mu \phi^I \partial^\mu \phi^J, \qquad \tilde g_{IJ}(t) = \begin{pmatrix}
        f_a(t)^2 & \epsilon(t) f_a(t) f_b(t) \\ \epsilon(t) f_a(t) f_b(t) & f_b(t)^2,
    \end{pmatrix}
\end{equation}
 with $\phi^I = (\alpha, \beta)^I$. The full theory should also keep track of the time-dependent potential terms
 \begin{equation}
     V(\alpha, \beta; t) = V_C(6 \alpha; t) + V_H(2 \beta; t).
 \end{equation}

Now we can cleanly find the equations of motion, restricting here to considering only the zero-modes in spatially flat FLRW,
\begin{equation}
    \left(3 H + \frac{d}{dt}\right)\left[\tilde{g}_{IJ} \dot{\phi}^J\right] + \frac{\partial V}{\partial \phi^I} = 0,
\end{equation}
where $\dot{}$ denotes a derivative with respect to time.
Plugging things in and switching back to the original $a,b$ fields, the lower component of this is
\begin{equation}
    \left(3 H + \frac{\dot{f_b}}{f_b} + \frac{d}{dt}\right) \left[\dot{b} -  \frac{\dot{f_b}}{f_b} b  + \epsilon \left(\dot{a} -  \frac{\dot{f_a}}{f_a} a\right)\right] + \frac{\partial V}{\partial b} = 0,
\end{equation}
with the upper component obtained by interchanging $a$ and $b$. If kinetic mixing is not important, which numerically it will not be in our case, we have
\begin{equation}
    \ddot{b} + 3 H \dot{b} - \frac{\ddot{f_b} + 3H \dot{f_b}}{f_b} b + \frac{\partial V}{\partial b} = 0.
\end{equation}
In the cosmology we explore, the condensation of $\sigma_{\ell}$ occurs before inflation, so that inflation dilutes the topological defects. After $\sigma_\ell$ settles to its minimum, the only time-dependence of $f_b$ comes during the electroweak symmetry breaking transition, $\Delta f_b/f_b = \mathcal{O}(v_{\rm EW}/v_\ell)$. Assuming the electroweak phase transition is smooth, the resulting term from the change in normalization is negligible, and below we omit it when solving for the zero-mode evolution.

\subsection{Couplings of the lepto-axion}
\begin{figure}[t]
 \centering
  \scalebox{1.2}{\tikzset{
  blackline/.style={thin, draw=black, postaction={decorate},
    decoration={markings, mark=at position 0.6 with {\arrow[black]{triangle 45}}}},
        graydashed/.style={dashed, draw=gray, postaction={decorate},
    decoration={markings}}
}

\begin{tikzpicture}[font=\small,thick]
 
 \node[draw,
   circle,
   minimum size = 1 cm,
    fill=green
] (bubble1) {$\text{SU}(3)_H$};
 
\coordinate[above left  = 0.01 cm of bubble1, label = below:  ] (left1);
\coordinate[below left  = 0.01 cm of bubble1, label = below: ] (left2);
\coordinate[above right  = 0.01 cm of bubble1, label = below:  ] (right1);
\coordinate[below right = 0.01 cm of bubble1, label = below: ] (right2);
 
\coordinate[left  = 1 cm of bubble1, label = below: $Y_\nu$] (Ynu);
\coordinate[right = 1 cm of bubble1, label = below: $Y_e$] (Ye);

\coordinate[above right  = 1 cm of Ynu, label = above: $\color{gray}{H_\nu}$] (Hnu);
\coordinate[above left  = 1 cm of Ye, label = above: $\color{gray}{H_e}$] (He);

\draw[blackline] (left1) -- (Ynu)  node[right,below,midway]{};
\draw[blackline] (left2) -- (Ynu)  node[right,below,midway]{};
\draw[blackline] (right1) -- (Ye)  node[right,below,midway]{};
\draw[blackline] (right2) -- (Ye)  node[right,below,midway]{};

\draw[graydashed] let \p1 = ($(Ye)-(Ynu)$) in (Ye) arc[start angle=0,end angle=180,radius={0.5*veclen(\x1,\y1)}];
\coordinate[above = 1 cm of bubble1, label = below: $\kappa_{\nu e}^*$] (lambda);
\fill[gray] (lambda) circle (3pt);
\coordinate[above left = 1.5 cm of lambda, label = above: $\color{gray}{\braket{\sigma_\ell^\dagger}}$] (vev1);
\coordinate[above right = 1.5 cm of lambda, label = above: $\color{gray}{\braket{\sigma_\ell^\dagger}}$] (vev2);

\draw[graydashed] (lambda) -- (vev1)  node[right,below,midway]{};
\draw[graydashed] (lambda) -- (vev2)  node[right,below,midway]{};

\fill (Ynu) circle (3pt);
\fill (Ye) circle (3pt);

\end{tikzpicture}}  

    \scalebox{1.2}{\tikzset{
  blackline/.style={thin, draw=black, postaction={decorate},
    decoration={markings, mark=at position 0.6 with {\arrow[black]{triangle 45}}}},
        graydashed/.style={dashed, draw=gray, postaction={decorate},
    decoration={markings}}
}

\NewDocumentCommand\semiloop{O{black}mmmO{}O{above}}
{%
\draw[#1] let \p1 = ($(#3)-(#2)$) in (#3) arc (#4:({#4+180}):({0.5*veclen(\x1,\y1)})node[midway, #6] {#5};)
}

\begin{tikzpicture}[font=\small,thick]
 
 \node[draw,
   circle,
   minimum size = 1 cm,
    fill=green
] (bubble1) {$\text{SU}(3)_H$};
 
\coordinate[above left  = 0.01 cm of bubble1, label = below:  ] (left1);
\coordinate[below left  = 0.01 cm of bubble1, label = below: ] (left2);
\coordinate[above right  = 0.01 cm of bubble1, label = below:  ] (right1);
\coordinate[below right = 0.01 cm of bubble1, label = below: ] (right2);
 
\coordinate[left  = 1 cm of bubble1, label = below: $Y_\nu$] (Ynu);
\coordinate[right = 1 cm of bubble1, label = below: $Y_e$] (Ye);

\coordinate[above right  = 1 cm of Ynu, label = above: ] (Hnu);
\coordinate[above left  = 1 cm of Ye, label = above: ] (He);

\draw[blackline] (left1) -- (Ynu)  node[right,below,midway]{};
\draw[blackline] (left2) -- (Ynu)  node[right,below,midway]{};
\draw[blackline] (right1) -- (Ye)  node[right,below,midway]{};
\draw[blackline] (right2) -- (Ye)  node[right,below,midway]{};

\coordinate[left = 0.75 cm of Ynu, label = left: $\color{gray}{\braket{H_\nu}}$] (vevnu);
\coordinate[right = 0.75 cm of Ye, label =  right: $\color{gray}{\braket{H_e}}$] (veve);

\draw[graydashed] (Ynu) -- (vevnu)  node[right,below,midway]{};
\draw[graydashed] (Ye) -- (veve)  node[right,below,midway]{};

\fill (Ynu) circle (3pt);
\fill (Ye) circle (3pt);

\end{tikzpicture}}  

  \caption{Diagrammatic representation of how the fermionic zero modes of the relevant 't Hooft vertex can be tied up for the generation of the lepto-axion potential. The one-loop graph \textit{(left)} turns out to be the dominant contribution and it is present before electroweak symmetry breaking, unlike the tree-level graph \textit{(right)}.}
  \label{fig:inst}
\end{figure}
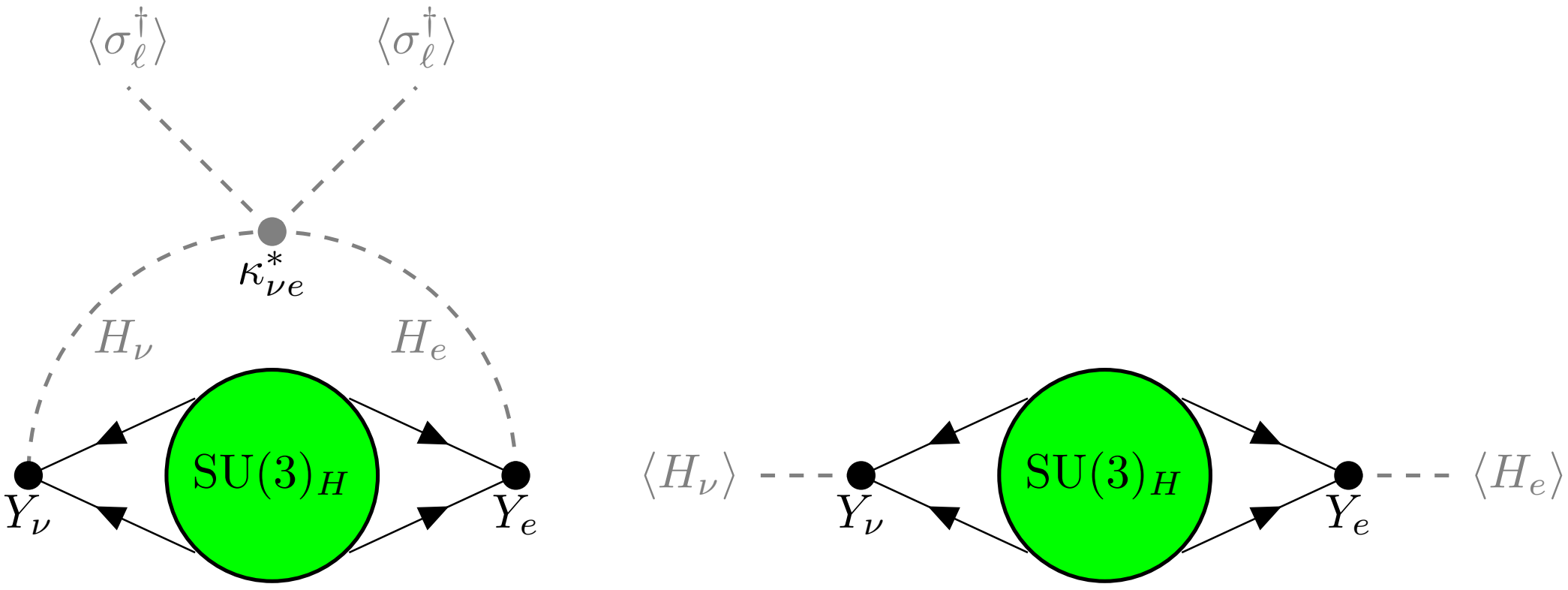

The couplings of the lepto-axion to the fermions arise from the Yukawa terms in Eq.~\eqref{eq:Yuk}
\begin{equation}
    \mathcal{L} \supset - m_{f_i} \bar\Psi_{f_i} e^{-i \theta_f \gamma_5} \Psi_{f_i},
\end{equation}
where $\Psi$ is a Dirac fermion mass eigenstate, and $f = u,d,\nu,e$. We can use the same formalism as for exposing the presence of the axions in the anomaly phases, writing $\theta_f = (\delta_j^f/v_f) \vartheta^j $. Here $\delta_j^f$ selects the Higgs species $H_f$, and $(\delta_j^f/v_f)$ is a covector selecting one of these four Higgs species. Contracting this with $e^j_b$ shows how this phase changes if $b$ is displaced.
With the change of variables, and isolating the coupling to the lepto-axion, at leading order we have
\begin{equation}
    \mathcal{L} \supset +i m_{f_i} \frac{\delta_j^f e^j_b}{v_f} b \bar\Psi_{f_i} \gamma_5 \Psi_{f_i},
\end{equation}
where the coefficients can be read off from Eq.~\eqref{eq:leptoaxdir}. For the neutrinos we must apply this prescription separately to the two contributions to their masses, with $\theta_\nu$ for the perturbative contribution and $-\theta_e$ for the instanton-induced contribution. Defining the fermion axion couplings by $\mathcal{L}\supset -i g_{bf_i} b \bar\Psi_{f_i} \gamma_5 \Psi_{f_i}$ as usual, and using $r_L \equiv \Delta_L^2/v_{\rm EW}^2$ for convenience we have
\begin{align}
    g_{b e_i} &= \frac{m_{e_i}}{f_b} (1 + r_L),\\
    g_{b\nu_i} &= \frac{1}{f_b}\left[(1-r_L)m_{\nu_i}^{\rm T2} - (1+r_L)m_{\nu_i}^{\rm inst.}\right],\\
    g_{b u_i} & = - \frac{m_{u_i}}{f_b} r_L, \label{eq:bu}\\
    g_{b d_i} &= \frac{m_{d_i}}{f_b} r_L.
\end{align}
The $r_L$ dependence arises from the projection of the LPQ direction $L^j$ away from hypercharge, as $(PL)^j$ ended up containing parts of both the leptonic and quarkonic Higgses.

The neutrinos are particularly interesting since the instanton-induced Yukawa involves $\widetilde H_e$ rather than $H_\nu$, and hence carries the opposite LPQ charge. Thus, up to the small hypercharge projection, while the neutrino mass measures the sum of the two contributions, its coupling to the lepto-axion measures their difference. In particular we can have a vanishing neutrino mass with a nonvanishing lepto-axion coupling, or vice versa. Here we have taken the two contributions to be real and simultaneously diagonalizable.

The coupling of the lepto-axion to nucleons could be found using the same machinery as for the axion coupling, with the simplification that the lepto-axion has no QCD anomaly.

The coupling to the photon uses precisely the same machinery as in finding the couplings to $SU(3)_{C,H}$. This time the anomaly phase is 
\begin{equation}
    \Phi_\gamma = - N_g \left(\frac{4}{3} \theta_u + \frac{1}{3} \theta_d + \theta_e\right) \equiv c_{\gamma j} \vartheta^j.
\end{equation}
We find the lepto-axion component from $c_{\gamma j} e^j_b = (1/f_b) c_{\gamma j} L^j = 3/f_b$ so we can read off the lepto-axion coupling to photons with the normal prescription
\begin{equation}
    \mathcal{L} \supset 3 \frac{b}{f_b} \frac{F^{\mu\nu} \tilde{F}_{\mu\nu}}{16 \pi^2} \equiv \frac{1}{4} \frac{g_{b\gamma\gamma}}{e^2} b F^{\mu\nu} \tilde{F}_{\mu\nu} \quad \Rightarrow \quad g_{b\gamma\gamma}=\frac{6}{f_b} \frac{\alpha_\text{EM}}{2\pi},
\end{equation}
where the $1/e^2$ accounts for the field strength normalization convention we've been using which absorbs the gauge coupling into the field strength, $F_{\mu\nu} = e F_{\mu\nu}^{\rm canonical}$.

If the lepto-axion is much lighter than the core temperature of a star then the above couplings to photons, charged leptons and quarks lead to additional channels for stellar cooling and other processes of astrophysical relevance (see the repository in Ref.~\cite{AxionLimits} for an overview). For instance red giants impose \cite{Capozzi:2020cbu}
\begin{align}\label{eq:stellarcooling}
    f_b > \SI{3e9}{\giga\electronvolt}\times |1+r_L|.
\end{align}

\subsection{(Non-invertible) chiral symmetry and lepto-axion mass}\label{sec:mass}

The potential for the lepto-axion depends on the chiral symmetries of the lepton sector and how they are broken. In particular, the two mechanisms for generating neutrino masses discussed in Sec.~\ref{sec:DiracMass} play complementary roles, and both are necessary to generate the instanton-induced lepto-axion mass. We can expose this with a bottom-up symmetry analysis in the intermediate regime $v_{\mu\tau} \ll E \ll v_3, M_{H_\nu}$. In addition to LPQ, consider a second approximate global symmetry $M$, differing from LPQ only in the charge of the right-handed neutrinos.

\begin{table}[t]
	\centering
	\begin{tabular}{|c||c|c|c|c|c|}
    \hline
		Symmetry
		&$l_i$&$\bar e_i$&$\bar \nu_i$&$H_e$&$\sigma_\ell$\\ \hline 
        \hline
	LPQ &$0$&$+1$&$+1$&$-1$&$+1$ \\ \hline
	$M$ &$0$&$+1$&$-1$&$-1$&$+1$ \\ \hline
	\end{tabular}
	\caption{
    Two independent approximate global symmetries in the intermediate regime $v_{\mu\tau} \ll E \ll v_3, M_{H_\nu}$. Note that $M$ acts on the scalars in the same way as LPQ.
    }
	\label{tab:indepLPQ}
\end{table}

Both symmetries are preserved by the charged-lepton Yukawa interaction and the scalar potential. Since they act identically on the scalars, either symmetry alone would suffice to protect the lepto-axion from acquiring a mass. Both must therefore be broken to generate a lepto-axion potential. Their ABJ anomalies with $U(1)_{L_\mu - L_\tau}$ are
\begin{equation}
    \mathcal{A}_{(L_\mu - L_\tau)^2\rm LPQ} = 4, \qquad \mathcal{A}_{(L_\mu - L_\tau)^2M} = 0.
\end{equation}
Since $U(1)_{L_\mu - L_\tau}$ instantons are not present on $\mathbb{R}_4$, LPQ becomes an approximate non-invertible symmetry at this stage \cite{Cordova:2022ieu,Choi:2022jqy}.\footnote{Since both LPQ and $M$ have non-trivial ABJ anomalies with hypercharge, they are really both non-invertible, but we are not considering vertical unification so only the effects of the $L_\mu - L_\tau$ anomaly concern us here.} The leading terms in the Lagrangian charged under either of these symmetries are 
\begin{equation} \label{eq:neutrinoMassTerms}
    - \mathcal{L}\supset y_I l \tilde{H}_e \bar \nu + \lambda_{\rm T2} (\sigma_\ell^\dagger)^2 l \tilde{H}_e \bar \nu,
\end{equation}
where $y_I$ has spurionic charges $(\text{LPQ},M) = (-2,0)$ and $\lambda_{\rm T2}$ has charges $(\text{LPQ},M) = (0,+2)$.\footnote{From the bottom up one could also write $\sigma_\ell^\dagger l \tilde{H}_e \bar \nu$, but this breaks the $\mathbb{Z}_2$ symmetry under which only $\sigma_{q,\ell}$ are odd, and we will preserve this symmetry.} Note that both of these terms give Dirac neutrino masses when the scalars are put to their vevs, showing the tight connection between the neutrino masses and the lepto-axion mass in our minimal model. 

Since $y_I$ is a spurion for the non-invertible symmetry, the lesson of non-invertible naturalness \cite{Cordova:2022fhg,Cordova:2024ypu,Delgado:2024pcv,Delgado:2026lwj,Choi:2026oqz,Hong:2025qbw,Cordova:2023her}is that we learn from the bottom-up that this will be generated in a UV completion that includes lepton flavor magnetic monopoles, and indeed this occurs in our ultraviolet completion $SU(3)_H$, which has $\pi_2(SU(3)/U(1)) \simeq \mathbb{Z}$. On the other hand $\lambda_{\rm T2}$ is a spurion for an invertible symmetry, and needs a separate generation mechanism, which as we explored above is the Type II Dirac seesaw in our case. 
Therefore from this bottom-up symmetry analysis in the $U(1)_{L_\mu - L_\tau}$ phase of our theory we see that two independent global symmetries must be broken to allow the lepto-axion potential.
From the operator structure of Eq.~\eqref{eq:neutrinoMassTerms} and the fact that $\sigma_\ell = s_\ell e^{i \theta_b}$ when the heavy pseudoscalar modes are fixed to their minima, we see the lepto-axion controls the relative phase of the two contributions to the neutrino mass,
\begin{align}\label{eq:relativephase}
    m_\nu(\theta_b) = m_\nu^\text{T2} \times e^{-2 i \theta_b} + m_\nu^\text{inst.}.
\end{align}
By rotating the neutrino fields we could instead have placed the phase in front of the other contribution $ m'_\nu(\theta_b) =e^{2i\theta_b}m_\nu(\theta_b) =m_\nu^{\mathrm{T2}} +m_\nu^{\mathrm{inst.}}e^{2i\theta_b}$, but both conventions give the same relative phase and neutrino mass magnitude.
The lepto-axion potential arises from the interference term 
\begin{align}
    -\text{Re}\left[m_\nu^\text{T2} \left(m_\nu^\text{inst.}\right)^* e^{-2 i \theta_b} \right].
\end{align}
The relaxation of the lepto-axion dynamically selects the alignment of the two different contributions to the neutrino mass.

\begin{figure}[t!]
    \centering
    \includegraphics[width=0.5\linewidth]{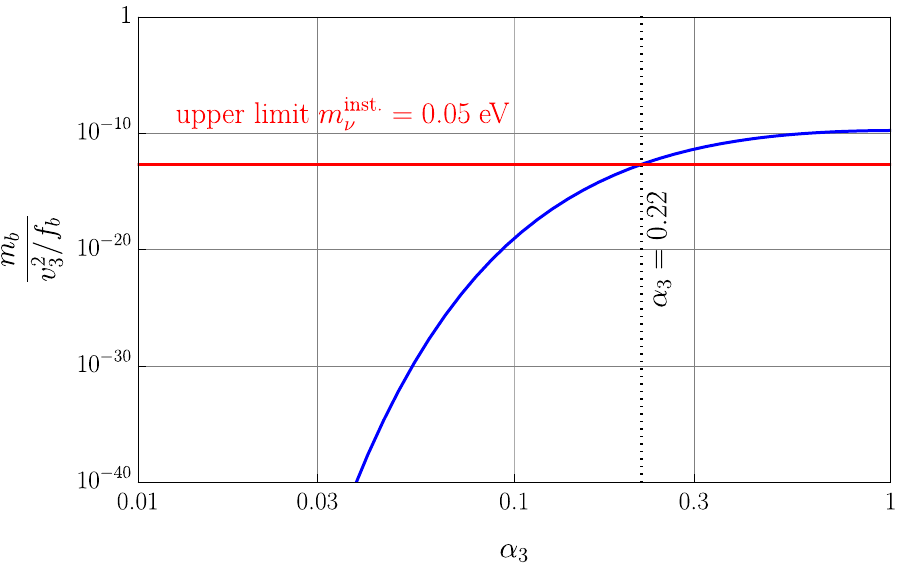}
    \caption{Dependence of the lepto-axion mass $m_b$ in units of $v_3^2/f_b$  on the gauge coupling $\alpha_3$ as well as the upper limit on $m_b$ from demanding that the instanton-induced contribution to the neutrino mass is below the one from the Type II seesaw mechanism, which requires $\alpha_3<0.22$.}
    \label{fig:mass}
\end{figure}

Now we proceed to our UV theory and see this logic borne out explicitly. The $\text{SU}(3)_H$ instantons explicitly break the LPQ symmetry and source an axion potential of the form, defining $\theta_b \equiv b/f_b$, 
\begin{align}\label{eq:b-pot}
    \frac{m_b^2 f_b^2}{4} \left[1- \cos{\left(2  \theta_b \right)}\right].
\end{align}

Our estimates for the instanton contribution to the lepto-axion mass are computed in the dilute instanton gas regime (see, e.g., Ref.~\cite{Csaki:2023ziz}) for constrained instantons \cite{Affleck:1980mp}. We assume that the theory remains asymptotically free after including fields to generate realistic flavor (see Eq.~\eqref{eq:betaRGE}), which means that the instanton integrals are IR dominated as long as $b_H>6$ and due to the spontaneous symmetry breaking of $\text{SU}(3)_H$ we evaluate them  at the scale $v_3$. The first diagram is depicted on the left of  Fig.~\ref{fig:inst} and the only way to close off the $H_{e,\nu}$ loop is an insertion of the coupling $\kappa_{\nu e}$, which we already used for the Type II Seesaw contribution to the neutrino mass in Eq.~\eqref{eq:TypeII}. Integrating out the $H_\nu$ and shrinking its propagator to a point, we reconstruct the contribution $\sim \kappa_{\nu e}$ that we call $m_{\nu e}$ to the Type II Seesaw neutrino mass $m_\nu^\text{T2}$ and for simplicity we take $m_{\nu e}=m_\nu^\text{T2}$. The corresponding lepto-axion mass reads
\begin{align}\label{eq:mbLoop}
    m_{b,\;\text{loop}}^2 
    \simeq  \frac{4 C_3 \Gamma\left(\frac{b_H-4}{2}\right)}{3\pi^2  (2\pi^2)^\frac{b_H-4}{2}}   \frac{m_\nu^\text{T2} m_\tau}{v_e^2} C_e  \left(\frac{2\pi}{\alpha_3(v_3)}\right)^6 e^{-\frac{2\pi}{\alpha_3(v_3)}}\frac{v_3^4}{f_b^2}.
\end{align}
Here 
$C_3 \simeq 1.3\times 10^{-3}$ was defined below Eq.~\eqref{eq:inst}, and $m_\tau$ is the tau lepton mass. The coefficient $C_e$ takes into account the massive $H_e$ as well and in the two limits it reads
\begin{align}\label{eq:Ce}
    C_e = \begin{cases}
        1\quad &\text{if}\quad  M_{H_e}\ll v_3 \ll M_{H_\nu},\\
       \frac{288 \pi^2 v_3^2}{85\left(M_{H_e}^2-\frac{\kappa_{\nu e}^2 f_b^4}{4 M_{H_\nu}^2}\right)} \quad &\text{if}\quad v_3 \ll M_{H_\nu},\; M_{H_e}.
    \end{cases}
\end{align}
The second mass contribution arises only after EWSB and was depicted as the tree-level diagram on the right of Fig.~\ref{fig:inst}, which involves all contributions to $m_\nu^\text{T2}$
\begin{align}
        m_{b,\;\text{tree}}^2 &\simeq \frac{8 C_3 \Gamma\left(\frac{b_H-2}{2}\right)}{(2\pi^2)^\frac{b_H-2}{2}}  m_\nu^\text{T2} m_\tau  \left(\frac{2\pi}{\alpha_3(v_3)}\right)^6 e^{-\frac{2\pi}{\alpha_3(v_3)}} \frac{v_3^2}{f_b^2}.
\end{align}
This second contribution is suppressed as $(v_e/v_3)^2$ (at least), which is why we can  neglect it compared to the first diagram. 

Using the definition of the instanton-induced Dirac neutrino mass from Eq.~\eqref{eq:inst} we can recast the lepto-axion mass as follows 
\begin{align}\label{eq:mb-est}
    m_b^2  
    \simeq   2\times 10^{-22} \times
    \est{m_\nu^\text{T2} \;m_\nu^\text{inst.}}{(\SI{0.025}{\electronvolt})^2} \est{m_\tau}{v_e}^2 C_e \frac{v_3^4}{f_b^2},
\end{align}
where the small prefactor comes from $m_\nu^2/v_{e}^2$ under the assumption $v_e = m_\tau$ and we have seen the results of the symmetry analysis borne out in the UV theory. 

If both contributions add up constructively without tuning to give the observed neutrino mass, the largest lepto-axion mass arises for equal neutrino contributions $m_\nu^\text{T2}= m_\nu^\text{inst.}=\SI{0.025}{\electronvolt}$, which requires $\alpha_3(v_3)=0.21$.
If  the Type II Seesaw contribution dominates over the instanton-induced one $(m_\nu^\text{T2} \simeq \SI{0.05}{\electronvolt}\gg m_\nu^\text{inst.})$, which implies $\alpha_3(v_3)<0.22$, the lepto-axion mass squared is exponentially suppressed by
\[
    (0.22/\alpha_3(v_3))^6 \exp{\left(2\pi/0.22-2\pi/\alpha_3(v_3)\right)}.
\] 
The dependence of $m_b$ on $\alpha_3(v_3)$ for Type II Seesaw domination $m_\nu^\text{T2} \simeq \SI{0.05}{\electronvolt}$ was depicted  in Fig.~\ref{fig:mass}.
On the other hand if the instanton-induced neutrino mass is the larger contribution $(m_\nu^\text{inst.}\simeq \SI{0.05}{\electronvolt}\gg m_\nu^\text{T2})$, which requires $\alpha_3(v_3)\simeq 0.22$, we find that the lepto-axion mass squared has a linear suppression factor of $m_\nu^\text{T2}/m_\nu$, similar to Ref.~\cite{Bera:2026avm}.\footnote{This second regime illustrates how a small lepto-axion mass does not necessarily require a large instanton action $2\pi/\alpha_3(v_3)$, which could be advantageous for axion quintessence models with near-Planckian decay constants in light of the axion weak gravity conjecture \cite{Ibe:2018ffn}.}

In the early Universe the instanton-induced lepto-axion mass will necessarily be temperature dependent. On the other hand we have to consider what happens to the constrained instanton integral above the symmetry restoration scale $v_3$. In that case the factor of $e^{-2\pi^2 \rho^2 v_3^2}$ from the constrained instanton integral \cite{Affleck:1980mp} has to be replaced by $e^{-\pi^2 \kappa \rho^2 T^2}$ due to Debye screening \cite{Gross:1980br,Pisarski:1980md}, where $\kappa$ depends on the particle spectrum and representations.
At the order-of-magnitude level this modifies the lepto-axion mass to be  
\begin{align}\label{eq:finiteT}
    m_b^2(T\geq v_3) \simeq m_b^2 \times  \left(1+\frac{13 T^2}{6 v_3^2}\right)^\chi, 
\end{align}
where  we defined 
\begin{align}
    \chi \equiv \begin{cases}
        2 - \frac{b_H}{2} \quad &\text{if}\quad  M_{H_e}\ll v_3 \ll M_{H_\nu},\\
        3 - \frac{b_H}{2} \quad &\text{if}\quad v_3 \ll M_{H_\nu},\; M_{H_e},
    \end{cases}
\end{align}
and the one-loop beta-function $b_H$ for the minimal model was defined in Eq.~\eqref{eq:betaRGE}. It is evident that the lepto-axion mass is suppressed for $T>v_3$ in analogy to what happens to the QCD axion mass for temperatures above the QCD confinement scale.

In the presence of a neutrino gas with the number density $n_\nu$ the phase-dependence of the neutrino mass will lead to an in-medium potential for the lepto-axion after electroweak symmetry breaking 
(see Refs.~\cite{Hook:2017psm,Balkin:2020dsr} for the analogous effect for the QCD axion in dense nuclear matter) of \cite{Fardon:2003eh}
\begin{align}
    V_\nu(\theta_b) =
    \begin{cases}
        |m_\nu(\theta_b)| n_\nu  \quad &\text{non-relativistic},\\
       \frac{ |m_\nu(\theta_b)|^2 T^2}{24} \quad &\text{relativistic},
    \end{cases}
\end{align}
where we took into account whether neutrinos are relativistic, and defined
\begin{align}\label{eq:Vbnu}
  |m_\nu(\theta_b)|^2= |m_\nu^{\text{T2}}|^2 + |m_\nu^{\text{inst.}}|^2 + 2\text{Re}\left[m_\nu^\text{T2} \left(m_\nu^\text{inst.}\right)^* e^{-2 i \theta_b} \right].
\end{align}
For the aligned mass contributions considered here, expanding around \(\theta_b=0\) gives a negative correction to the lepto-axion mass squared.
\begin{align}
    \left| \frac{\delta m_b ^2}{m_b^2}\right| \simeq    \begin{cases}
        0.75 \frac{v_e^2 T^3}{v_3^4 (|m_\nu^{\text{T2}}| +|m_\nu^\text{inst.}|) C_e} \quad &\text{non-relativistic},\\
       0.34 \frac{v_e^2 T^2}{v_3^4 C_e}  \quad &\text{relativistic},\\
    \end{cases}
\end{align}
We verified that the in-medium correction is always subleading for all relevant temperatures and for the number density of the cosmic neutrino background as well as for  neutrinos in dense astrophysical environments. Therefore we do not include this effect in our analysis.

\section{Dark Radiation}\label{sec:Neff}

\begin{figure}[t!]
    \centering    
    \includegraphics[width=0.6\linewidth]{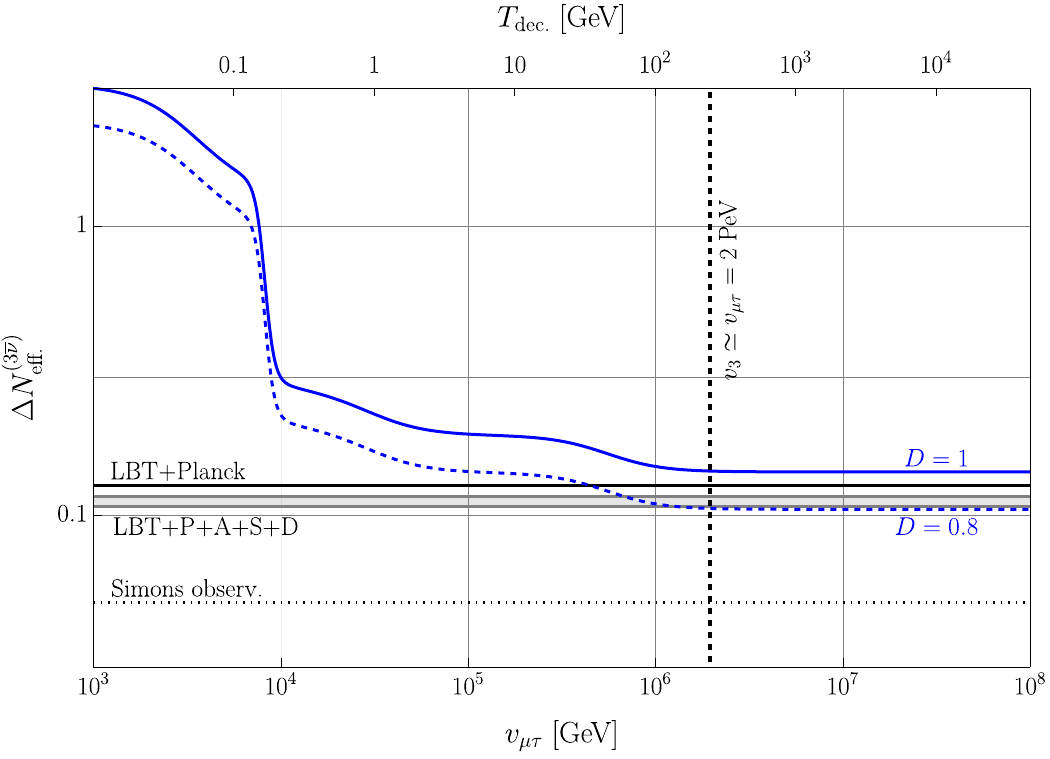}
    \caption{Dependence of the dark radiation abundance $\Delta N_\text{eff}$ for  3 right-chiral neutrinos on the $\text{U}(1)_{L_\mu-L_\tau}$ breaking scale $v_{\mu\tau}$ for two values of the entropy dilution factor $D$.}
    \label{fig:Neff}
\end{figure}

A recent determination of the primordial helium abundance using the Large Binocular Telescope (LBT) \cite{Aver:2026dxv} has considerably strengthened the cosmological constraints on dark radiation. Combining this measurement with the primordial deuterium abundance, BBN predictions and \texttt{Planck} CMB data \cite{Planck:2018vyg}, Yeh et al.~\cite{Yeh:2026pil} obtain
\begin{align}\label{eq:NeffPlancK}
    \Delta N_\text{eff}^\text{LBT+Planck} < 0.127 \qquad (95\%~\text{CL}),
\end{align}
where we have converted their bound on the number of neutrino species following Ref.~\cite{Goldstein:2026iuu}. CMB analyses combining the \texttt{PLANCK} satellite data with the results of the terrestrial  Atacama Cosmology Telescope (ACT) \cite{AtacamaCosmologyTelescope:2025vnj,AtacamaCosmologyTelescope:2025blo} and  the South Pole Telescope (SPT) \cite{SPT-3G:2025bzu} seem to favor $\Delta N_\text{eff}<0$. Combining the aforementioned analyses with  \texttt{DESI DR2} baryon acoustic oscillation (BAO) data  \cite{DESI:2025zpo,DESI:2025zgx} can allow for a  positive $\Delta N_\text{eff}$   
and including the LBT data further reduces the error bars so that one obtains a bound of \cite{Goldstein:2026iuu}
\begin{align}\label{eq:NeffPASD}
    \Delta N_\text{eff}^\text{LBT+P+A+S+D} < 
    \begin{cases}
    0.116 \quad &\text{with low-$\ell$ EE}\\
  0.107  \quad &\text{without low-$\ell$ EE}
    \end{cases} \quad (95\%~\text{CL}).
\end{align}
The inclusion of low-$\ell$ EE polarization data leads to tensions between CMB and BAO.
Future CMB data from the Simons Observatory $(\Delta N_\text{eff}=0.05)$~\cite{SimonsObservatory:2018koc,SimonsObservatory:2025wwn} and large-scale structure observations from Euclid \cite{Euclid:2024yrr} will provide increased sensitivity to $\Delta N_\text{eff}$.

\subsection{Right-handed neutrinos}\label{sec:nuDR}
The production of $\overline{\nu}$ proceeds via leptonic annihilations through intermediate $\text{SU}(3)_H$  vector bosons $L_\mu^a$. For $v_{\mu\tau} \ll v_3$ we expect the right-handed muon and tau neutrinos to remain in equilibrium longer than the right-handed electron neutrino, owing to their interactions with the lighter $\text{U}(1)_{L_\mu-L_\tau}$ gauge boson. For a first estimate we take $v_{\mu\tau}\simeq v_3$ and neglect the flavor dependence of the couplings. At temperatures $T\ll m_L$ the thermally averaged production rate using Fermi-Dirac statistics was determined in Ref.~\cite{Heeck:2014zfa} to be 
\begin{align}
    \Gamma_{\overline{\nu}} \simeq \ 9 \times \frac{49 \pi^5 T^5}{97200 v_3^4},
\end{align}
where we assumed three generations of $l, \overline{e},\overline{\nu}$ in the initial state, which gives rise to the factor of nine. Demanding that this reaction decouples above the electroweak scale leads to the bound
\begin{align}\label{eq:lower}
 v_3> \SI{2e6}{\giga\electronvolt} \left(\frac{106.75}{g_\rho(T_\text{dec.})}\right)^\frac{1}{8}.
\end{align}
We estimate the dark radiation yield for three generations of $\overline{\nu}$ from the thermal freeze-out of the leptonic gauge interactions at the temperature $T_\text{dec.}$ to be \cite{Abazajian:2019oqj}
\begin{align}\label{eq:Neffpred}
    \Delta N_\text{eff} = 3 \times 2 \times \frac{7}{8} \times 0.027 \left(\frac{106.75}{g_s(T_\text{dec.})}\right)^\frac{4}{3} = 0.141.
\end{align}
Here we used that only SM degrees of freedom are relativistic around the time of EWSB. The dependence of the dark radiation yield on the decoupling temperature was displayed in Fig.~\ref{fig:Neff}. For the numerical evaluation of the number of relativistic degrees of freedom $g_\rho(T)$ we employ the numerical fitting formulas from Ref.~\cite{Wantz:2009it}.

Our prediction for $\Delta N_\text{eff}$ in Eq.~\eqref{eq:Neffpred} is in tension  with the limit of the LBT+\texttt{Planck} analysis of Ref.~\cite{Yeh:2026pil}  in Eq.~\eqref{eq:NeffPlancK}    and with the bound from the analysis in Ref.~\cite{Goldstein:2026iuu} that included additional CMB and BAO datasets in Eq.~\eqref{eq:NeffPASD}. We can bring our prediction into closer agreement with both if there exists an order-one amount of entropy dilution $D$ from a short epoch of intermediate matter domination after the $\overline{\nu}$ decoupling with 
\begin{align}
   \Delta N_\text{eff}^\text{dil.} = D^\frac{4}{3} \Delta N_\text{eff},\quad  D \simeq 0.8,
\end{align}
as can be observed in Fig.~\ref{fig:Neff}. 

For the light lepto-axion dark matter scenario in Sec.~\ref{sec:DM-EMD} with $v_{\mu\tau}\ll v_3$ the  entropy release from the confinement of lepton flavor monopoles occurs after the $\overline{\nu}_e$ flavor decouples, but  before the $\overline{\nu}_{\mu,\tau}$ charged under $\mathrm{U}(1)_{L_\mu-L_\tau}$ freeze out. Due to the entropy dilution of the electron flavor we will find $\Delta N_\text{eff}\simeq 0.093$ from the other two undiluted flavors. 
When it comes to Dirac leptogenesis from a heavy lepto-axion, the associated epoch of early matter domination and decay can also  source the needed amount of entropy release in the preferred parameter space of  Secs.~\ref{sec:SPh} and \ref{sec:DWO} so that $\Delta N_\text{eff}$ is between $0.05$ and $0.03$. 
This illustrates that our model can automatically realize at least two cosmological histories that reconcile three generations of thermalized right-handed neutrinos with precision limits from observational cosmology.

\subsection{Thermal lepto-axions}\label{eq:secNeffb}

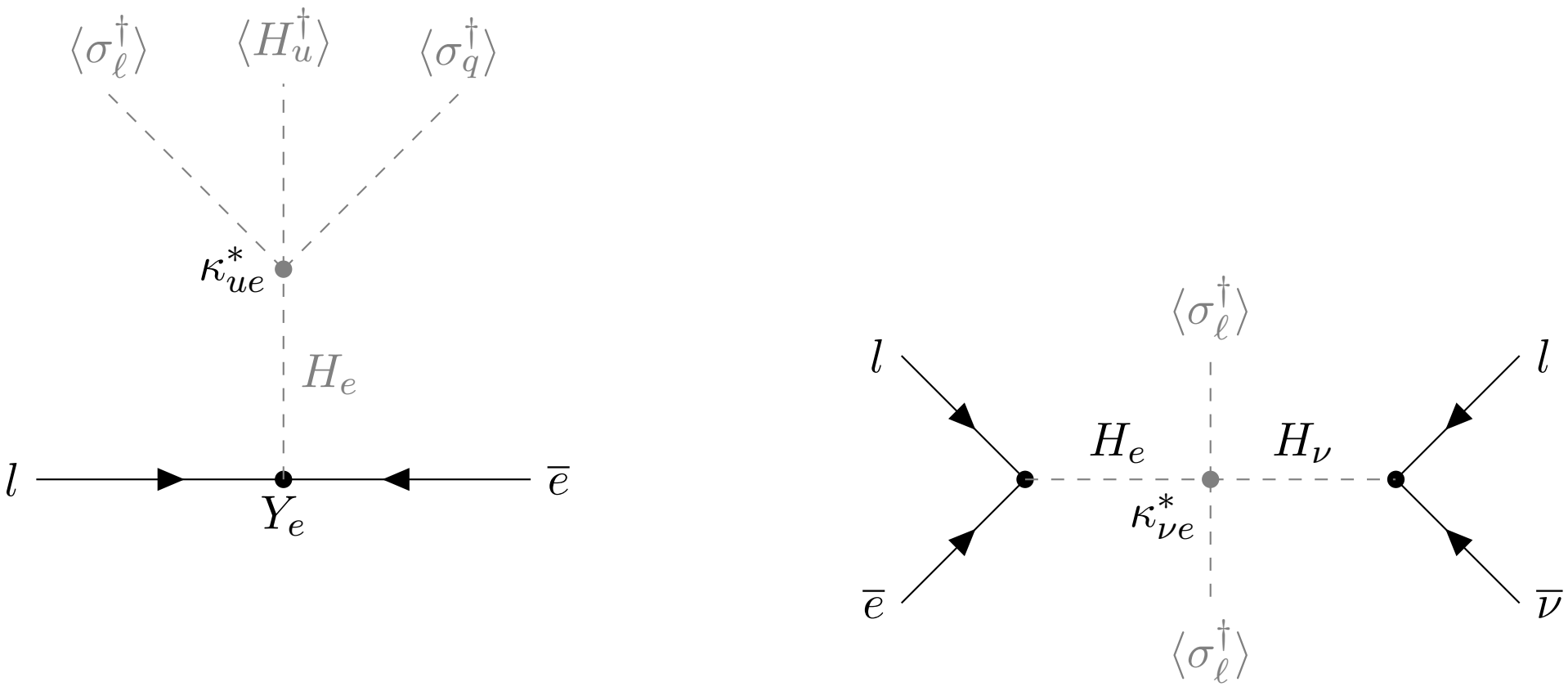
\begin{figure}[t!]
 \centering
  \tikzset{
  blackline/.style={thin, draw=black, postaction={decorate},
    decoration={markings, mark=at position 0.6 with {\arrow[black]{triangle 45}}}},
     grayline/.style={thin, draw=gray, postaction={decorate},
    decoration={markings, mark=at position 0.6 with {\arrow[gray]{triangle 45}}}},
    blueline/.style={thin, draw=blue, postaction={decorate},
    decoration={markings, mark=at position 0.6 with {\arrow[blue]{triangle 45}}}},
    redline/.style={thin, draw=red, postaction={decorate},
    decoration={markings, mark=at position 0.6 with {\arrow[red]{triangle 45}}}},
    greenline/.style={thin, draw=green, postaction={decorate},
    decoration={markings, mark=at position 0.6 with {\arrow[green]{triangle 45}}}},    
    graydashed/.style={dashed, draw=gray, postaction={decorate},
    decoration={markings}},
   yellowdashed/.style={dashed, draw=orange, postaction={decorate},
    decoration={markings}},
    photon/.style={decorate, draw=red,
    decoration={coil,amplitude=12pt, aspect=0}},
  gluon/.style={dashed, decorate, draw=black,
    decoration={coil, segment length=5pt, amplitude=8pt}},
  line/.style={thick, draw=black, postaction={decorate},
    decoration={markings}}
}

\begin{tikzpicture}[node distance=1cm and 1cm]


\coordinate[label = left: $l$] (starta);
\coordinate[right=4cm of starta,label=right: $\overline{e}$] (enda);
\coordinate[right=2cm of starta, label = below: $Y_e$] (vertexa);
\coordinate[above=1.7 cm of vertexa, label = left: $\kappa_{ue}^*$] (vertex2a);
\coordinate[above=1.5 cm of vertex2a, label =  above: $\color{gray} \braket{H_u^\dagger}$] (vertex3a);

\coordinate[above left =2cm of vertex2a, label =  above: $\color{gray} \braket{\sigma_\ell^\dagger}$ ] (vev2a);
\coordinate[above right =2cm of vertex2a, label = above: $\color{gray} \braket{\sigma_q^\dagger}$ ] (vev3a);

\fill (vertexa) circle (2pt);
\fill[gray] (vertex2a) circle (2pt);

\draw[blackline] (starta)   -- (vertexa);
\draw[blackline] (enda)   -- (vertexa);
\draw[graydashed] (vertex2a) -- (vev2a);
\draw[graydashed] (vertex2a) -- (vev3a);
\draw[graydashed] (vertexa) -- node[midway,right,text=gray] {$H_e$} (vertex2a);
\draw[graydashed] (vertex2a) -- (vertex3a);


\coordinate[right = 4 cm of enda] (vertex1);

\coordinate[left= 1 cm of vertex1] (dummy1);

\coordinate[above = 1 cm of dummy1, label = left: $l$] (start1);
\coordinate[below = 1 cm of dummy1, label = left: ${\protect{\overline{e}}}$] (start2);

\coordinate[right = 1.5 cm of vertex1] (vertex2);
\coordinate[right = 1.5 cm of vertex2] (vertex3);

\coordinate[right = 0.75 cm of vertex1, label = above: $H_e$] (label1);
\coordinate[left = 0.75 cm of vertex3, label = above: $H_{\nu}$] (label2);

\coordinate[above= 1 cm of vertex2,label = above: $\color{gray}\braket{\sigma_\ell^\dagger}$] (vev1);
\coordinate[below= 1 cm of vertex2,label = below: $\color{gray}\braket{\sigma_\ell^\dagger}$] (vev2);

\coordinate[right = 5 cm of start1, label = right: $l$] (end1);
\coordinate[right = 5 cm of start2, label = right: ${\protect{\overline{\nu}}}$] (end2);

\fill (vertex1) circle (2pt);
\fill[gray] (vertex2) circle (2pt);
\node[below left,inner sep=3pt] at (vertex2) {$\kappa_{\nu e}^*$};
\fill (vertex3) circle (2pt);

\draw[blackline] (start1)   -- (vertex1);
\draw[blackline] (start2)   -- (vertex1);
\draw[graydashed] (vertex1) -- (vertex2);
\draw[graydashed] (vertex2) -- (vertex3);
\draw[graydashed] (vertex2) -- (vev1);
\draw[graydashed] (vertex2) -- (vev2);
\draw[blackline] (end1) -- (vertex3);
\draw[blackline] (end2) -- (vertex3);

\end{tikzpicture}
  \caption{Diagrammatic representation of the induced charged-lepton Yukawa coupling \textit{(left)} and dimension-six four-fermion operator \textit{(right)} obtained after integrating out the heavy doublets $H_{\nu,e}$.}
  \label{fig:DWO6}
\end{figure}

Thermal lepto-axions with masses below the eV scale behave as radiation at the time of CMB decoupling. Similar to the case of a QCD axion, the lepto-axion can also develop a thermal abundance from 
reactions involving the scalars and fermions charged under $\text{U}(1)_\text{LPQ}$. QCD axion production from the heavy DFSZ scalars was studied in Ref.~\cite{Sakurai:2024cbi}.
Here we will focus on the scenario in which Type II Seesaw doublets $H_{d,e,\nu}$  are strongly Boltzmann suppressed and only $H_u$ remains. Before electroweak symmetry breaking the lepto-axion dependence comes from the phase of $\sigma_\ell$. After integrating out the doublets the leading operators coupling the lepto-axion to the plasma depicted in Fig.~\ref{fig:DWO6} are
\begin{align}\label{eq:phases1}
     \frac{m_e}{v_u}\; e^{-i\frac{a}{f_a}-i\frac{b}{f_b}} \;l H_u^\dagger \overline{e} + G_6 \;e^{-2 i   \frac{b}{f_b}} \;(l \;\overline{\nu}) (l\;\overline{e}) + \text{h.c.},
\end{align}
where we introduced the following Wilson coefficient

\begin{align}\label{eq:G6}
    |G_6|
    = \frac{|Y_\tau Y_\nu \kappa_{\nu e}| f_b^2}
    {2 M_{H_e}^2 M_{H_\nu}^2
    -\frac{1}{2}|\kappa_{\nu e}|^2 f_b^4}
    \nonumber\simeq
    \frac{|Y_\tau Y_\nu \kappa_{\nu e}| f_b^2}
    {2 M_{H_e}^2 M_{H_\nu}^2}
    = \frac{2m_\tau |m_{\nu e}|}{v_e^2 M_{H_e}^2}.
\end{align}
In the second equality we used the weak mixing approximation and subsequently the Type II Seesaw formula for the $\kappa_{\nu e}$ contribution. 
Note that the charged and neutral lepton interactions also produce QCD axions due to the $\kappa_{u e, u \nu}$ coupling responsible for $v_{e,\nu}$.
Since the Dirac neutrino Yukawa interaction is suppressed by $m_\nu/v_u\simeq m_\nu/v_\text{EW}$ its equilibration is delayed until long after EWSB \cite{Dick:1999je} when $H_u$ is non-relativistic so we do not consider it further.
The rate for lepto-axion (QCD axion) production from all processes facilitated by  the tau Yukawa reads
\begin{align}
    \Gamma_{b\tau}  \simeq 4.2\times 10^{-6}\frac{T^3}{f_b^2},
\end{align}
and the rate for the QCD axion can be obtained by replacing $f_b$ with $f_a$.
Further the rate from the dimension-six operator including all crossed processes is 
\begin{align}
     \Gamma_{b6}\simeq 2.3 \frac{G_6^2 T^7}{f_b^2},
\end{align}
where we included production from the thermal $\overline{\nu}$ abundance.
Since $\Gamma_{b\tau}/H\sim T$ and $\Gamma_{b6}/H\sim T^5$ both processes are UV dominated and, assuming instantaneous reheating, production is dominated at the reheating temperature $T_\text{RH}$.
Thermalization therefore depends on $T_\text{RH}/f_b$ together with the respective couplings. 
Processes due to the Yukawa interaction are in equilibrium at reheating if 
\begin{align}
    f_b< \frac{10^{-3} \sqrt{M_\text{Pl.} T_\text{RH}}}{g_\rho(T_\text{RH})^\frac{1}{4}},
\end{align}
and since we work with pre-inflationary LPQ breaking $T_\text{RH}<f_b$ this implies that 
\begin{align}
    T_\text{RH}< \frac{10^{-6} M_\text{Pl.}}{\sqrt{g_\rho(T_\text{RH})}} =\mathcal{O}(\SI{e12}{\giga\electronvolt}).
\end{align}
The rate from the dimension-six operator dominates at reheating provided that
\begin{align}
    G_6 > \frac{10^{-3}}{T_\text{RH}^2},
\end{align}
and it  thermalizes for 
\begin{align}
    f_b <  \frac{G_6 \sqrt{M_\text{Pl.} T_\text{RH}^5}}{g_\rho(T_\text{RH})^\frac{1}{4}},
\end{align}
which together with the  pre-inflationary condition leads to 
\begin{align}
    G_6 > \frac{g_\rho(T_\text{RH})^\frac{1}{4}}{\sqrt{M_\text{Pl.} T_\text{RH}} T_\text{RH}}.
\end{align}
Assuming that all particles from the gauged flavor sector, but not $\sigma_{q,l}$ and $H_{d,e,\nu}$, are in the plasma, the maximum number of relativistic degrees of freedom reads
\begin{align}\label{eq:gMax}
    g_s(T_\text{RH})=\underbrace{106.75}_{\text{SM with one $H$}} + \underbrace{3\times 2\times \frac{7}{8}}_{3 \overline{\nu}} + \underbrace{8\times 2}_{L_\mu} + \underbrace{8}_{\Sigma} + \underbrace{2\times 3 \times 2}_{\phi, \chi } = 148.
\end{align}
If either reaction brings the lepto-axion into thermal equilibrium, the thermal lepto-axion abundance reads 
\begin{align}
    Y_b^\text{eq.} = \frac{45 \zeta(3)}{2\pi^4 g_s(T_\text{RH})}.
\end{align}
To interpolate between freeze-in and thermal freeze-out we
follow a similar approach to Ref.~\cite{Salvio:2013iaa}.
Assuming instantaneous reheating, approximately constant
relativistic degrees of freedom, and an initially negligible
thermal abundance, we can integrate the Boltzmann equation
$\dot{Y}_b = (\Gamma_{b\tau}+\Gamma_{b6})
(Y_b^\text{eq.}-Y_b)$ during radiation domination to obtain
\begin{align}\label{eq:Ybtherm}
    Y_b^\text{therm.} \simeq Y_b^\text{eq.}
    \left(1-e^{-r}\right), \quad \text{with} \quad
    r \equiv \left.
    \frac{\Gamma_{b\tau}+\frac{1}{5}\Gamma_{b6}}{H}
    \right|_{T_\text{RH}}.
\end{align}
The relative factor of $1/5$ arises from the different
temperature dependences of the two production rates.
The resulting abundance corresponds to an amount of
lepto-axion dark radiation of

\begin{align}\label{eq:Neffb}
    \Delta N_\text{eff}^b = 0.027 \est{Y_b^\text{therm.}}{Y_b^\text{eq.}} \left(\frac{106.75}{g_s(T_\text{RH})}\right)^\frac{4}{3} \simeq 0.017 \est{Y_b^\text{therm.}}{Y_b^\text{eq.}} \left(\frac{148}{g_s(T_\text{RH})}\right)^\frac{4}{3}.
\end{align}
If the QCD axion also reaches equilibrium we have 
\begin{align}
    \Delta N_\text{eff}^{a+b}  \simeq 0.034.
\end{align}
If the axions thermalize they will exacerbate the tension with the current limits in Eq.~\eqref{eq:NeffPlancK}  and Eq.~\eqref{eq:NeffPASD} on $\Delta N_\text{eff}$ from the thermal $\overline{\nu}$. 
Since monopole reheating in Sec.~\ref{sec:mono-dom} has to take place after inflationary reheating the entropy release from monopole confinement can reduce this contribution to the dark radiation abundance.

\section{Lepton Flavor Monopoles and Misalignment Dark Matter from a Light Lepto-axion}
In this section we describe the cosmology of lepton flavor monopoles and how they can lead to an epoch of early matter domination that is terminated by monopole confinement. This can lead to a novel isothermal period before the return to radiation domination. We discuss the relic abundance of coherent lepto-axion oscillations and how it can be affected by the  presence of monopole domination. The effective mass from a monopole or rather dyon background via the Witten effect turns out to be negligible for our scenario. Throughout this section we do not assume any tuning between different contributions to the neutrino masses, and exclusively rely on the instanton-induced lepto-axion mass. We take the LPQ symmetry to be broken before the end of visible inflation to avoid the domain wall problem. 

Here we assume a subdominant relic abundance of the QCD axion and  do not consider a specific baryogenesis scenario. Note that there exist scenarios where the QCD axion can be responsible for driving baryogenesis without contributing to the dark matter relic abundance. For instance baryogenesis could arise from the dynamics of a heavier QCD axion that later decays away \cite{Co:2022aav} and the prerequisite mass could come from the instantons of the quark analog of gauge-flavor unification in terms of the gauge group $\text{SU}(9)$ \cite{Delgado:2024pcv}.

\subsection{Monopoles}
In this section we describe some cosmological implications of lepton-flavor monopoles, including the possibility of an epoch of early matter domination, and their impact on the evolution of the lepto-axion via the Witten effect. For recent systematic studies on monopole production in the early Universe consult Refs.~\cite{Brummer:2025inh,Liveoak:2026muy,Brummer:2026wma,Liveoak:2026dtx}.

\subsubsection{Monopole abundance}\label{sec:lfMonopoles}
An abundance of lepton flavor monopoles can be generated if the breaking of $SU(3)_H$ occurs in multiple steps, and we consider first a phase transition from Sec.~\ref{sec:breaking} when $\Sigma$ and $\phi$ get vevs $v_3$ 
\begin{align}
    \text{SU}(3)_H \overset{v_3}{\rightarrow} \text{U}(1)_{L_\mu - L_\tau}.
\end{align}
If instead we had single-step breaking, as at $v_3=v_{\mu\tau}$, no monopoles would be formed to begin with. The magnetic coupling of a unit monopole charged under $\text{U}(1)_{L_\mu - L_\tau}$ is \cite{Dirac:1931kp}
\begin{align}
    h_3= \frac{4\pi}{g_3},
\end{align}
and the mass of this monopole obeys \cite{Bogomolny:1975de}  
\begin{align}
    m_M \gtrsim  \frac{8\pi v_3}{g_3},
\end{align}
where the factor of two arises from our normalization of the adjoint vev in Eq.~\eqref{eq:lfvevs}.

The initial monopole abundance at transition temperature depends on the nature of the underlying phase transition. Throughout this work we assume that only monopoles with the minimal magnetic charge are produced.  As long as the effective quartic self coupling $\lambda$ of the symmetry breaking scalar representation satisfies $\lambda>g_3$ \cite{Kibble:1980mv,Vilenkin:2000jqa} the monopole formation temperature reads 
\begin{align}
    T_M \simeq  v_3,
\end{align}
In order for the monopoles to be produced after inflation \cite{Guth:1980zm,Einhorn:1980ik} and reheating we take
\begin{align}
    v_3 < \text{Max}\left[\frac{H_I}{2\pi}, T_\text{max}\right],
\end{align}
where  $H_I/(2\pi)$  denotes the Gibbons-Hawking temperature \cite{Gibbons:1976ue} in terms of the  Hubble scale during inflation $H_I$  and  the largest temperature during non-instantaneous reheating $T_\text{max}$ \cite{Chung:1998rq}, which reduces to the usual reheating temperature $T_\text{RH}$ for instantaneous reheating. Even if $v_3$ were smaller than the de Sitter temperature during inflation with $H_I<\SI{4.8e13}{\giga\electronvolt}$\cite{Planck:2018jri}, the lepton flavor symmetry could still be thermally restored during reheating for $T_\text{max}>v_3$. Using the upper bound on the reheating temperature from  the upper limit on $H_I$ (see Eq.~\eqref{eq:TRH}) gives the following constraint 
\begin{align}
    v_3 < \SI{5.5e15}{\giga\electronvolt}.
\end{align}
Since we work in the regime of pre-inflationary breaking to avoid lepto-axion domain walls, roughly 
\begin{align}
    f_b > \text{Max}\left[\frac{H_I}{2\pi}, T_\text{max}\right],
\end{align}
we can immediately deduce that 
\begin{align}\label{eq:hierarchy}
   f_b>v_3.
\end{align}

In his original estimate of the monopole abundance, Kibble argued that, by causality, the correlation length $\xi_M$ of the symmetry-breaking scalars has to be less than the horizon size $1/H(v_3)$, which led to \cite{Kibble:1976sj}
\begin{align}\label{eq:Kibble}
    Y_i^\text{Kibble} = \mathcal{O}(0.1) \sqrt{g_\rho(v_3)} \est{v_3}{M_\text{Pl.}}^3 \simeq \mathcal{O}(10^{-26}) \est{v_3}{\SI{e10}{\giga\electronvolt}}^3,
\end{align}
and this expression can be interpreted as a lower limit on the monopole yield. In the following all yields $Y$ refer to the sum of monopoles and antimonopoles.
Zurek subsequently pointed out that the relevant length scale can be considerably smaller than the Hubble radius \cite{Zurek:1985qw}. In a second-order phase transition both the equilibrium correlation length and the relaxation time of the scalar field diverge as the temperature approaches $T_M$. Consequently, at some point the field can no longer keep up with the cooling of the Universe and the correlation length freezes out. Starting from a microscopic correlation length of order $1/(\sqrt{\lambda}\,v_3)$ \cite{Zurek:1985qw,Murayama:2009nj,Brummer:2025inh} in terms of the effective scalar self coupling $\lambda$, this leads to an enhanced monopole yield of
\begin{align}
      Y_{i}^\text{SO}\simeq \frac{1}{32} \est{\pi^2 g_\rho(v_3)}{90}^\frac{\nu-2}{2(1+\nu)} \left(\frac{5}{6}\lambda\right)^\frac{3}{2(1+\nu)}  \est{v_3}{M_\text{Pl.}/\sqrt{8\pi}}^\frac{3\nu}{1+\nu},
\end{align}
where $\nu$ is the critical exponent of the correlation length, which depends on the universality class of the transition. In the mean-field approximation $\nu=1/2$, and taking the relaxation time to scale with the correlation length as in Ref.~\cite{Murayama:2009nj}, we find a parametric enhancement of $(M_\text{Pl.}/v_3)^2$ over Kibble's estimate in Eq.~\eqref{eq:Kibble}.
The order of the phase transition depends on the scalar potential. In simple gauge-Higgs theories a sufficiently small scalar quartic relative to the squared gauge coupling favors a first-order transition, while for larger quartics determining the nature of the transition generally requires nonperturbative methods. For example, lattice studies of the three-dimensional $SU(3)$ gauge theory with an adjoint scalar find both first- and second-order transitions separated by a tricritical point \cite{Kajantie:1998yc}. In our case the desired pattern of symmetry breaking also involves a fundamental scalar and its interactions with the adjoint.

Fortunately we will see that, provided sufficiently many monopoles are produced, their subsequent annihilations determine their abundance largely independently of the details of the phase transition. We therefore content ourselves with an illustrative weakly first-order phase transition \cite{Brummer:2025inh}, leaving a study of the finite temperature scalar potential to future work.

For a first-order phase transition there can be substantial supercooling and a parametric separation between the critical temperature and the bubble nucleation temperature. We assume that supercooling is negligible so that we can still take $T_M \simeq v_3$. The monopole yield can then be estimated as~\cite{Einhorn:1980ik,Brummer:2025inh}
\begin{align}\label{eq:wFO}
    Y_i^\text{wFO} = \frac{90 (1-P_f) \beta^3}{256 \pi^3 g_{*\rho} v_b^3 v_3^3},
\end{align}
as the correlation length is given by the bubble radius at the time the phase transition completes. Here $P_f =0.71$ is the probability of sitting in a false vacuum, $\beta_\text{PT}$ the inverse bubble nucleation time and $v_b\leq 1$ the bubble wall velocity. For a fast enough transition we want $\beta\gg H(v_3)$, and we note the bubble velocity will be affected by interactions with the plasma. Compared to Kibble's original estimate in Eq.~\eqref{eq:Kibble} the monopole yield is larger by roughly $(\beta/(H(v_3) v_b))^3$. Therefore we will consider the following benchmark
\begin{align}
    \frac{\beta}{H(v_3)}= 100,\quad v_b=0.1.
\end{align}
Determining these parameters from first principles is  beyond the scope of this work.

Here we do not include pair production from the thermal bath, because the resulting rate will be double Boltzmann suppressed (see Ref.~\cite{Liveoak:2026dtx} for a reappraisal of that assumption). The reduction of the monopole abundance is a two-step process called the diffuse capture mechanism \cite{Preskill:1979zi,Goldman:1980sn,Vilenkin:2000jqa}. 
The idea is the following: Monopoles and their antiparticles first lose energy via their interaction with relativistic bath particles. The low-energy monopoles and antimonopoles can then approach one another closely enough for capture, followed by almost immediate annihilation into gauge and scalar bosons.

Scattering of relativistic charged particles in the plasma induces a drag force on a slowly moving monopole, $\vec{F}_\text{drag}=-B T^2 \vec{v}_M$, where the dimensionless drag coefficient is estimated as \cite{Preskill:1979zi,Goldman:1980sn,Vilenkin:2000jqa,Banerjee:2024ykz}
\begin{align}\label{eq:B}
    B= C \frac{2 \pi}{9} \sum_i c_i  g_i Q_i^2 \est{g_3 h_3}{8\pi}^2\simeq  1.75\; C, 
\end{align}
where $c_i = 1/2\;(1)$ for fermions (bosons), $g_i$ denotes the number of internal degrees of freedom  and $Q_i$ stands for the charge under $\text{U}(1)_{L_\mu-L_\tau}$. In our case the sum runs over the four massive Dirac fermions (four spin degrees of freedom each) contained in $L_{\mu,\tau}, e_{\mu,\tau}, \overline{\nu}_{\mu,\tau}$ as well as the light charged component\footnote{Only one of the two other components of $\chi$  is charged under $\text{U}(1)_{L_\mu-L_\tau}$ and both typically have masses of $\mathcal{O}(v_3)$, so we do not expect them to be relativistic for $T<v_3$.} of the $\text{U}(1)_{L_\mu-L_\tau}$ breaking complex scalar triplet $\chi$, and we take the massive lepton flavor gauge bosons to be non-relativistic and therefore Boltzmann suppressed. 
Here $C$ denotes the Coulomb logarithm arising from the angular integral over small-angle scattering, which we estimate as \cite{Vilenkin:2000jqa,Banerjee:2024ykz}
\begin{align}
    C\simeq - \log\left(\frac{3 \zeta(3)  \alpha_3^2 }{4\pi^2}\right).
\end{align}
Numerically we find that $B\simeq 12.2\;(20.3)$ for $\alpha_3=0.1\;(0.01)$. 
Using the above one can determine the mean free path of the monopole in the thermal bath \cite{Khoze:2014woa}
\begin{align}
    l_\text{free} = \frac{1}{B T} \sqrt{\frac{m_M}{T}},
\end{align}
and if this length scale is smaller than the capture radius \cite{Khoze:2014woa}
\begin{align}
    l_\text{capt.} = \frac{4\pi}{g_3^2 T},
\end{align}
the attraction between monopole-antimonopole pairs leads to efficient monopole annihilations. 
The corresponding freeze-out temperature, below which monopole annihilations decouple, is given by \cite{Preskill:1979zi,Khoze:2014woa} 
\begin{align}
    T_\text{FO} = \frac{(4\pi)^2 m_M}{h^4 B^2}   \simeq  \SI{1.5e-3}{}\; v_3\left(\frac{\alpha_3}{0.1}\right)^\frac{3}{2} \left(\frac{12.2}{B}\right)^2.
\end{align}
We find for $\alpha_3<1$ that $T_\text{FO}$ is always below $v_3$. The interpolating expression for the monopole yield including annihilations is given by \cite{Preskill:1979zi}
\begin{align}\label{eq:YM}
    Y_M(T\geq T_\text{FO}) = \left[\frac{1}{Y_i^\text{wFO}} + \frac{1}{Y_\text{FO}} \left(\frac{T_\text{FO}}{T}-\frac{T_\text{FO}}{v_3}\right)\right]^{-1},
\end{align}
in terms of the freeze-out abundance of monopoles \cite{Preskill:1979zi}
\begin{align}\label{eq:diffuse}
  Y_\text{FO} = \sqrt{\frac{45}{4\pi^3 g_S}} \frac{32\pi^3}{h_3^6 B} \frac{m_M}{M_\text{Pl.}}\simeq 4\times10^{-14} \est{\alpha_3}{0.1}^\frac{5}{2} \est{12.2}{B} \est{v_3}{\SI{e10}{\giga\electronvolt}},
\end{align}
and we can re-express this in terms of the asymptotic values as 
\begin{align}
    Y_M \simeq \begin{cases}
        Y_i^\text{wFO} &\text{for} \quad T\simeq v_3 \quad \text{or} \quad Y_i^\text{wFO} \ll \frac{T}{T_\text{FO}}Y_\text{FO},\\
        \frac{T}{T_\text{FO}} Y_\text{FO} &\text{for} \quad T_\text{FO}\leq T\ll v_3 \quad \text{and} \quad Y_i^\text{wFO} \gg \frac{T}{T_\text{FO}}Y_\text{FO},\\
        Y_\text{FO} &\text{for} \quad T\leq T_\text{FO} \quad \text{and} \quad Y_i^\text{wFO} \gg Y_\text{FO}.
    \end{cases}
\end{align}
Annihilations cannot further reduce the abundance for $Y_i^\text{wFO} < Y_\text{FO}$  \cite{Preskill:1979zi}, which happens for
\begin{align}
    v_3 < \SI{6.8e12}{\giga\electronvolt} \est{\alpha_3}{0.1}^\frac{5}{4} \estsq{12.2}{B} \est{100}{\beta/H(v_3)}^\frac{3}{2} \est{v_b}{0.1}^\frac{3}{2}.
\end{align}
We can write the late-time yield in a more compact form
\begin{align}
    Y_M(T\ll v_3) = \text{Min}[Y_\text{FO}, Y_i^\text{wFO}].
\end{align}

\subsubsection{Monopole confinement}
\begin{figure}[t]
    \centering
    \includegraphics[width=0.6\linewidth]{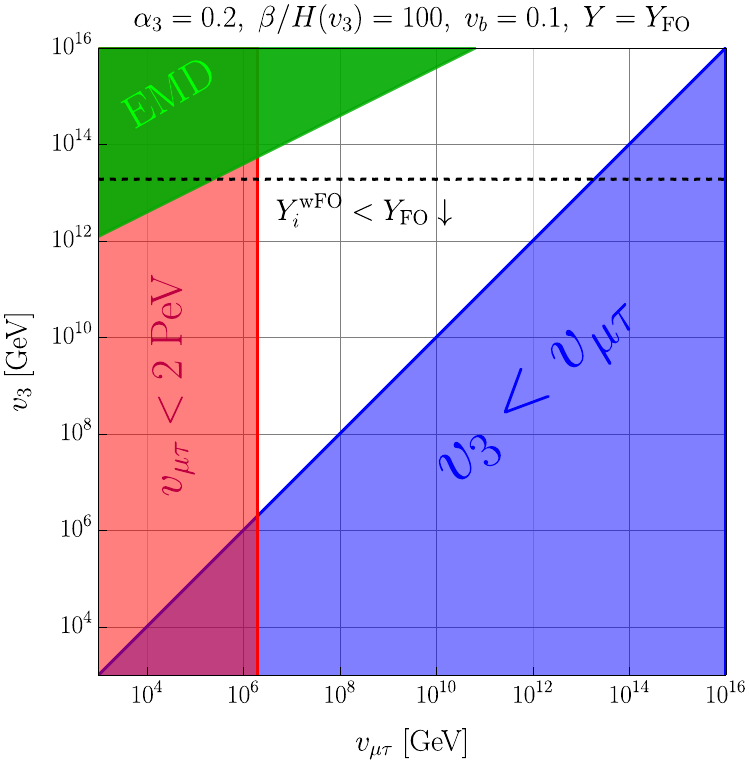}
    \caption{Parameter space for monopole confinement with the yield set by monopole annihilations. Below the black dashed line  the yield is instead set by  the initial abundance from a weak first-order phase transition. In the green region monopoles lead to early matter domination (EMD) and in the red region the  value of $v_{\mu\tau}$ is below the value inferred from dark radiation from right-handed neutrinos in Eq.~\eqref{eq:lower}.}
    \label{fig:triangle}
\end{figure}

Since magnetic monopoles are stable due to their topological charge, their abundance could overclose the Universe or explain the dark matter relic abundance \cite{Murayama:2009nj,Kawasaki:2015lpf,Kawasaki:2017xwt,Sato:2018nqy,Brummer:2026wma,Bagherian:2026jxz}. In our model this would require an unbroken $\text{U}(1)_{L_\mu-L_\tau}$, which would not only necessitate tiny values for the gauge coupling $g_3$ to be viable \cite{Heeck:2014zfa,Escudero:2019gzq}, but also lead to problems with dark radiation from right-chiral neutrinos
in light of Eq.~\eqref{eq:lower}.

In Refs.~\cite{Nielsen:1973cs,Nambu:1974zg,Mandelstam:1974pi,Langacker:1980kd,Lazarides:1981fv,Vilenkin:1982hm} it was shown that monopoles   confine when an abelian gauge symmetry like $\text{U}(1)_{L_\mu - L_\tau}$ is spontaneously broken. Here  this occurs via the condensation of one component of the  scalar triplet $\chi$ with the vev $v_{\mu\tau}$ and we take the phase transition temperature to be 
\begin{align}
    T_\text{str.} \simeq v_{\mu\tau}.
\end{align}
The breaking of the abelian gauge symmetry leads to the formation of cosmic strings with a magnetic flux of 
\begin{align}
    \Phi = \frac{4\pi}{g_3}= h_3
\end{align}
that attach to the monopole or antimonopole with winding number one.
The string tension can pull a monopole-antimonopole pair  together so that they can eventually  annihilate. The average distance between a monopole-antimonopole pair reads
\begin{align}
    d_M = \left(Y_M s\right)^{-\frac{1}{3}}
\end{align}
and the contribution to the energy of the string-monopole system from the linear flux tube potential is given by 
\begin{align}
    E = \mu_\text{str.} d_M\Big|_{T=v_{\mu\tau}},
\end{align}
in terms of the string tension, which can be written in  terms of $v_{\mu\tau}$ as \cite{Nielsen:1973cs}
\begin{align}
    \mu_\text{str.} \simeq 2\pi v_{\mu\tau}^2.
\end{align}
Even for a nearly straight string, the monopole and antimonopole are unlikely to collide head-on and annihilate on their first encounter, since the string thickness $\sim 1/v_{\mu\tau}$ can be parametrically larger than the monopole core radius $\sim 1/v_3$ \cite{Vilenkin:2000jqa}.
Akin to the previously discussed diffuse capture mechanism (see  Eq.~\eqref{eq:B}) the monopole separation can decrease via dissipating energy to the ambient thermal bath by scattering with the $\text{U}(1)_{L_\mu-L_\tau}$ charged particles.
We neglect energy loss through gauge boson radiation, which is expected to be subdominant to plasma friction near the string formation temperature \cite{Vilenkin:2000jqa}.
Since we again take the monopole-antimonopole annihilations to gauge and scalar bosons to be practically instantaneous, the timescale of the dissipation of the monopole-string network is given by the aforementioned capture process.  The energy loss rate via plasma scattering reads
\cite{Vilenkin:2000jqa}
\begin{align}\label{eq:power}
    \dot{E}_\text{frict.} \simeq - B T^2 v_M^2 e^{-m_{\mu\tau} r_s (T)} \left(1+ m_{\mu\tau} r_s (T)\right),
\end{align}
where we included the Yukawa suppression due to the $\text{U}(1)_{L_\mu-L_\tau}$ gauge boson of mass $m_{\mu\tau}= g_3 v_{\mu\tau}/\sqrt{2}$  in terms of the plasma screening length $r_s(T)$ following Ref.~\cite{Dunsky:2021tih}
\begin{align}
    m_{\mu\tau} r_s (T) = \frac{v_{\mu\tau}}{T} \estsq{60}{\zeta(3) \pi g_{\rho}^{\mu\tau}},
\end{align}
where $g_{\rho}^{\mu\tau}=15$ denotes the effective number of degrees of freedom charged under $\text{U}(1)_{L_\mu-L_\tau}$ and we  include fermions and the radial mode of the symmetry breaking scalar. 
Under the influence of the acceleration from the string and the drag from the plasma, the monopole velocity $v_M$ follows a steady-state solution \cite{Dunsky:2021tih} 
\begin{align}
    v_\text{drag} = \frac{\mu_\text{str.}}{B T^2  e^{-m_{\mu\tau} r_s (T)} \left(1+ m_{\mu\tau} r_s (T)\right)},
\end{align}
until it reaches the maximum value allowed by energy conservation \cite{Vilenkin:2000jqa} 
\begin{align}
    v_\text{max} = \text{Min}\left[1, \sqrt{\frac{ \mu_\text{str.} d_M}{m_M}}\right].
\end{align}
For numerical applications we parameterize the velocity as\footnote{Here we depart from Ref.~\cite{Dunsky:2021tih}, which has an analogous expression $\text{Max}[v_\text{drag}, v_\text{max}]$. The reason for the change is that physically $v_\text{drag}$ cannot become larger than $v_\text{max}$, so should the numerical value of $v_\text{drag}$ become too large we switch to $v_\text{max}$.}
\begin{align}
    v_M = \text{Min}[v_\text{drag}, v_\text{max}].
\end{align}
According to the analysis of Ref.~\cite{Dunsky:2021tih} monopoles are typically not relativistic enough for $B>1$ to have a non-negligible gravitational wave signal.
An order-of-magnitude estimate for the timescale of the dissipation can be found from 
\begin{align}\label{eq:dissip}
    \tau_\text{dis.} \equiv \frac{E}{|\dot{E}_\text{frict.}|}
\end{align}
The ratio of $\tau_\text{dis.}$ over the Hubble time $t(T)=1/(2H(T))$ during radiation domination turns out to be \cite{Vilenkin:2000jqa,Nomura:2015xil,Dunsky:2021tih} 
\begin{align}\label{Eq:dissip}
\frac{\tau_\text{dis.}}{t(v_{\mu\tau})} \simeq \begin{cases}
3 \frac{B v_{\mu\tau}}{Y_M^\frac{1}{3} M_\text{Pl.}} &\quad \text{for} \quad v= v_\text{drag.}\\
     30\frac{v_{\mu\tau}}{B Y_M^\frac{1}{3}M_\text{Pl.}} &\quad \text{for} \quad v_
     \text{max}= 1,\\
    60  \frac{v_3}{\sqrt{\alpha_3}\; B M_\text{Pl.}}  
    &\quad \text{for} \quad v_\text{max} \ll1.
    \end{cases},
\end{align}
Because the  monopole yield that is smaller than unity only appears with a power of $1/3$ it is evident that the dissipation can occur fast enough already for our baseline assumption $v_{\mu\tau}<v_3\ll M_\text{Pl.}$.
These estimates assume that the correlation length $\xi$ of the field forming the cosmic strings is at least comparable to the average inter-monopole separation. For $\xi\ll d_M$ the strings initially follow Brownian trajectories and their subsequent evolution is more involved \cite{Vilenkin:2000jqa,Nomura:2015xil,Dunsky:2021tih}. We do not consider this possibility further.

\subsubsection{Monopole domination}\label{sec:mono-dom}
\begin{figure}[t]
    \centering
    \includegraphics[width=0.8\linewidth]{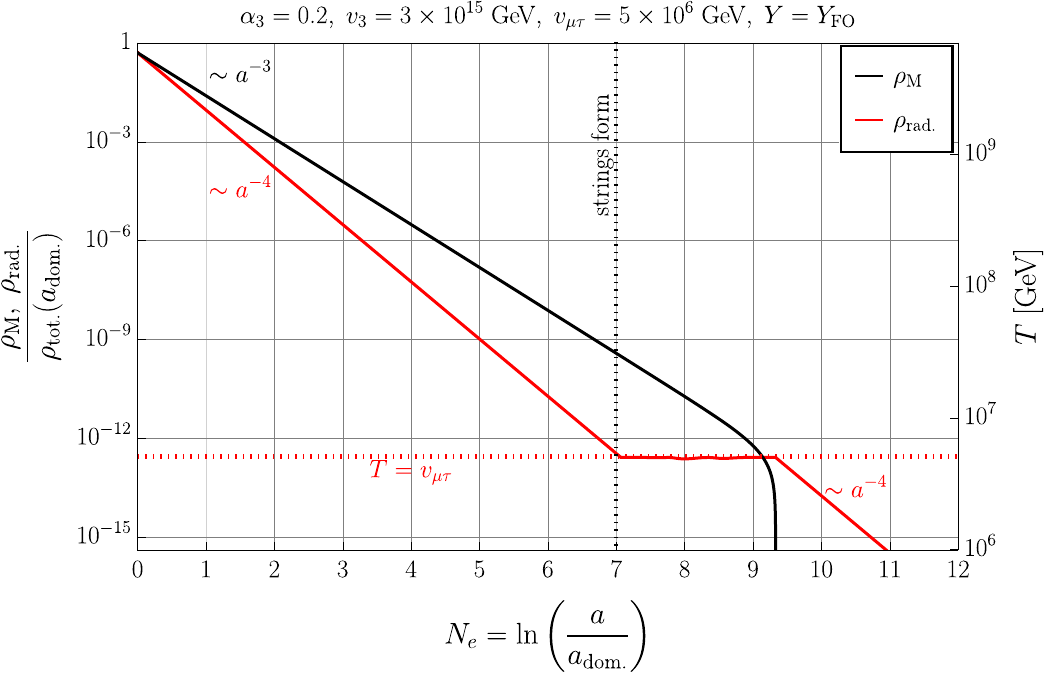}
    \caption{Evolution of the energy density stored in the monopoles and radiation as a function of the scale factor after the onset of monopole domination at $a_\text{dom.}$. One can see that the temperature remains constant after the formation of cosmic strings at $T=v_{\mu\tau}= \SI{5e6}{\giga\electronvolt}$, until the monopoles' energy density scaling as $\sim 1/a^3$ has redshifted below the energy density of radiation.}
    \label{fig:dom}
\end{figure}

Monopoles start to dominate over the radiation density at a temperature of 
\begin{align}
    T_\text{dom} \simeq \frac{4 g_s(T_\text{dom})}{3 g_{\rho}(T_\text{dom})} m_M Y_M,
\end{align}
where $Y_M$ refers to the sum of monopoles and antimonopoles, 
and this leads to an epoch of early matter domination that ends when the monopoles disappear. Monopole domination occurs for 
\begin{align}
   T_\text{dom} > v_{\mu\tau},
\end{align}
where we recall from the $\overline{\nu}$ dark radiation abundance that we expect 
$v_{\mu\tau}>\SI{2}{\peta\electronvolt}$ (see Eq.~\eqref{eq:lower}), which imposes 
\begin{align}
    \frac{v_3 Y_M}{\sqrt{\alpha_3}}  > \SI{210}{\tera\electronvolt}.
\end{align}
If the monopole yield is determined by the freeze-out of annihilations (see Eq.~\eqref{eq:diffuse}) this gives a bound of 
\begin{align}
    v_3 > \SI{1.3e14}{\giga\electronvolt}  \est{0.1}{\alpha_3} \estsq{B}{12.2}.
\end{align}
In the absence of monopole confinement, a period of monopole domination would require an alternative mechanism to restore radiation domination before primordial nucleosynthesis, such as a second epoch of inflation \cite{Randall:1994fr}. The corresponding parameter space for two choices of the monopole yield was depicted in Fig.~\ref{fig:triangle}.

We envisage the following scenario for monopole confinement after monopole domination. Between $T_\text{dom}$ and $v_{\mu\tau}$ entropy is conserved $(T\sim 1/a)$ and at $T=v_{\mu\tau}$ entropy starts to be generated via the cosmic string enabled monopole confinement. Since temperatures above $v_{\mu\tau}$ typically thermally restore the $\text{U}(1)_{L_\mu-L_\tau}$ symmetry  the cosmic strings would disappear for $T>v_{\mu\tau}$ and the monopole capture process would be turned off. 
Here we assumed instantaneous thermalization of the radiation bath and the absence of hysteresis effects. We further neglected any temperature dependence of the string tension and assumed that cosmic strings were not formed in a first-order phase transition.
Provided the string network responds sufficiently rapidly, reheating is consequently frustrated and the temperature remains approximately constant at $T=v_{\mu\tau}$ \cite{Dixit:1991ym}, as the energy released by monopole annihilations compensates for the cooling due to cosmic expansion. Reheating completes at a later time  with the scale factor $a_\text{RH}$, when the monopole energy density, which even after the onset of entropy production approximately scales as  $1/a^3$ as long as $\rho_M\gg \rho_\text{rad.}$, redshifts below the now constant radiation energy density \cite{Kolb:2003ke}, so that the monopoles can dissipate without significantly heating the thermal bath. Remarkably, reheating from monopole confinement can thus be far from instantaneous, with the Universe passing approximately isothermally from matter domination to radiation domination.

Even though the temperature and hence the radiation's entropy density $s\sim T^3$ remain constant between $a(v_{\mu\tau})$ and $a_\text{RH}$ there still arises an entropy dilution factor from the expansion of the Universe 
\begin{align}\label{eq:dilute}
    D = \est{s(v_{\mu\tau}) a(v_{\mu\tau})^3}{s(a_\text{RH}) a_\text{RH}^3}= \est{a(v_{\mu\tau})}{a_\text{RH}}^3  \simeq \frac{v_{\mu\tau}}{T_\text{dom}}.
\end{align}
Although the reheating dynamics are different from the usual decay of a massive particle, the entropy release parametrically has the same expression. We can write the Hubble rate during the early matter-dominated epoch as 
\begin{align}\label{eq:HEMD}
    H^\text{EMD} = H(T_\text{dom.}) \times 
    \begin{cases}
     \est{T}{T_\text{dom.}}^\frac{3}{2} \quad &\text{for} \quad v_{\mu\tau}\leq T \leq T_\text{dom.},\\
     \est{a_\text{dom.}}{a(t)}^\frac{3}{2}\quad &\text{for} \quad  a(v_{\mu\tau})< a(t) < a_\text{RH}, 
     \end{cases}
\end{align}
where $H(T_\text{dom.})$ denotes the usual expression for a radiation-dominated Universe evaluated at $T_\text{dom.}$.

To check our analytical estimates, we numerically solve the following Boltzmann equations together with the Friedmann equation
\begin{align}
    \dot{\rho}_M + 3 H \rho_M &= - \Gamma_M \rho_M,\\
    \dot{\rho}_\text{rad.} + 4 H \rho_\text{rad.} &= \Gamma_M \rho_M,\\
    H&= \sqrt{\frac{8\pi}{3 M_\text{Pl.}^2}\left(\rho_M + \rho_\text{rad.}\right)},
\end{align}
in terms of the dissipation coefficient, that we parameterize on phenomenological grounds as 
\begin{align}
    \Gamma_M \equiv \frac{1}{\tau_\text{dis.}} \Theta\left(v_{\mu\tau}-T\right),
\end{align}
where we used Eq.~\eqref{eq:dissip} and the Heaviside function encodes the effect of symmetry restoration above $v_{\mu\tau}$.  In Fig.~\ref{fig:dom} we display the evolution of the different energy densities for monopoles whose yield is determined by the freeze-out of annihilations. One can clearly see the plateau of constant radiation energy density or temperature once the strings form at $T=v_{\mu\tau}$. The constant-temperature phase lasts about $\Delta N_e = \text{ln}\left(a_\text{RH}/a(v_{\mu\tau})\right) \simeq  2.3$ e-foldings, which agrees well with the analytical result $\Delta N_e \simeq 2.4$ computed from Eq.~\eqref{eq:dilute}.

\subsubsection{Lepto-axion mass from a dyon background via the Witten effect?}
Through the Witten effect \cite{Witten:1979ey}, lepton flavor monopoles acquire an electric charge under $\text{U}(1)_{L_\mu-L_\tau}$ which depends on the background value of the lepto-axion field, thus becoming dyons. Their electric charges are given by\footnote{While fundamental matter carries electric charge $g_3/2$, the electric collective coordinate of the embedded $\mathrm{SU}(2)$ monopole gives a tower of dyons with charge spacing $g_3$. Furthermore, the horizontal topological angle is $\theta_H=2\theta_b$.}
\begin{align}\label{eq:quant}
    q = g_3 \left(n-\frac{\theta_b}{\pi}\right), \qquad n\in\mathbb{Z},
\end{align}
where the states with $n\neq 0$ are the dyons of the charge lattice at $\theta_b = 0$. Since the electrostatic energy of a dyon is proportional to the square of its electric charge, its mass acquires a quadratic dependence on the lepto-axion field value \cite{Jeong:2023gjc}. As we motivate below,
\begin{align}\label{eq:mD}
    m_D(\theta_b) = m_M \left(1+  \frac{\alpha_3^2}{2\pi^2}  \left(\theta_b-\pi n\right)^2\right).
 \end{align}
For $n=0$ the electrostatic contribution is smaller than the monopole mass $m_M$ as long as 
\begin{align}\label{eq:dyon-subdom}
\theta_b< \frac{\sqrt{2}\pi}{\alpha_3}\simeq \frac{4.5}{\alpha_3},
\end{align}
which is always satisfied in practice. 
The dependence of the dyon energy on $\theta_b$ gives rise to a potential for the lepto-axion in a background of monopoles and antimonopoles with total number density $n_M=Y_Ms$ \cite{Fischler:1983sc}\footnote{One might worry that the potential in Eq.~\eqref{eq:mon-pot} is quadratic rather than periodic and therefore seems at odds with the lepto-axion's discrete gauge symmetry  $\theta_b \simeq \theta_b + \pi k,\; k\in \mathbb{Z}$. However one can compensate for the shift of the lepto-axion  by a shift of the dyonic level $n\rightarrow n+k $ in the extended charge quantization condition in Eq.~\eqref{eq:quant}. This is an example of a monodromy \cite{Reece:2023czb,Heidenreich:2023pbi}, where a tower of states reorganizes itself under the action of a symmetry and only the complete set of states is invariant under the symmetry.}
\begin{align}\label{eq:mon-pot}
    V_M = \left(m_D(\theta_b)-m_M\right) n_M \equiv \frac{1}{2}  \left(\frac{2\beta_M n_M}{ f_b}\right) \left(\theta_b-\pi n\right)^2 f_b^2,
\end{align}
which can be interpreted as an effective mass of \cite{Fischler:1983sc}
\begin{align}\label{eq:M}
    M^2= \frac{2\beta_M n_M}{f_b},
\end{align}
and in the following we consider only the simplest dyon with $n=0$. Here the dimensionless coefficient $\beta_M$ is defined as \cite{Fischler:1983sc,Kawasaki:2015lpf,Banerjee:2024ykz}
\begin{align}\label{eq:beta}
    \beta_M = \frac{\alpha_3}{2\pi^2 r f_b} , \quad \text{with}\quad r= \text{Max}[r_g,r_f],
\end{align}
in terms of the cutoff $r$ due to screening from electrically charged particles, which will depend on the Compton wavelength of the particles in question.  Here $r_g$ characterizes the finite size of the monopole core, while $r_f$ accounts for screening by light electrically charged fermions $f$ \cite{Callan:1982au}. We estimate
\begin{align}
    r_g = \frac{1}{2g_3v_3}, \qquad r_f = \frac{1}{m_f}.
\end{align}
Here all fermions are massless before electroweak symmetry breaking, so the above formula for $r_f$ does not apply, but we cannot just take $r=r_g$, as we did for illustration in Eq.~\eqref{eq:mD},  either.

One might have expected that in the presence of massless fermions the $\text{U}(1)_{L_\mu-L_\tau}$ topological angle could simply be rotated away. This requires, however, that the massless theory enjoy an appropriate chiral symmetry. In our case the leptons are massless because electroweak symmetry is restored, while their Yukawa interactions remain present \cite{Hook:2024als}. If one tried to rotate away the $\theta_b$ term via field redefinitions of the leptons, one would first move it into the $Y_\nu$ and $Y_\tau$ Yukawa interactions and then via redefinitions of $H_\nu$ and $H_e$ into the scalar term $\kappa_{\nu e} \sigma_\ell^2 H_\nu H_e$. This illustrates why the leading contribution involving the \(\kappa_{\nu e}\) interaction must contain the combination \(Y_\nu Y_e\kappa_{\nu e}^*\), invariant under independent rephasings of the two Higgs doublets, which already appeared in the one-loop graph on the left of Fig.~\ref{fig:inst}. An estimate of the lepto-axion dependence of the monopole free energy in a bath of massless fermions, consistent with the above spurion analysis, leads us to
\begin{align}
    \frac{1}{r}= \frac{\varepsilon}{r_g},
\end{align}
with 
\begin{align}\label{Eq:smalleps}
\varepsilon\simeq \frac{|Y_\nu Y_\tau\kappa_{\nu e}|f_b^2} {2M_{H_\nu}^2} \simeq\frac{2|m_{\nu}^{\rm T2}|m_\tau}{v_e^2}\simeq 5.6\times 10^{-11} \est{|m_\nu^\text{T2}|}{\SI{0.05}{\electronvolt}} \est{m_\tau}{v_e}^2,
\end{align}
where we took $M_{H_\nu}\gg T$, but not necessarily $M_{H_e}\gg T$ as this would lead to even more suppression. The dependence of $f_b^2/M_{H_\nu}^2$ could have been anticipated from dimensional analysis given our previous argument for the appearance of  $Y_\nu Y_e \kappa_{\nu e}^\star$.
With this ingredient we arrive at
\begin{align}
    M^2(T) = \frac{4\alpha_3^\frac{3}{2} \varepsilon v_3 Y_M s(T)}{\pi^\frac{3}{2} f_b^2}.
\end{align}
This effective mass  inherits a non-trivial temperature dependence  from $n_M$
\begin{align}\label{eq:scaling}
    M^2\sim 
    \begin{cases}
        T^3 \quad &\text{for}\quad Y_M = Y_i \quad \text{or} \quad Y_M = Y_\text{FO}, \\
        T^4 \quad &\text{for}\quad Y_M = (T/T_\text{FO}) Y_\text{FO}.
    \end{cases}
\end{align}
The oscillations in the potential from the Witten effect begin when $H(T_\text{osc.}^M) = M(T_\text{osc.}^M)$, which leads us to define 
\begin{align}\label{eq:ToscM}
    T_\text{osc.}^M \simeq \SI{130}{\giga\electronvolt}
    \est{\alpha_3}{0.1}^4
    \est{12.2}{B}
    \est{m_\nu^\text{T2}}{\SI{0.05}{\electronvolt}}
    \est{m_\tau}{v_e}^2
    \est{v_3}{f_b}^2,
\end{align}
where we used the yield after monopole annihilations from Eq.~\eqref{eq:diffuse}.
It is evident that this temperature is far below the temperature of monopole confinement $v_{\mu\tau}>\SI{2}{\peta\electronvolt}$ unless $m_\nu^\text{T2}$ were larger by four orders of magnitude for the reference parameters in Eq.~\eqref{eq:ToscM}.\footnote{One can imagine that the tuned Type II seesaw ansatz that we use to selectively enhance the $\kappa_{\nu e}$ contribution to the instanton-induced $m_b$ in Sec.~\ref{sec:DWO} could also allow an enhancement of the dyonic mass contribution $M$. We leave this possibility for future work.}
Hence we do not expect oscillations in the dyon potential to alter the history of the lepto-axion before it oscillates in the instanton potential, unlike the cases considered in Refs.~\cite{Nomura:2015xil,Kawasaki:2015lpf,Kawasaki:2017xwt,Sato:2018nqy,Nakagawa:2020zjr,Nakagawa:2021nme,Jeong:2023gjc,Banerjee:2024ykz,Bagherian:2026jxz,Cheng:2026ndm}. This conclusion is independent of the choice of yield $Y_M$ and stems from the tiny value of the screening factor $\varepsilon$ in Eq.~\eqref{Eq:smalleps}.
Due to the smallness of $M$ we also do not expect the lepto-axion fluctuations that can arise from non-adiabatic monopole confinement to matter in practice, since their energy density will be far below that of the zero-mode oscillations.

\subsection{Dark matter} \label{sec:darkMatter}
The lepton flavor monopoles may have little impact on the mass of the lepto-axion, but they can have quite a substantial impact on its relic abundance. We first show that in a conventional radiation-dominated Universe the lepto-axion can account for all of the dark matter through the misalignment mechanism over a wide range of masses, including much of the parameter space traditionally associated with the QCD axion. We then explore how an early epoch of monopole domination followed by isothermal reheating can dilute the lepto-axion abundance, allowing for dark matter as heavy as $\mathcal{O}(100\,\text{keV})$. We conclude by examining the constraints from dark matter isocurvature and how they might be alleviated in the latter scenario.
Throughout we assume that the relic abundance of the QCD axion is negligible. In the limit $v_u\simeq v_{\rm EW}$ and $v_\nu\ll v_e$, the kinetic mixing derived in Eq.~\eqref{eq:kinmixing} is of order $v_e^2/(f_af_b)$ and we can safely neglect conversion between the two axions for the benchmarks considered here.

\subsubsection{Lepto-axion misalignment}
\begin{figure}[t!]
    \centering
    \includegraphics[width=\linewidth]{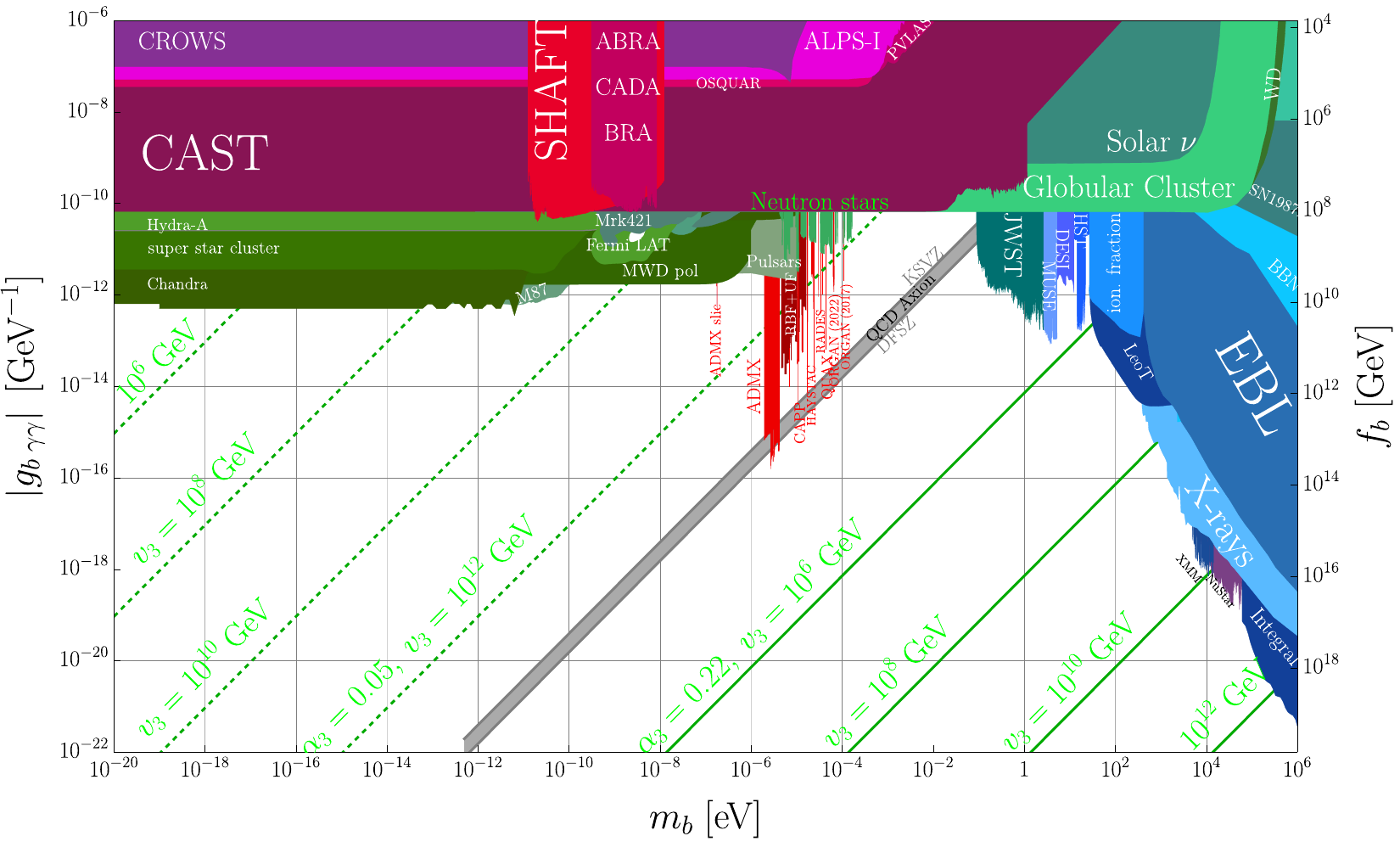}
    \caption{Isocontours for lepto-axion mass for select values of $\alpha_3= 0.19,\;0.05$ and $v_3$ between $\SI{e6}{\giga\electronvolt}$ and $\SI{e12}{\giga\electronvolt}$ in the space of dark matter direct detection experiments relying on the axion--photon coupling $g_{b\gamma\gamma}\sim 1/f_b$. Here we set $C_e=1$ (see Eq.~\eqref{eq:Ce}) and for $C_e<1$ all lines are shifted downwards to smaller $g_{b\gamma \gamma}$. The gray band is the prediction for the canonical KSVZ \cite{Kim:1979if,Shifman:1979if} and DFSZ \cite{Zhitnitsky:1980tq,Dine:1981rt} QCD axion models. For the experimental limits consult Ref.~\cite{AxionLimits}.}
    \label{fig:landscape}
\end{figure}

The equation of motion of the lepto-axion reads
\begin{align}
    \ddot{\theta}_b + 3 H \dot{\theta}_b +  \frac{m_b^2}{2}\sin{\left(2\theta_b\right)}=0,
\end{align}
and we will provide analytical estimates to determine the energy density stored in the coherent lepto-axion oscillations. Note that we assume pre-inflationary breaking of the $\text{U}(1)_\text{LPQ}$ symmetry to get rid of the domain wall problem, and consequently the initial misalignment angle $\theta_i\in [-\pi/2,\pi/2]$ is a free parameter. We will show that the lepto-axion can account for the whole dark matter abundance for both large and ultralight masses typically inaccessible to the conventional QCD axion.

The lepto-axion starts to oscillate in its instanton-induced potential at the temperature $    T_\text{osc.}^\text{RD}$ defined via $3H(T_\text{osc.}^\text{RD}) = m_b$, which during radiation domination is given by 
\begin{align}
    T_\text{osc.}^\text{RD} \simeq \SI{37}{\kilo\electronvolt} \sqrt{\frac{m_b}{\SI{e-18}{\electronvolt}}}.
\end{align}
Once the oscillations are well underway, the comoving number density \(a^3 n_b^\text{mis.}\) becomes an adiabatic invariant, where in the harmonic approximation
\begin{align}
  n_b^\text{mis.}(T) =  \frac{1}{2} m_b \theta_b(T)^2 f_b^2 
\end{align}
where $\theta_b(T)$ denotes the amplitude of the oscillations. Thus the coherently oscillating field can be interpreted as a collection of non-relativistic lepto-axions with number density $n_b^\text{mis.}$, and $\theta_b(T)\sim T^{3/2}$ for constant $g_s$. The energy density from these  lepto-axion oscillations when normalized to the entropy density at the onset of oscillations  is given by \cite{Preskill:1982cy,Abbott:1982af,Dine:1982ah}
\begin{align}\label{eq:OmegaDM}
    \frac{\rho_b^\text{mis.}}{s} = \frac{m_b n_b^\text{mis.}}{s} \Big|_{T=T_\text{osc}^\text{RD}}   \simeq 9\pi \frac{g_\rho}{g_s}\;T_\text{osc.}^\text{RD} F(\theta_i) \est{\theta_i f_b}{M_\text{Pl.}}^2,
\end{align}
where we introduced a phenomenological parameterization $F(\theta_i)$ that takes into account anharmonic corrections, which become relevant when $\theta_i$ gets close to $\pi/2$ for our model \cite{Lyth:1991ub,Arvanitaki:2019rax,DiLuzio:2021gos},
\begin{align}
    F(\theta_i) \equiv 
    \begin{cases}
        \left[1-\log\left(1-\left|\frac{2 \theta_i}{\pi}\right|^3\right)\right]^{1.3} \quad &\text{for}\quad \left|\left|\theta_i\right|-\frac{\pi}{2}\right|>0.01,\\
     0.06 \left[\log\left(\frac{1.16}{\frac{\pi}{2}-|\theta_i|}\right) + 4\log\left(\log\left(\frac{1.16}{\frac{\pi}{2}-|\theta_i|}\right)\right)\right]^2  \quad &\text{for}\quad \left|\left|\theta_i\right|-\frac{\pi}{2}\right|<0.01.
    \end{cases}
\end{align}
Parametrically the dark matter relic abundance turns out to be 
\begin{align}\label{eq:Omis}
     \frac{\rho_b^\text{mis.}}{s}  \simeq \SI{0.44}{\electronvolt} \times \mathcal{R}\;   \theta_i^2 F(\theta_i) \times \estsq{m_b}{\SI{e-18}{\electronvolt}}
\left(\frac{f_b}{\SI{e16}{\giga\electronvolt}}\right)^2,
\end{align}
which corresponds to the observed relic abundance of $h^2 \Omega_\text{DM}=0.12$ \cite{Planck:2018vyg}, and the suppression factor $\mathcal{R}$ will be defined below. Here we chose an ultralight mass $m_b =\SI{e-18}{\electronvolt} $ for the lepto-axion 
in the regime of \enquote{Fuzzy Dark Matter} \cite{Hu:2000ke,Hui:2016ltb} together with a GUT scale decay constant $f_b =\SI{e16}{\giga\electronvolt}$.
Such tiny masses are  inaccessible for the conventional QCD axion (see, e.g., Refs.~\cite{Hook:2014cda,DiLuzio:2021pxd,Bera:2026avm} for attempts in that direction), but in our model we can use Eq.~\eqref{eq:mb-est}  to estimate
\begin{align}
    m_b \simeq \SI{e-18}{\electronvolt}  \estsq{m_\nu^\text{inst.}}{\SI{6.4e-35}{\electronvolt}}
\estsq{m_\nu^\text{T2}}{\SI{0.05}{\electronvolt}}
\est{m_\tau}{v_e}
\est{v_3}{\SI{e8}{\giga\electronvolt}}^2 \est{\SI{e16}{\giga\electronvolt}}{f_b},
\end{align}
where the chosen reference value $m_\nu^\text{inst.}$ corresponds to $\alpha_3=0.0557$ and we took $C_e\lesssim 1$.
The mass of a dark matter condensate is subject to constraints from structure formation, and one of the tightest limits of $m_b>\mathcal{O}(\SI{e-20}{\electronvolt})$ comes from the Lyman-$\alpha$ forest \cite{Rogers:2020ltq}. Limits from the heating of star clusters in ultrafaint dwarf galaxies are up to an order of magnitude stronger \cite{Marsh:2018zyw,Dalal:2022rmp}, but rely on additional assumptions (comparable bounds have also been derived for post-inflationary axions in e.g. Ref.~\cite{Amin:2022nlh}). For concreteness we impose
\begin{align}
    m_b >\SI{e-19}{\electronvolt},
\end{align}
which requires 
\begin{align}\label{eq:fbUpper}
    f_b < \frac{\SI{1.5e16}{\giga\electronvolt}}{\theta_i \sqrt{F(\theta_i)}} \est{\SI{e-19}{\electronvolt}}{m_b}^\frac{1}{4},
\end{align}
in order to fit the relic abundance. 
We depicted the band in  the lepto-axion parameter space that reproduces the observed relic abundance  in the space of  direct detection experiments relying on the coupling to photons $g_{b\gamma\gamma}\sim 1/f_b$ in Fig.~\ref{fig:landscapeDM1} by varying the initial misalignment angle between $10^{-6}$ and $\pi/2 - 10^{-6}$, where the experimental limits were taken from the repository of Ref.~\cite{AxionLimits}. It is evident that there is some overlap with the QCD axion dark matter band and the window around $m_b>\mathcal{O}(\mu\text{eV}), \;f_b = \mathcal{O}(\SI{e13}{\giga\electronvolt})$ with an order-one misalignment angle is already being probed by terrestrial haloscope experiments. 

Lepto-axion decays to neutrinos, which might be testable with future cosmic neutrino background detectors \cite{McKeen:2018xyz,Chacko:2018uke}, matter only for decay constants far below $\mathcal{O}(\SI{e8}{\giga\electronvolt})$ \cite{Reig:2019sok,Berbig:2023uzs}. In our model the stellar cooling bound in Eq.~\eqref{eq:stellarcooling} already excludes this range.

\subsubsection{Dilution from an early monopole-dominated epoch}\label{sec:DM-EMD}
\begin{figure}[t!]
    \centering
    \includegraphics[width=\linewidth]{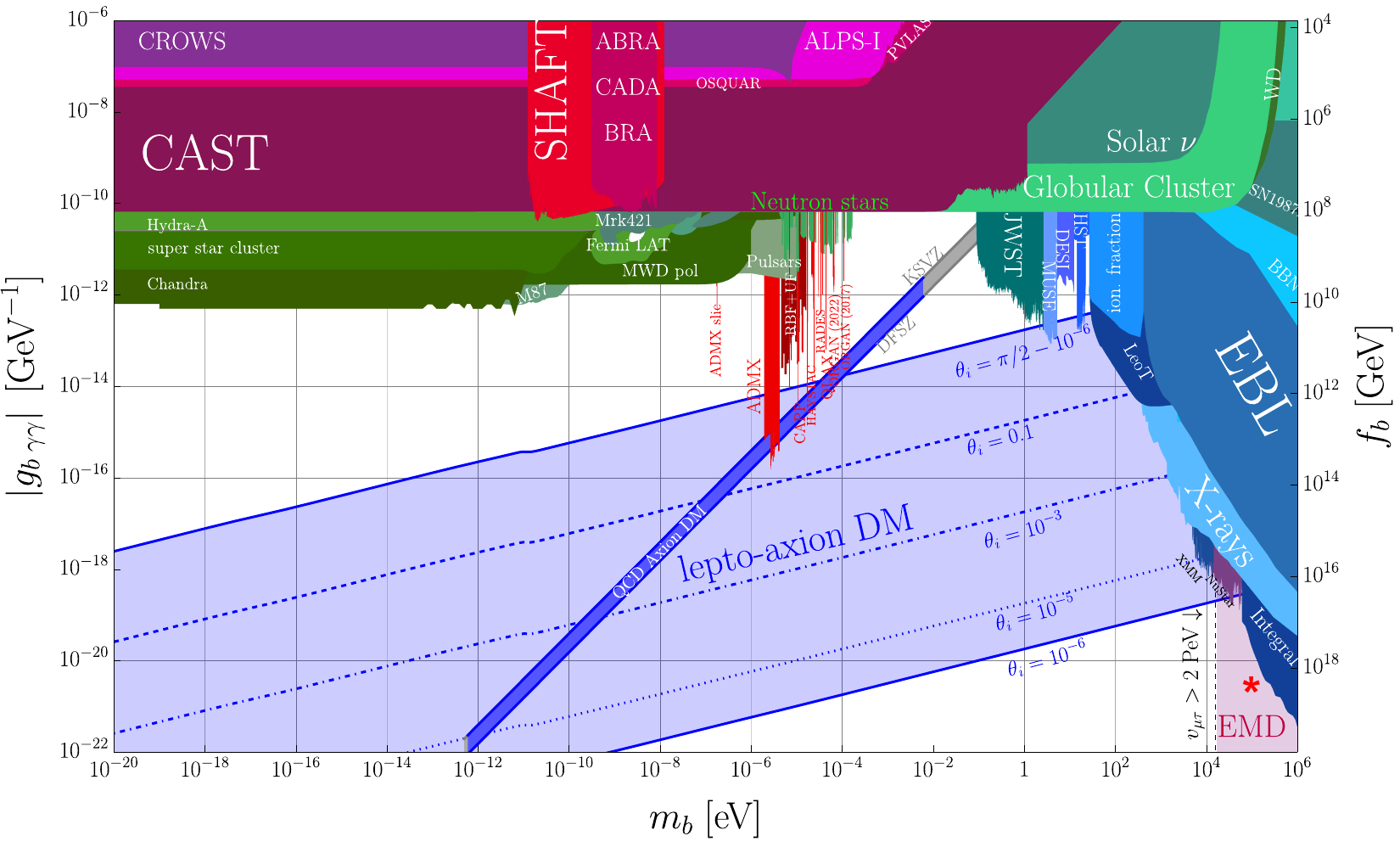}
    \caption{Parameter space for lepto-axion misalignment dark matter in the space of dark matter direct detection experiments relying on the axion--photon coupling $g_{b\gamma\gamma}\sim 1/f_b$. The blue band was obtained for radiation domination and by varying the initial misalignment angle $\theta_i$  between $10^{-6}$ and $\pi/2-10^{-6}$. The purple band labelled \texttt{EMD} for $m_b>\mathcal{O}(\SI{}{\kilo\electronvolt})$ takes the entropy release from early monopole domination with $v_{\mu\tau}<T_\text{osc.}^\text{RD}<T_\text{dom.}$ into account. The red star denotes the monopole entropy diluted point from Eq.~\eqref{eq:keV}. We depict the canonical QCD axion band for the KSVZ \cite{Kim:1979if,Shifman:1979if} and DFSZ axion models \cite{Zhitnitsky:1980tq,Dine:1981rt} in gray, and in the blue region a pre-inflationary QCD axion can account for the whole of dark matter. For the experimental limits consult Ref.~\cite{AxionLimits}.}
    \label{fig:landscapeDM1}
\end{figure}

In the relic abundance of Eq.~\eqref{eq:Omis} we also included the suppression factor $\mathcal{R}$
\begin{align}
    \mathcal{R}\equiv E \times D,
\end{align}
where the factor $E$ encodes the change in the abundance from oscillations that begin deep within matter domination and $D$ is the entropy dilution factor. For oscillations before monopole domination $(T_\text{osc.}^\text{RD}>T_\text{dom.})$ we have $E=1$ and the lepto-axion condensate is diluted by the full entropy release from Eq.~\eqref{eq:dilute}. 

If the oscillations begin deep within the monopole-dominated epoch \cite{Kawasaki:1995vt}, but before the entropy release 
$v_{\mu\tau} < T_\text{osc.}^\text{EMD} \ll T_\text{dom.}$ we find from Eq.~\eqref{eq:HEMD} that the oscillations begin at 
\begin{align}\label{eq:TOSCEMD}
    T_\text{osc.}^\text{EMD} = T_\text{dom.} \est{m_b}{3 H(T_\text{dom.})}^\frac{2}{3} = \frac{T_\text{osc.}^{\text{RD}\;\frac{4}{3}}}{T_\text{dom.}^\frac{1}{3}},
\end{align}
and this implies that this regime corresponds to   $v_{\mu\tau} (T_\text{dom.}/v_{\mu\tau})^\frac{1}{4} <T_\text{osc.}^\text{RD}\ll T_\text{dom.}$.
Without the subsequent entropy release we would find 
\begin{align}
    \frac{\rho_b^\text{mis.}}{s} \bigg(v_{\mu\tau} \est{T_\text{dom.}}{v_{\mu\tau}}^\frac{1}{4} <T_\text{osc.}^\text{RD}\ll T_\text{dom.}\bigg) \simeq  \frac{m_b^2 \theta_i^2  F(\theta_i) f_b^2}{2 s(T_\text{osc.}^\text{EMD})} = 9\pi \;T_\text{dom.} F(\theta_i) \est{\theta_i f_b}{M_\text{Pl.}}^2,
\end{align}
which by comparison with Eq.~\eqref{eq:OmegaDM} implies $E = T_\text{dom.}/T_\text{osc.}^\text{RD}$ and this factor by itself can be larger than unity. Since the lepto-axion is also subject to the full entropy release from Eq.~\eqref{eq:dilute} we nevertheless obtain an overall dilution of
\begin{align}\label{eq:R1}
     \mathcal{R}\bigg(v_{\mu\tau} \est{T_\text{dom.}}{v_{\mu\tau}}^\frac{1}{4} <T_\text{osc.}^\text{RD}\ll T_\text{dom.}\bigg)= \frac{T_\text{dom.}}{T_\text{osc.}^\text{RD}} \times \frac{v_{\mu\tau}}{T_\text{dom.}}= \frac{v_{\mu\tau}}{T_\text{osc.}^\text{RD}}.
\end{align}
Conversely if the lepto-axion starts to roll during the entropy production epoch $a(v_{\mu\tau})<a_\text{osc.}^\text{EMD}<a_\text{RH}$ the oscillations begin at the scale factor (see Eq.~\eqref{eq:HEMD})
\begin{align}\label{eq:aosc}
    a_\text{osc.}^\text{EMD} = a_\text{dom.} \est{3 H(T_\text{dom.})}{m_b}^\frac{2}{3},
\end{align}
which shows that this regime corresponds to $v_{\mu\tau}  <T_\text{osc.}^\text{RD} < v_{\mu\tau} (T_\text{dom.}/v_{\mu\tau})^\frac{1}{4}$.
Without the subsequent entropy release we would find 
\begin{align}
    \frac{\rho_b^\text{mis.}}{s}\bigg(v_{\mu\tau}  <T_\text{osc.}^\text{RD} < v_{\mu\tau} \est{T_\text{dom.}}{v_{\mu\tau}}^\frac{1}{4}\bigg)\simeq  \frac{m_b^2 \theta_i^2  F(\theta_i) f_b^2}{2 s(v_{\mu\tau})} = \frac{45 m_b^2 F(\theta_i) \theta_i^2 f_b^2}{4\pi^2 g_s v_{\mu\tau}^3},
\end{align}
where we used that in the isothermal regime we have $s(T)=s(v_{\mu\tau})$ and by comparing with Eq.~\eqref{eq:OmegaDM} one can see that $E= (T_\text{osc.}^\text{RD}/v_{\mu\tau})^3$, which by itself can also be larger than unity. To determine the amount of entropy released between $a_\text{osc.}^\text{EMD}$ and $a_\text{RH}$ we use  Eq.~\eqref{eq:aosc} and find
\begin{align}
    D\bigg(v_{\mu\tau}  <T_\text{osc.}^\text{RD} < v_{\mu\tau} \est{T_\text{dom.}}{v_{\mu\tau}}^\frac{1}{4}\bigg) = \est{ a_\text{osc.}^\text{EMD}}{a_\text{RH}}^3 = \est{3 H(v_{\mu\tau})}{m_b}^2 = \est{v_{\mu\tau}}{T_\text{osc.}^\text{RD}}^4,
\end{align}
which again leads to an overall suppression with 
\begin{align}
     \mathcal{R}\bigg(v_{\mu\tau}  <T_\text{osc.}^\text{RD} < v_{\mu\tau} \est{T_\text{dom.}}{v_{\mu\tau}}^\frac{1}{4}\bigg)= \est{T_\text{osc.}^\text{RD}}{v_{\mu\tau}}^3 \times \est{v_{\mu\tau}}{T_\text{osc.}^\text{RD}}^4 = \frac{v_{\mu\tau}}{T_\text{osc.}^\text{RD}},
\end{align}
which coincides with the expression for the dilution factor in Eq.~\eqref{eq:R1}. As long as the lepto-axion begins its oscillations deep within the monopole-dominated era it does not matter for the overall dilution factor if the oscillations commence before or during the entropy production epoch. This can be understood from the fact that 
the monopoles are the source of the entropy release and the energy densities of the monopoles and  the oscillating lepto-axion condensate both redshift like $1/a^3$ (as long as $\rho_M\gg \rho_\text{rad.}$), so after the start of the oscillations their ratio $\rho_M/\rho_b$ is conserved.  
We can summarize the total suppression of the yield as 
\begin{align}\label{eq:R}
        \mathcal{R}= \begin{cases}
        \frac{v_{\mu\tau}}{T_\text{dom.}}\quad &\text{for} \quad T_\text{osc.}^\text{RD} \geq  T_\text{dom.},\\ 
        \frac{v_{\mu\tau}}{T_\text{osc.}^\text{RD}}\quad &\text{for} \quad  v_{\mu\tau} <T_\text{osc.}^\text{RD}\ll T_\text{dom.},\\
         1 \quad &\text{for} \quad T_\text{osc.}^\text{RD}\leq v_{\mu\tau}.
    \end{cases}
\end{align}
The dilution factor $v_{\mu\tau}/T_\text{dom.}$ from the first line just shifts the band for the relic abundance to larger values of $\theta_i f_b$ (smaller $g_{b\gamma\gamma}$) at constant $m_b$. 
However in practice we will not encounter this, since we will see that the required values of $m_b$ are typically so large that the lepto-axion would not be stable enough over cosmic time scales. 

Something more interesting happens when oscillations begin during monopole domination. Since $3H\simeq m_b$ at the onset of oscillations, both the energy density of the lepto-axion condensate and that of the dominant monopole population are proportional to $m_b^2$ at this time. The lepto-axion thus constitutes a fraction of the matter density independent of its mass. Indeed the factor $v_{\mu\tau}/T_\text{osc.}^\text{RD}$ in the second line of Eq.~\eqref{eq:R} precisely cancels the mass dependence of Eq.~\eqref{eq:OmegaDM}, leaving \cite{Blinov:2019rhb}
\begin{align}\label{eq:nomass}
    \frac{\rho_b^\text{mis.}}{s}( v_{\mu\tau} <T_\text{osc.}^\text{RD}\ll T_\text{dom.}) &\simeq 9\pi\; v_{\mu\tau} F(\theta_i) \est{\theta_i f_b}{M_\text{Pl.}}^2\\
    &\simeq \SI{0.44}{\electronvolt} \times \est{\theta_i}{1.6\times10^{-8}}^2 \est{v_{\mu\tau}}{\SI{2.2}{\peta\electronvolt}} \est{f_b}{\SI{2e18}{\giga\electronvolt}}^2 \nonumber,
\end{align}
and thus changes the shape of the band for the relic density. The domain of validity  for this regime requires $m_b < 3 H(T_\text{dom.})$, which   for the monopole yield from annihilations in Eq.~\eqref{eq:diffuse} can be cast as
\begin{align}
    m_b < \SI{5.7}{\giga\electronvolt} \est{\alpha_3}{0.109}^4 \est{11.9}{B}^2 
    \est{v_3}{\SI{2.7e15}{\giga\electronvolt}}^4.
\end{align}
Furthermore the window needs
$m_b >3 H(v_{\mu\tau})$, which together with the lower bound from Eq.~\eqref{eq:lower} implies
\begin{align}
    m_b > \SI{20}{\kilo\electronvolt}\est{v_{\mu\tau}}{\SI{2.2}{\peta\electronvolt}}^2.
\end{align}
In order for such rather large lepto-axion masses to be compatible with the stringent limits on lines from decaying dark matter set by X-ray telescopes such as \texttt{XMM-Newton} \cite{Foster:2021ngm}, \texttt{NuSTAR} \cite{Perez:2016tcq,Ng:2019gch,Roach:2022lgo} and \texttt{INTEGRAL}
\cite{Calore:2022pks} (which also covers soft gamma rays), we require a large value of $f_b$ in Eq.~\eqref{eq:nomass} and hence a tiny value of the initial misalignment angle. 
A keV-scale mass is inaccessible for a conventional QCD axion, since it would require a TeV-scale decay constant $f_a$ (see Refs.~\cite{Flynn:1987rs,Rubakov:1997vp,Berezhiani:2000gh,Agrawal:2017ksf} for attempts to avoid this outcome).
The required lepto-axion mass can arise from flavor instantons as e.g.
\begin{align}\label{eq:keV}
m_b \simeq \SI{100}{\kilo\electronvolt}  
\estsq{m_\nu^\text{inst.}}{\SI{e-12}{\electronvolt}}
\estsq{m_\nu^\text{T2}}{\SI{0.05}{\electronvolt}}
\est{m_\tau}{v_e}\estsq{C_e}{0.04}
\est{v_3}{\SI{2.7e15}{\giga\electronvolt}}^2 \est{\SI{2e18}{\giga\electronvolt}}{f_b},
\end{align}
which corresponds to $\alpha_3=0.109$ and in the above we took $M_{H_e}=M_{H_\nu}=30 v_3$ which explains the chosen value of $C_e$ (see Eq.~\eqref{eq:Ce}). We depict this parameter point relative to the observational constraints as a red star in Fig.~\ref{fig:landscapeDM1}. Our model thus accommodates axion dark matter produced by misalignment at masses as large as $\mathcal{O}(100)\,\mathrm{keV}$. Remarkably this coincides with the keV-MeV mass range usually considered for Majorons produced via a variety of mechanisms \cite{Berezinsky:1993fm,Frigerio:2011in,Heeck:2017xbu,Boulebnane:2017fxw,Garcia-Cely:2017oco,Akita:2026gzk,deGiorgi:2026jqn,Batell:2026avi}.

Since this parameter point corresponds to $T_\text{dom.}\simeq \SI{e9}{\giga\electronvolt}$ and the $\overline{\nu}_e$ already decouples from the plasma at $T_{\nu_e,\;\text{dec.
}}=\mathcal{O}(\SI{e14}{\giga\electronvolt})$, the dark radiation abundance of $\overline{\nu}_e$ is suppressed by a factor of $D^{4/3}=\mathcal{O}(10^{-4})$. That leaves only the $\overline{\nu}_{\mu, \tau}$ flavors that remain in equilibrium longer due to $v_{\mu\tau}\ll v_3$ so that overall 
\begin{align}
    \Delta N_\text{eff} \simeq 0.093.
\end{align}

It is rather satisfying that the very same pattern of lepton flavor symmetry breaking which gives rise to the monopoles also determines which of the right-handed neutrinos are diluted by their annihilation. This outcome is a consequence of gauging the difference of only two lepton numbers. Despite having thermalized all three right-handed neutrinos, we thus find ourselves just below the cosmological bounds in Eq.~\eqref{eq:NeffPASD} of Sec.~\ref{sec:Neff}, with an appreciable dark radiation abundance left for future experiments to discover.

There is one further aspect of this scenario which deserves our attention. Producing the monopoles requires a high reheating temperature, whereas the small initial misalignment angle required for heavy lepto-axion dark matter makes its abundance particularly sensitive to fluctuations generated during inflation. We now investigate how these two requirements can be reconciled, and what we might learn about inflation in the process.
 
\subsubsection{Dark matter isocurvature}
The freedom to choose the initial misalignment angle comes at a price. Since LPQ is broken during inflation, fluctuations of a sufficiently light lepto-axion give rise to isocurvature perturbations in the dark matter density \cite{Seckel:1985tj,Lyth:1989pb}. One can determine  the amplitude of the isocurvature power spectrum for the misalignment yield $Y_b=n_b/s \sim \theta_i^2$ to be 
\begin{align}
    \mathcal{P}_\text{DM}(k_*) = \left\langle \left(\frac{\delta Y_b}{Y_b}\right)^2 \right\rangle  = \left(\frac{1}{Y_b}  \frac{\partial Y_b}{\partial \theta }\right)^2 \braket{\delta\theta_i^2}=\frac{H_I^2}{\pi^2 f_b^2 \theta_i^2}.
\end{align}
Here we work in the harmonic approximation. A discussion of anharmonic effects can be found in Ref.~\cite{Batell:2026avi}.
Using data from the \texttt{PLANCK} satellite  \cite{Planck:2018jri} (see also Ref.~\cite{Petretti:2026ayw} for constraints from joint analyses of several other CMB datasets)  one can constrain
the uncorrelated isocurvature fraction in dark matter
\begin{align}
    \beta_\text{iso}\equiv \frac{ \mathcal{P}_a(k_*)}{ \mathcal{P}_a(k_*)+\mathcal{P}_\zeta(k_*)} < 0.038,
\end{align}
which leads to 
\begin{align}\label{eq:isocDM}
     \mathcal{P}_\text{DM}(k_*) < \frac{\beta_\text{iso}}{1-\beta_\text{iso}} \mathcal{P}_\zeta(k_*)\simeq 8.3\times10^{-11},
\end{align}
and if the lepto-axion sources all of the observed dark matter we have
\begin{align}\label{eq:DMISO}
    H_I < 4\times 10^{-5} |\theta_i| f_b.
\end{align}

For the QCD axion, specifying the decay constant fixes the mass and hence, for a given initial misalignment angle and thermal history, the relic abundance. For the lepto-axion we have considerably more freedom, since the mass also depends on the parameters of the lepton flavor gauge theory. Using Eq.~\eqref{eq:fbUpper} for the ultralight dark matter scenario we obtain
\begin{align}
    H_I < \SI{3e11}{\giga\electronvolt} \est{\SI{e-19}{\electronvolt}}{m_b}^\frac{1}{4},
\end{align}
The tensor-to-scalar ratio is 
\begin{align}
    r= 1.63\times 10^{-3} \est{H_I}{\SI{e13}{\giga\electronvolt}}^2.
\end{align}
The best current bound on the tensor-to-scalar ratio comes from  \texttt{BICEP/Keck} and  reads $r<0.036$~\cite{BICEP:2021xfz},  corresponding to the upper limit $H_I<\SI{4.7e13}{\giga\electronvolt}$. Next-generation CMB probes such as \texttt{LiteBIRD} \cite{Matsumura:2013aja,LiteBIRD:2026gdf} aim at $r\simeq 10^{-3}$, which would require $H_I\simeq \SI{8e12}{\giga\electronvolt}$. However the above ultralight dark matter regime has $r<\mathcal{O}( 10^{-6})$, so we do not expect tensor modes that could be observable in future CMB surveys for this scenario.

For the flavor monopole diluted scenario with the larger lepto-axion mass we face a tension between the upper limit on the instantaneous reheating temperature computed from $H_I\simeq \SI{9.4e5}{\giga\electronvolt}$  
\begin{align}
    T_\text{RH}^\text{inst.}  \simeq \SI{8e11}{\giga\electronvolt} \estsq{\theta_i}{1.6\times 10^{-8}} \estsq{f_b}{\SI{2e18}{\giga\electronvolt}}.
\end{align}
and the required temperature of the monopole generating phase transition at $v_3=\SI{2.7e15}{\giga\electronvolt}$. One could modify the nature of the $\text{SU}(3)_H$ breaking phase transition at $T_M$ and relax the  assumption $T_M\simeq v_3$  to allow for a window $T_M<T_\text{RH}<v_3$.  Here we choose not to modify the flavor breaking phase transitions and instead circumvent the CMB isocurvature constraint. For an overview of proposed mechanisms to remedy the axion isocurvature problem consult Ref.~\cite{Verner:2026cbn}.
In the following we explicitly consider two classes of mechanisms:

The first class relies on a field excursion of the radial mode of the LPQ breaking field $S_i>f_b$  \cite{Linde:1991km,Choi:2014uaa,Chun:2014xva,Higaki:2014ooa,Fairbairn:2014zta,Nakayama:2015pba,Harigaya:2015hha,Kearney:2016vqw,Kobayashi:2016qld,Graham:2025iwx} (see also Refs.~\cite{Folkerts:2013tua,Tadepalli:2026mdc}), so that the power spectrum amplitude is reduced to $H_I/S_i<H_I/f_b$. Since our decay constant  already lies  around $\SI{2e18}{\giga\electronvolt}$ and we expect  $S_i$ to be bounded by the Planck scale this can only lift the limit on the reheating temperature up to $\SI{2e12}{\giga\electronvolt}$, which leaves the tension with the required $v_3$ unsolved.

The second class of mechanisms modifies the mass of the lepto-axion during inflation: An effectively massless lepto-axion $(m_b\ll H_I)$ has an approximately scale-invariant spectrum. Taking $m_b\gtrsim H_I$ will lead to a blue-tilted isocurvature spectrum that is suppressed on CMB scales. For the benchmark in Eq.~\eqref{eq:keV} this requires an enhancement of $H_I/m_b = \mathcal{O}(10^{17})$. We focus on the approach with a non-minimal coupling of the lepto-axion to gravitational curvature \cite{Takahashi:2015waa,Hashimoto:2021xgu,Barenboim:2024akt,Barenboim:2024xxa,Berbig:2024ufe} (see Refs.~\cite{Dvali:1995ce,Jeong:2013xta,Koutsangelas:2022lte,Dvali:2026ceb,Freese:2026xax,Sfakianakis:2026rge} for alternatives)
\begin{align}
  \mathcal{L} \supset - \xi_b R \sigma_\ell^2 + \text{h.c.},
\end{align}
where $R$ denotes the Ricci scalar.\footnote{One can also include another term $ 2|\xi_b| R |\sigma_\ell|^2 $ to avoid a radial field excursion in general, which  is already negligible for our parameter space.} Here we do not attempt to reconcile this operator with the lepto-axion quality problem \cite{Georgi:1981pu,Dine:1986bg,Coleman:1989zu,Abbott:1989jw,Holman:1992us,Kamionkowski:1992mf,Barr:1992qq,Ghigna:1992iv,Alonso:2017avz,Alvey:2020nyh} and one could instead consider couplings of $\sigma_\ell$ to the inflaton field \cite{Higaki:2014ooa,Kearney:2016vqw}. 
The corresponding angular potential reads\footnote{Note that the authors of Ref.~\cite{Barenboim:2024xxa} argued that this operator can lead to an additional potential even when $R=0$ due to graviton loops based on the treatment of  Ref.~\cite{Hill:2020oaj}. However at present this effect has not been investigated in detail and there exist some subtleties about the frame-dependence. Even if this effect were as large as claimed in \cite{Barenboim:2024xxa}, our model would be less affected than the QCD axion, because there is no equivalent of the strong $CP$ problem for the leptonic sector, so in principle the minimum of the lepto-axion potential could also be misaligned from zero by this additional contribution.}
\begin{align}
    V_R(\theta_b) =
    -|\xi_b| R f_b^2
    \left[1-\cos\left(2(\theta_b-\theta_R)\right)\right],
\end{align}
where we have written $\xi_b=|\xi_b|e^{-2i\theta_R}$, such that $\theta_R$ denotes one of the two minima of the curvature-induced potential for $R<0$. 
During inflation   $R=-12 H_I^2$ leads to a Hubble-dependent mass of 
\begin{align}
    m_b^I \simeq \sqrt{48 |\xi_b| } H_I.
\end{align}
Lepto-axion fluctuations are suppressed for $m_b^I >3 H_I /2$ implying \cite{Berbig:2024ufe}
\begin{align}\label{eq:cond1}
    |\xi_b| >\frac{3}{64}\simeq 0.047.
\end{align}
We checked that the energy density of the fluctuations is irrelevant compared to that of the zero mode (see, e.g., Ref.~\cite{Lee:2026goz} and references therein). 
The lepto-axion rolls down to its minimum at $\theta_R$ before the end of inflation. This replaces the pre-inflationary misalignment angle $\theta_i$ as the initial position of the lepto-axion for the post-inflationary relaxation and for the benchmark in Eq.~\eqref{eq:nomass} we set 
\begin{align}
    \theta_R= 1.6\times 10^{-8}.
\end{align}

While the Ricci scalar is loop-suppressed during radiation domination \cite{Kajantie:2002wa,Caldwell:2013mox} its value becomes $R=-3 H^2$ during early matter domination due to the monopoles so that we find an effective mass of 
\begin{align}
    m_b^M(T) \simeq \sqrt{12 |\xi_b|} H_\text{EMD}(T),
\end{align}
where the Hubble rate during early matter domination was defined in Eq.~\eqref{eq:HEMD}. For the choice of 
\begin{align}\label{eq:cond2}
    |\xi_b| <\frac{1}{12}\simeq 0.083
\end{align}
the curvature-induced mass is smaller than the Hubble rate throughout the early monopole-dominated epoch.
As a reference value that lies in the window of Eqs.~\eqref{eq:cond1} and \eqref{eq:cond2} we take
\begin{align}
    |\xi_b|  =0.06.
\end{align}

At the beginning of monopole domination this time-dependent mass is typically larger than $m_b^\text{inst.}$ and the \textit{instantaneous minimum} of the potential evolves away from $\theta_R$   as \cite{Linde:1996cx,Kawasaki:2017xwt,Nakagawa:2020zjr,Jeong:2022kdr}
\begin{align}
    \theta_b^\text{min.}(T)\simeq \frac{  [m_b^{M}(T)]^2 }{[m_b^{M}(T)]^2 + [m_b^{\text{inst.}}]^2} \theta_R,
\end{align}
where the instanton-induced lepto-axion mass remains constant after flavor breaking. However since we ensured that $m_b^{M}(T) <H_\text{EMD}(T)$ via  Eq.~\eqref{eq:cond2} the lepto-axion field value is still Hubble damped and does \textit{not} adiabatically track the minimum of the potential. In other words the minimum rolls away faster than the lepto-axion field value can follow it. For sufficiently large non-minimal couplings, the lepto-axion may instead adiabatically track the time-dependent minimum, exponentially suppressing the resulting misalignment abundance \cite{Linde:1996cx}.

By the time the oscillations in the instanton-induced potential would begin during matter domination  $m_b=3 H_\text{EMD}$ the mass ratio has decreased down to 
\begin{align}
    \frac{m_b^M(T_\text{osc.}^\text{EMD})}{m_b^\text{inst.}} = \sqrt{\frac{4}{3} |\xi_b| } \simeq 0.28
\end{align}
and the lepto-axion evolves in the instanton-induced potential from $\theta_R$ to its true minimum at zero. 

With the CMB isocurvature bound alleviated, we can take $H_I$ large enough to allow for monopole production. For instantaneous reheating with $T_\text{RH}\simeq v_3$ we find
\begin{align}
    H_I \simeq \SI{1.2e13}{\giga\electronvolt} \est{v_3}{\SI{2.7e15}{\giga\electronvolt}}^2 \estsq{g_{\rho}(T_\text{RH})}{148},
\end{align}
which corresponds to $r\simeq 2.4\times 10^{-3}$ and lies below the bound on $H_I$ from \texttt{BICEP/Keck} by a factor of four. Thus our scenario can be tested via  inflationary tensor modes  that are within reach of the proposed sensitivity of \texttt{LiteBIRD} \cite{Matsumura:2013aja,LiteBIRD:2026gdf}.

\section{Spontaneous Dirac Leptogenesis from a Heavy Lepto-axion}\label{sec:baryog}

\begin{figure}[t]
 \centering
  \scalebox{0.8}{\tikzset{
    blackline/.style={thin, draw=black, postaction={decorate},
    decoration={markings, mark=at position 0.6 with {\arrow[black]{triangle 45}}}},
    greenline/.style={thin, draw=green, postaction={decorate},
    decoration={markings, mark=at position 0.6 with {\arrow[green]{triangle 45}}}},
    blueline/.style={thin, draw=blue, postaction={decorate},
    decoration={markings, mark=at position 0.6 with {\arrow[blue]{triangle 45}}}},
    graydashed/.style={dashed, draw=gray, postaction={decorate},
    decoration={markings}},
    bluedashed/.style={dashed, draw=blue, postaction={decorate},
    decoration={markings, mark=at position 0.6 with {\arrow[blue]{triangle 45}}}},
    }

\begin{tikzpicture}[font=\small,thick]
 

\node[draw,
    circle,
   minimum size = 2 cm,
    fill=white,
    rounded corners=0.2cm
] (blockAx) {$\dot{\theta}_b\neq 0$};

\node[draw,
    circle,
   minimum size = 2 cm,
    right  = 2cm of blockAx,
    fill=white,
    rounded corners=0.2cm
] (blockTau) {$\mu_l, \mu_{\protect\overline{e}}$};

\node[draw,
    circle,
   minimum size = 2 cm,
    right  = 2cm of blockTau,
    fill=green,
    rounded corners=0.2cm
] (blockNu) {$ \mu_{\protect\overline{\nu}}$};

\node[draw,
    circle,
   minimum size = 2 cm,
    below  = 2cm of blockNu,
    fill=green,
    rounded corners=0.2cm
] (blockBL) {$ \mu_{(B-L)_\text{SM}}$};

\node[draw,
    circle,
   minimum size = 2 cm,
    right  = 2cm of blockBL,
    fill=red,
    rounded corners=0.2cm
] (blockB) {$\mu_{B}$};

\draw[-latex ] (blockAx) -- (blockTau)  node[above,midway]{{$ e^{-i \theta_b}  l H_u^\dagger \protect\overline{e}$}};

\draw[-latex ] (blockTau) -- (blockNu)  node[above,midway]{$\text{SU}(3)_H$ sph.};

\draw[blue,latex-latex ] (blockNu) -- (blockBL)  node[right,midway]{$B-L$ conservation};

\draw[red,-latex,double] (blockBL) -- (blockB) node[above,midway]{$\text{SU}(2)_L$ sph.};

\coordinate[above= 1 cm of blockAx](help1);
\coordinate[right = 8 cm of help1](help2);

\draw[] (blockAx) -- (help1)  node[]{};
\draw[] (help1) -- (help2)  node[above, midway]{dimension 6: {$e^{-2 i \theta_b} (l\; \protect{\overline{\nu}})(l\;\protect\overline{e})$}};
\draw[-latex] (help2) -- (blockNu)  node[]{};

\end{tikzpicture}}  

    \caption{The two mechanisms for spontaneous Dirac leptogenesis considered in this work. The motion of the lepto-axion biases either the dimension-six interaction directly (\textit{upper path}) or the charged-lepton Yukawa interaction, with lepton flavor sphalerons communicating the asymmetry to the right-handed neutrinos (\textit{lower path}). Once both transfer processes become ineffective, the comoving right-handed neutrino asymmetry is conserved. Conservation of $B-L$ then allows us to infer the SM asymmetry, part of which is converted into baryon number by electroweak sphalerons.}
  \label{fig:transfer}
\end{figure}
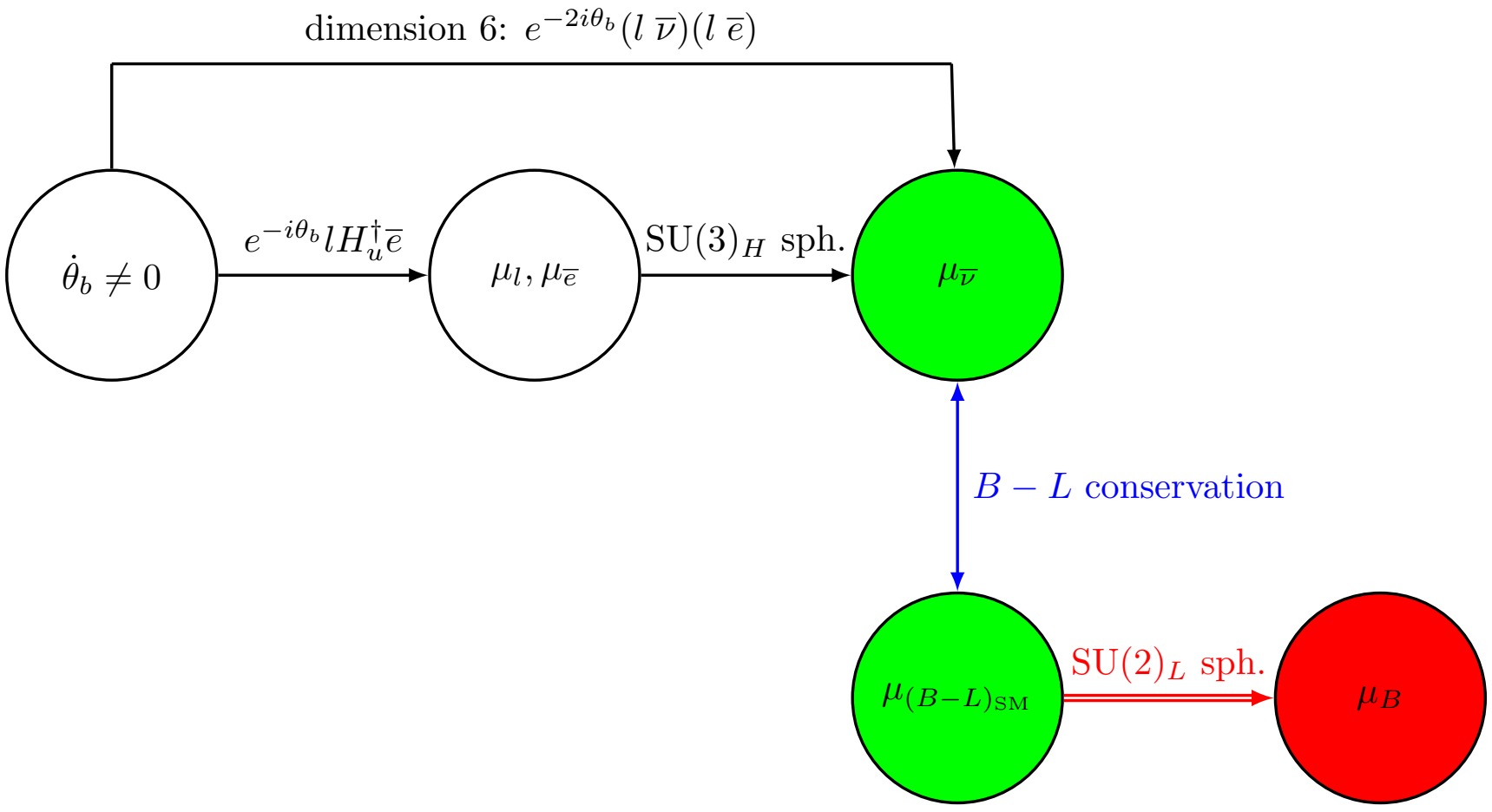

We now consider the possibility that the lepto-axion, rather than surviving to the present day as dark matter, was responsible for the baryon asymmetry of the Universe. In this case we will take the QCD axion to account for the dark matter \cite{Preskill:1982cy,Abbott:1982af,Dine:1982ah}.

The basic idea of Dirac leptogenesis \cite{Dick:1999je,Murayama:2002je} is to generate equal and opposite lepton asymmetries in the SM and the right-handed neutrinos. Provided the two asymmetries do not equilibrate before the electroweak sphalerons decouple, part of the former is converted into a baryon asymmetry despite the conservation of $B-L$. Recall that the gauge interactions responsible for thermalizing the right-handed neutrinos in Sec.~\ref{sec:nuDR} can efficiently produce $\overline{\nu}$ pairs without changing their net asymmetry.

Here we describe two realizations of spontaneous baryogenesis \cite{Cohen:1987vi,Cohen:1988kt}, in which the coherent motion of the lepto-axion biases the reactions that generate this separation of lepton number. See also Refs.~\cite{DeSimone:2016ofp,Kuckenberg:2026oax} for   systematic treatments of spontaneous baryogenesis and Ref.~\cite{Berbig:2023uzs} for an earlier application to Dirac leptogenesis.

In this section we are interested in particle-antiparticle asymmetries. For a relativistic species $i$ with chemical potential $|\mu_i|\ll T$, the corresponding yield is
\begin{align}
    Y_i \equiv \frac{\Delta n_i}{s} \simeq \frac{15 c_i}{4\pi^2 g_s(T)} \frac{\mu_i}{T},
\end{align}
where $\Delta n_i\equiv n_i-n_{\bar i}$ and $c_i$ counts the internal degrees of freedom of the particle, with an additional factor of two for bosons. Unless otherwise specified, we take $g_s=g_\rho=148$ as in Eq.~\eqref{eq:gMax}, treating all particles in our minimal model except $\sigma_{q,\ell}$ and $H_{d,e,\nu}$ as relativistic.

The conserved charge of the right  handed  neutrinos after their decoupling corresponds to a $B-L$ asymmetry of the Standard Model fields since the total $B-L$ charge is conserved. In terms of chemical potentials this can be expressed as 
\begin{align}
    \mu_{(B-L)_\text{SM}} \equiv  \sum_{i=1,2,3} 2\mu_{q_i} - \mu_{\overline{u}_i} -\mu_{\overline{d}_i} -  3(2\mu_l -\mu_{\overline{e}}) = -3 \mu_{\overline{\nu}}. 
\end{align}
The asymmetry stored in the lepton doublet is then converted into a baryon asymmetry via the electroweak sphaleron process \cite{Kuzmin:1985mm}, in analogy to what happens during conventional leptogenesis \cite{FUKUGITA198645}.
Hence our scenarios correspond to NGB-driven versions of Dirac leptogenesis \cite{Dick:1999je,Murayama:2002je}, similar to what was previously explored in Ref.~\cite{Berbig:2023uzs} and the baryon chemical potential is found to be \cite{Harvey:1990qw,Dreiner:1992vm,Khlebnikov:1996vj,Dick:1999je} 
\begin{align}\label{eq:cpsh}
    \mu_B = c_\text{sph.} \mu_{(B-L)_\text{SM}}= -3 \times \frac{28}{79} \mu_{\overline{\nu}}.
\end{align}

We present two distinct realizations of our approach that rely on different reactions to produce the right-handed neutrino asymmetry as well as different origins for the lepto-axion mass that allows for the oscillations that source all asymmetries. A schematic overview of the two possible flows of charge-generating reactions can be found in Fig.~\ref{fig:transfer}.

The first scenario, depicted as the lower chain in Fig.~\ref{fig:transfer}, biases the charged-lepton Yukawa interaction via the rolling of the lepto-axion  and communicates this to the right-handed neutrinos via the lepton flavor sphaleron transitions, which abruptly shut off at the flavor symmetry breaking transition around $T\simeq v_3$. In equilibrium the chemical potentials would satisfy
\begin{align}\label{eq:mu1}
Y_\tau:&\quad     \mu_{l} -  \mu_{H_u} + \mu_{\overline{e}} + \dot{\theta_b}=0,\\
\text{SU}(3)_H \;\text{sph.}:&\quad 2\mu_{l} +  \mu_{\overline{\nu}}+ \mu_{\overline{e}} =0.\nonumber
\end{align}

How heavy must the lepto-axion be to generate the observed baryon asymmetry? Under idealized conditions we expect a baryon yield of order $Y_B\sim 0.01\,\dot{\theta}_b/T$. For an order-one initial misalignment angle the lepto-axion acquires a velocity $\dot{\theta}_b\sim m_b$ around the onset of oscillations at $T_\text{osc.}\sim\sqrt{m_b M_\text{Pl.}}$. We thus estimate
\begin{align}
    Y_B \sim 0.01 \sqrt{\frac{m_b}{M_\text{Pl.}}},
\end{align}
so that even under these favorable circumstances we require $m_b\gtrsim\SI{1}{\tera\electronvolt}$ to account for the observed asymmetry. As we will see, the masses required in our two realizations are considerably larger still.

For the first scenario in Sec.~\ref{sec:SPh} we therefore introduce an additional source of lepto-axion mass from a higher-dimensional LPQ breaking operator. Why not simply increase the mass generated by flavor instantons?
Since the instanton-induced lepto-axion mass is directly related to the perturbative and non-perturbative contributions to the neutrino mass through Eq.~\eqref{eq:mb-est}, enhancing it requires either
\begin{itemize}
    \item raising $m_\nu^\text{inst.}$ above the observed neutrino mass scale and allowing for a fine-tuned cancellation with a larger $m_\nu^\text{T2}$, or
    \item giving up on the dominance of the $\kappa_{\nu e}$ term for the Type II Seesaw neutrino mass (see Eq.~\eqref{eq:kappacond}) and instead allowing for a fine-tuning of the different contributions to $v_\nu$ in Eq.~\eqref{eq:smallall}, which allows for a selective enhancement of the $\kappa_{\nu e}$ loop contribution to $m_b$ in Eq.~\eqref{eq:mbLoop}.
\end{itemize}
Both choices can lead to an enhanced value of the Wilson coefficient  $G_6$ for the dimension-six operator in Eq.~\eqref{eq:phases1} that enables a second direct channel for right-handed neutrino production, which itself is also biased by the lepto-axion 
\begin{align}\label{eq:mu2}
G_6:&\quad 2\mu_{l} +  \mu_{\overline{\nu}}+ \mu_{\overline{e}} + 2\dot{\theta}_b=0.
\end{align}
Comparing Eqs.~\eqref{eq:mu1} and \eqref{eq:mu2} we see that the lepton flavor sphalerons and the dimension-six interaction change precisely the same combination of particle numbers. However, only the latter is directly biased by the lepto-axion in our choice of field basis. Consequently the two equilibrium conditions cannot be simultaneously satisfied for $\dot{\theta}_b\neq 0$.\footnote{A similar competition arises between QCD sphalerons and the up- and down-type Yukawa interactions in axiogenesis \cite{Co:2019wyp}. See also Ref.~\cite{Domcke:2020kcp} for a general discussion of the resulting dissipation of axion motion.} Indeed, as we will see below, the two mechanisms tend to generate asymmetries of opposite signs for a given direction of lepto-axion motion. We will illustrate the two limiting regimes in which one or the other dominates. Consequently the second scenario (Sec.~\ref{sec:DWO}), depicted as the upper path in Fig.~\ref{fig:transfer}, is a one-step process that relies entirely on scattering through the $G_6$ operator and is driven by an instanton-induced  lepto-axion mass. The latter possibility comes at the cost of considerable fine-tuning in the neutrino mass. It is nevertheless intriguing that both the instanton potential setting the lepto-axion in motion and the interaction communicating this motion to the plasma arise from the very same ingredients responsible for generating Dirac neutrino masses.

Here we do not consider the possibility of leptogenesis or washout  catalyzed by the lepton flavor monopoles \cite{Rubakov:1982fp,Callan:1982ac} (see, e.g., Refs.~\cite{Brennan:2024sth,Alonso:2026vct} and references therein). Even if the processes involving monopoles turned out to be important we can avoid their formation altogether by considering a single-step phase transition with $v_{\mu\tau} = v_3$.

In the next section we will first discuss the history and eventual fate of the lepto-axion and then delve into each of the two aforementioned scenarios. A summary of all Boltzmann equations and the equations of motion for the pseudoscalars can be found in App.~\ref{sec:Boltz}.

\subsection{Lepto-axion evolution and decay}

\begin{table}[]
    \centering
    \begin{tabular}{|c||c|c|}
    \hline 
    quantity & SU(3)$_H$ dom.  & $G_6$  dom. \\
    \hline 
    \hline 
        $m_b$ & 153 PeV & 717 PeV\\
        $f_b$ & \SI{1.8e14}{\giga\electronvolt}& \SI{9.5e14}{\giga\electronvolt}\\
        $\theta_{60}$ & 0.19 & $-0.5$ \\
        $\theta_\text{RH}$ & 0.11 & $-0.04$\\
        \hline
        $f_a$ & $\SI{2.4e17}{\giga\electronvolt}$ & $\SI{2.4e17}{\giga\electronvolt}$ \\
        $\theta_{a,i}$ & $3.2\times 10^{-4}$ &  $3.2\times 10^{-4}$\\
        \hline
        $T_\text{RH}$ & \SI{2.3e13}{\giga\electronvolt} & \SI{3.5e13}{\giga\electronvolt} \\
        $H_I = H(T_\text{RH})$ &\SI{8.7e8}{\giga\electronvolt} & \SI{2e9}{\giga\electronvolt}\\
        \hline
        \hline 
        $\alpha_3$ & 0.14 & 0.56\\
        $v_3$ & \SI{3.5e12}{\giga\electronvolt} & \SI{3.2e13}{\giga\electronvolt} \\
        $\kappa_{\nu e}$ &$-2.1\times 10^{-10}$ & $-0.65$\\
        $\kappa_{u e}$& $-10^{-4}$ & $-2.2\times 10^{-5}$\\
        $\kappa_{u \nu}$ & 0 & $9.2\times10^{-6}$\\
        $Y_\nu$ &0.38 & 2.8 \\
        $Y_e$ & 0.45 & 2.8\\
        $v_e$& \SI{5.6}{\giga\electronvolt}& \SI{0.9}{\giga\electronvolt}\\
        $M_{H_{e,\nu}}$ &\SI{3.2e14}{\giga\electronvolt} & \SI{8.2e14}{\giga\electronvolt}\\
        \hline
        $m_{\nu e}$ &\SI{0.05}{\electronvolt} &$\SI{0.76}{\giga\electronvolt}$\\
        $m_{\nu u}$ &- &\SI{-0.76}{\giga\electronvolt} \\
        $m_\nu^\text{T2}$ & \SI{0.05}{\electronvolt}&$-\SI{8.6}{\kilo\electronvolt}$ \\
        $m_\nu^\text{inst.}$ & \SI{e-7}{\electronvolt}& \SI{8.6}{\kilo\electronvolt} \\
        \hline 
        \hline 
        $D$ &0.44 & 0.31\\
        $\Delta N_\text{eff}^\text{dil.}$ & 0.05 &0.03\\ 
        \hline 
    \end{tabular}
    \caption{Result of the numerical parameter scan for two benchmark points for the scenarios with dominant asymmetry production from the $\text{SU}(3)_H$ sphaleron together with the $\tau$ Yukawa from Sec.~\ref{sec:SPh} \textit{(left)} and dominant asymmetry production from the $G_6$ operator in Sec.~\ref{sec:DWO} \textit{(right)}.}
    \label{tab:BMs}
\end{table}

We take the LPQ symmetry to be broken before inflation ends to avoid complications from the lepto-axion domain wall problem.
In the following we will consider a lepto-axion that is light but not strictly massless during inflation with the approximately constant Hubble rate $H_I$.  We consider $0.1<m_b/H_I<1$ and consequently we have to track the slow-roll evolution of the lepto-axion during inflation in order to determine its initial conditions at the onset of radiation domination after instantaneous reheating with the temperature 
\begin{align}\label{eq:TRH}
    T_\text{RH}^\text{inst.} = \est{45}{4\pi^3 g_\rho}^\frac{1}{4} \sqrt{H_I M_\text{Pl.}}.
\end{align}
We denote the value of the lepto-axion at the time when the CMB modes leave the horizon approximately 60 e-folds before the end of inflation as $\theta_{60}$. Its value $\theta_\text{RH}$ at reheating and the corresponding field space velocity read in the slow-roll approximation 
\begin{align}\label{eq:roll1}
    \tan\left(\frac{N \theta_\text{RH}}{2}\right) &\simeq
    \tan\left(\frac{N \theta_{60}}{2}\right) e^{-\frac{60 m_b^2}{3H_I^2}},\\
    \dot{\theta}_\text{RH} &\simeq -\frac{m_b^2}{3 N H_I} \sin{(N \theta_\text{RH})} \label{eq:roll2}.
\end{align}
It is evident that the inflationary evolution can only be neglected for $m_b\ll H_I/\sqrt{20}\simeq H_I/4.5$.
Here we denote the periodicity of the potential as $N$ and its value reads 6 for the potential from the higher dimensional operator that we will use in Sec.~\ref{sec:SPh} and 2 for the $\text{SU}(3)_H$ instanton-induced potential we will use in Sec.~\ref{sec:DWO}.

The lepto-axion continues to roll during radiation domination and eventually begins to oscillate about its potential minimum. We estimate the onset of oscillations by $m_b=3H(T_\text{osc.}^\text{RD})$, which for a temperature-independent mass gives
\begin{align}\label{eq:ToscRD}
    T_\text{osc.}^\text{RD} \simeq 0.45  \frac{\sqrt{m_b M_\text{Pl.}}}{g_\rho(T_\text{osc.}^\text{RD})^{1/4}}.
\end{align}
Accounting for both the velocity inherited from inflation and the subsequent rolling during radiation domination, we estimate the angle and angular velocity at the onset of oscillations in the harmonic approximation as
\begin{align}
    \theta_i &\simeq \theta_\text{RH} \left(\frac{11}{20} - \frac{1}{12} \est{m_b}{H_I}^2 + \frac{2}{15\sqrt{3}}\est{m_b}{H_I}^\frac{5}{2}\right),\\
    \dot{\theta}_i &\simeq -\frac{3}{5} m_b \theta_\text{RH} \left(1+\frac{2}{3} \est{m_b}{3 H_I}^\frac{5}{2}\right).
\end{align}
Once the lepto-axion begins to oscillate its abundance 
\begin{align}\label{eq:Ybcond}
    Y_b^\text{cond.} = \frac{m_b  f_b^2}{ 2s(T_\text{osc.})} \left(\theta_i^2 + \frac{\dot{\theta}_i^2}{m_b^2}\right).
\end{align}
will be conserved. The above analytical expressions are only used for the sake of physical intuition. In practice we will evolve the lepto-axion numerically throughout all epochs. We verified that the treatment in terms of a homogeneous condensate is valid for our numerical examples and that no appreciable fluctuations are produced.

The lepto-axion begins to dominate over the radiation bath at
\begin{align}
    T_\text{dom.}^b = \frac{4 g_s(T_\text{dom.}^b)}{3 g_\rho(T_\text{dom.}^b)} m_b Y_b,
\end{align}
where its yield has both a thermal component from Eq.~\eqref{eq:Ybtherm} and a non-thermal component from the condensate given by Eq.~\eqref{eq:Ybcond}
\begin{align}
    Y_b = Y_b^\text{therm.} + Y_b^\text{cond.}.
\end{align}
For the masses of interest here the lepto-axion decays well before electroweak symmetry breaking. Its dominant decay proceeds through the same charged-lepton Yukawa interaction in Eq.~\eqref{eq:phases1} that participates in spontaneous leptogenesis. Summing over the weak isospin components and charge conjugate final states, and neglecting the masses of the decay products, we obtain
\begin{align}
    \Gamma\left(b\rightarrow l_3 H_u^\dagger \overline{\tau}\right) \simeq \frac{m_b^3}{384\pi^3 f_b^2} \est
    {\sqrt{2}m_\tau}{v_u}^2,
\end{align}
where we assumed that the lepto-axion is much heavier than all its decay products.
An expression for the  decay temperature $T_\text{dec.}^b$ is found from $\Gamma\left(b\rightarrow l_3 H_u^\dagger \overline{\tau}\right)= H(T_\text{dec.}^b)$ 
\begin{align}
    T_\text{dec.}^b\simeq   \mathcal{O}(10^{-2}) \frac{\sqrt{m_b^3 M_\text{Pl.}} m_\tau}{g_\rho(T_\text{dec.}^b)^\frac{1}{4} v_u f_b}.
\end{align}
If $T_\text{dec.}^b <  T_\text{dom.}^b$ there will be an epoch of early matter domination and the parametric estimate for the corresponding entropy dilution factor is \cite{Scherrer:1984fd}
\begin{align}
    D \equiv \left(1+ \frac{T_\text{dom.}^b}{T_\text{dec.}^b}\right)^{-1},
\end{align}
which interpolates between the case without dilution $(D=1)$ and with dilution $(D=T_\text{dec.}^b/ T_\text{dom.}^b)$.
The final baryon asymmetry will be reduced compared to its pre-decay value $Y_B^i$ as follows 
\begin{align}
    Y_B= D\times  Y_B^i,
\end{align}
and for our numerical benchmarks $T_\text{dec.}^b$ will be significantly smaller than the decoupling temperature of the right-handed neutrinos, so that $D^\frac{4}{3}$ also suppresses their contribution to $\Delta N_\text{eff}$.

For our analytical estimates we approximate the number of relativistic degrees of freedom as constant. In our numerical treatment we account for the disappearance of the heavy horizontal gauge bosons and scalars from the thermal bath by approximating $g_{s,\rho}=148$ above and $112$ below the horizontal phase transition (see Eq.~\eqref{eq:gMax}). We model the transition as instantaneous and approximately entropy conserving, corresponding to a temperature increase by a factor $(148/112)^{1/3}$. We normalize the final yields to the entropy density of the visible sector with $g_s^\text{SM}=106.75$.

\subsection{Sphaleron domination with lepto-axion mass from hard breaking}\label{sec:SPh}

First we consider the scenario driven by the interplay of the lepton flavor sphalerons and the charged-lepton Yukawa interaction depicted by the lower path in Fig.~\ref{fig:transfer} (see also Ref.~\cite{Berbig:2025hlc} for another two-step example). This could happen in various ways but here we exhibit one concrete realization.
Baryogenesis from additional BSM sphalerons was previously discussed in Refs.~\cite{Maleknejad:2020yys,Harigaya:2021txz,Harigaya:2022wzt,Babu:2025vjm}.
Since sphalerons are only active above the flavor breaking scale we consider generation-independent chemical potentials for all lepton species. 

The lepto-axion source term comes from the charged-lepton Yukawa and if the corresponding rate $\Gamma_\tau$ is fast we find 
\begin{align}\label{eq:lepto-source}
    \mu_{l} -  \mu_{H_u} + \mu_{\overline{e}} + \dot{\theta_b}=0.
\end{align}
Since the neutrino Yukawa interaction with $H_u$ is suppressed by $m_\nu/v_u\simeq m_\nu /v_\text{EW}$ we can neglect it and consequently only $\text{SU}(3)_H$ sphalerons source a chemical potential for $\overline{\nu}$ as long as the rate $\Gamma_3$ exceeds the Hubble rate 
\begin{align}\label{eq:sph-transfer}
        2\mu_l + \mu_{\overline{\nu}} + \mu_{\overline{e}} =0.
\end{align}
Next we discuss the relevant interaction rates and their equilibration temperatures:
\begin{itemize}
    \item The charged-lepton Yukawa interaction at $T>v_3$ is generation independent because the flavor symmetry is still unbroken. Its rate can be estimated as 
\begin{align}
    \Gamma_\tau = \kappa_\tau  \est{\sqrt{2}m_\tau}{v_u}^2 T,
\end{align}
where the factor $\kappa_\tau=1.7\times 10^{-3}$ that accounts for the SM gauge boson participating in the interaction was determined in Ref.~\cite{Garbrecht:2014kda}. Additional scattering processes involving the lepton flavor gauge bosons can modify this coefficient in the unbroken phase, an effect we neglect here. Following the prescription of Ref.~\cite{Domcke:2020kcp} we have to multiply $\Gamma_\tau$ by the factor $c_\tau = 6\times 9/4$ taking into account the internal degrees of freedom of the participating fields and the fact that $H_u$ couples to three generations when comparing to the Hubble rate. We find that the charged leptons are in chemical equilibrium at temperatures below
\begin{align}\label{eq:tauEQ}
T_\tau^\text{in}\simeq \SI{1.3e12}{\giga\electronvolt} \est{v_\text{EW}}{v_u}^2 \estsq{148}{g_\rho(T_\tau^\text{in})}.
\end{align}
\item 
The sphaleron rate for $\text{SU(3)}_H$ can be determined from Refs.~\cite{Arnold:1999ux,Arnold:1999uy,Moore:2000ara,Moore:2000mx,Moore:2010jd,Bodeker:1999gx} to be 
\begin{align}
    \Gamma_3(T\geq v_3) = \frac{\kappa(\alpha_3)}{2} \alpha_3^5 T,
\end{align}
where $\kappa(\alpha_3)\simeq 167$ for $\alpha_3=0.14$. The equilibration temperature is found by multiplying this rate with $c_3 = 6\times 4/3$ \cite{Domcke:2020kcp}  to take the internal degrees of freedom into account and we find 
\begin{align}\label{eq:T3in}
    T_3^\text{in} \simeq \SI{6.5e16}{\giga\electronvolt} \est{\alpha_3}{0.14}^5 \estsq{148}{g_\rho(T_3^\text{in})}.
\end{align}
This energy scale is far larger than typical reheating temperatures implying that the flavor sphalerons are immediately deep in equilibrium after reheating.
Note that for a self-consistent treatment we should evolve $\alpha_3$ as a function of temperature. Here we assume $\alpha_3(v_3)=0.14$ so at $T>v_3$ we expect smaller values of $\alpha_3$ and therefore a somewhat smaller $T_3^\text{in}$ than indicated above.  When it comes to the decoupling of the sphaleron rate at the lepton-flavor breaking phase transition we work in the instantaneous decoupling approximation 
\begin{align}
    \Gamma_3(T) = \begin{cases}
        \frac{\kappa(\alpha_3)}{2} \alpha_3^5 T\quad &\text{for}\quad T\geq  v_3,\\
        0 \quad &\text{for}\quad T< v_3.
    \end{cases}
\end{align}
A more precise treatment for the exponential sphaleron decoupling \cite{DOnofrio:2014rug} requires determining the nature of the flavor breaking phase transition (crossover, first or second order). In contrast to our analysis of Sec.~\ref{sec:lfMonopoles} here we remain agnostic about the nature of the flavor breaking phase transition. QCD and weak sphalerons equilibrate below $\mathcal{O}(\SI{e13}{\giga\electronvolt})$ and $\mathcal{O}(\SI{e12}{\giga\electronvolt})$ respectively \cite{Garbrecht:2014kda,Domcke:2020kcp}.
\end{itemize}

We solve the full network of reaction equations from App.~\ref{sec:Boltz} numerically to obtain the benchmark point on the left of Tab.~\ref{tab:BMs}. Here we provide some analytical intuition to illustrate the physical picture.

As a concrete example we work in the temperature regime $T= \mathcal{O}(\SI{e13}{\giga\electronvolt})$, where only the top Yukawa interaction, the QCD sphaleron and the flavor sphalerons will be fast. Hence the slow tau Yukawa interaction will be the bottleneck process and we will work in a scenario similar to freeze-in, which leads to a scaling $\sim \Gamma_\tau$. A priori we could also work at lower temperatures with an equilibrated tau, but since we will typically find $m_b>\Gamma_\tau$ this process would be suppressed  by $\Gamma_\tau/m_b$ instead \cite{Chun:2023eqc}.

To determine the rate equation for $\mu_{\overline{\nu}}$ we use the condition on the chemical potentials from the fast $\text{SU}(3)_H$ sphalerons in Eq.~\eqref{eq:sph-transfer} together with the lepton number conservation $2\mu_l - \mu_{\overline{\nu}}-\mu_{\overline{e}}=0$ since baryon and lepton number are separately conserved  at temperatures above the $\text{SU}(2)_L$ sphaleron equilibration. This implies that
\begin{align}
    \mu_{\overline{\nu}}+\mu_{\overline{e}} =0.
\end{align}
From the difference of the rate equations for the neutral and charged leptons in App.~\ref{sec:Boltz} we find that 
\begin{align}
    \frac{\text{d}}{\text{d}t} \left(\frac{\mu_{\overline{\nu}}-\mu_{\overline{e}}}{T}\right) = 6 \Gamma_\tau \est{\mu_l-\mu_{H_u}+\mu_{\overline{e}}+\dot{\theta}_b}{T}.
\end{align}
Applying the previous condition  allows us to write
\begin{align}
        \frac{\text{d}}{\text{d}t} \frac{\mu_{\overline{\nu}}}{T} = 3\Gamma_\tau \est{\mu_l-\mu_{H_u}+\mu_{\overline{e}} + \dot{\theta}_b}{T} \simeq 3\kappa_\tau  \est{\sqrt{2}m_\tau}{v_u}^2 \dot{\theta_b},
\end{align}
where we used the assumption that $\Gamma_\tau$ is slow in the second equality. From Eq.~\eqref{eq:tauEQ} we deduce that this will approximately require
\begin{align}\label{eq:anchor}
     v_3>\SI{e12}{\giga\electronvolt}.
\end{align}
We can see that the only time dependence arises from $\dot{\theta}_b$ so integrating the rate equation from reheating to flavor  sphaleron freeze-out at $v_3$ is straightforward
\begin{align}
    \frac{\mu_{\overline{\nu}}}{v_3} \simeq 3\kappa_\tau  \est{\sqrt{2}m_\tau}{v_u}^2 \int_{t(T_\text{RH})}^{t(v_3)} \text{d} t \; \dot{\theta}_b = 3\kappa_\tau  \est{\sqrt{2}m_\tau}{v_u}^2 \Delta \theta_b.
\end{align}
in terms of
\begin{align}
     \Delta \theta_b \equiv \theta_b(v_3)- \theta_\text{RH}.
\end{align}
This mechanism is reminiscent of electroweak baryogenesis in the thick-wall regime \cite{Cohen:1991iu,Joyce:1994zt}, with the charged-lepton Yukawa interaction and lepton flavor sphalerons playing the roles of the top Yukawa interaction and electroweak sphalerons, respectively. Interestingly, the hierarchy of rates is reversed. Whereas in electroweak baryogenesis the top Yukawa interaction is fast and the electroweak sphalerons slow on the timescale of the wall passage, here the flavor sphalerons are fast and the charged-lepton Yukawa interaction is slow on the timescale of the lepto-axion motion.

Our numerical example will be in the oscillatory regime $m_b>H(v_3)$ and in this regime  we can estimate the field excursion as 
\begin{align}
    \Delta \theta_b \simeq  -\theta_\text{RH} \left(1-1.45 \est{H(v_3)}{m_b}^\frac{3}{4} \cos{\left(\frac{m_b}{2 H(v_3)}-\frac{3\pi}{8}\right)} \right).
\end{align}
The final expression for the baryon yield is 
\begin{align}
    Y_B \simeq -D \times \frac{28}{79} \times \frac{45}{4\pi^2 g_s(v_3)} \times 3\kappa_\tau  \est{\sqrt{2}m_\tau}{v_u}^2 \Delta \theta_b
\end{align}
and our parametric estimates read
\begin{align}\label{eq:sign}
    Y_B &\simeq 8.76\times 10^{-11} \est{D}{0.44} \est{\Delta \theta_b}{-0.137},\\
    D&\simeq \left[1+1.29\estsq{\SI{153}{\peta\electronvolt}}{m_b} \est{f_b}{\SI{1.8e14}{\giga\electronvolt}}\est{Y_b^\text{therm.}+Y_b^\text{cond.}}{(4+1.2)\times 10^{-6}}\right]^{-1}.
\end{align}
The above expression for $D$ evaluates to $0.44$. This small amount of entropy dilution produced at $T_\text{dec.}^b\simeq \SI{818}{\giga\electronvolt}$ can bring the right-handed neutrino dark radiation abundance from Sec.~\ref{sec:nuDR} down to $\Delta N_\text{eff}\simeq 0.05$, which agrees with all current constraints and will be probed by future CMB experiments.

\begin{figure}[t!]
    \centering
    \includegraphics[width=\linewidth]{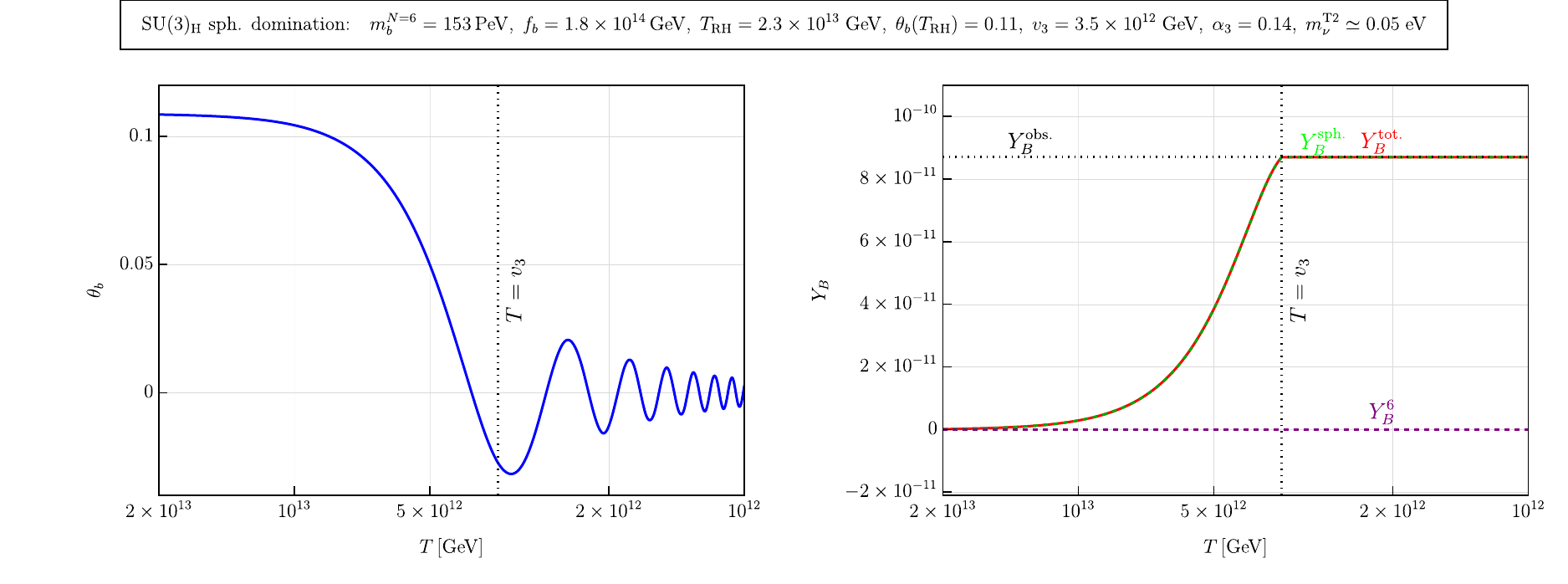}
    \caption{Numerical result for the evolution of the lepto-axion field \textit{(left)} and the evolution of the baryon asymmetry produced predominantly from the chain involving the $\tau$ Yukawa and $\text{SU}(3)_H$ sphaleron  \textit{(right)}.}
    \label{fig:sph}
\end{figure}

The required field excursion $\Delta \theta_b =-0.137$ for our numerical benchmark point with $\theta_\text{RH}\simeq 0.1$ and $v_3=\SI{3.5e12}{\giga\electronvolt}$ can be accounted for with $m_b\simeq \SI{153}{\peta\electronvolt}$.
Since the instanton-induced lepto-axion mass from Eq.~\eqref{eq:mb-est} is far too small without tuning in the neutrino sector we have to invoke a separate mass from explicit LPQ breaking via  operators like 
\begin{align}
    c_N \frac{\sigma_\ell^N}{M_\text{Pl.}^{N-4}} + \text{h.c.},
\end{align}
that could arise e.g. from classical or quantum gravity \cite{Georgi:1981pu,Dine:1986bg,Coleman:1989zu,Abbott:1989jw,Holman:1992us,Kamionkowski:1992mf,Barr:1992qq,Ghigna:1992iv,Alonso:2017avz,Alvey:2020nyh}. For concreteness we take $N=6$, the largest operator dimension for which we can obtain the required lepto-axion mass with $|c_N|<1$ at our chosen value of $f_b$. This assumes a substantial difference in the quality of the two Peccei--Quinn symmetries, since analogous operators involving $\sigma_q$ must be suppressed to much higher dimension to preserve the solution to the strong $CP$ problem. We leave the origin of this hierarchy to the UV completion. Our benchmark mass is reproduced for
\begin{align}
    m_b \simeq \SI{153}{\peta\electronvolt} \estsq{|c_6|}{3.7\times 10^{-4}} \est{f_b}{\SI{1.8e14}{\giga\electronvolt}}^2.
\end{align}
One advantage of this hard mass is that it is not subject to the finite temperature correction in Eq.~\eqref{eq:finiteT}, which suppresses the instanton-induced lepto-axion mass for $T>v_3$ and thus impedes the rolling between reheating and flavor breaking. 

We showcase the numerical evolution of the lepto-axion field value and the produced baryon asymmetry in Fig.~\ref{fig:sph}. The asymmetry is produced during the first swing of the lepto-axion and the sphalerons decouple shortly after the lepto-axion passes through the minimum of its potential for the first time. Therefore the produced asymmetry grows until it asymptotes to a constant at $T=v_3$. For this example we ensured that the dimension-six operator was never in equilibrium (see Eq.~\eqref{eq:DWO-source}). The numerical values of all relevant quantities for our benchmark point can be found in the left column of Tab.~\ref{tab:BMs}. 

One can understand the preference for large values of $m_b$ from the needed entropy dilution, and also from the fact that significant rolling requires $m_b>H(v_3)$ with the flavor breaking scale $v_3$ anchored by the slow $\tau$ Yukawa assumption in Eq.~\eqref{eq:anchor}. Here we do not attempt a full exploration of the available parameter space and postpone a determination of the smallest possible $m_b$ together with a treatment of the case in which the charged-lepton Yukawa interaction is in equilibrium.

\subsection{Dimension-six operator domination with instanton-induced lepto-axion mass}\label{sec:DWO}

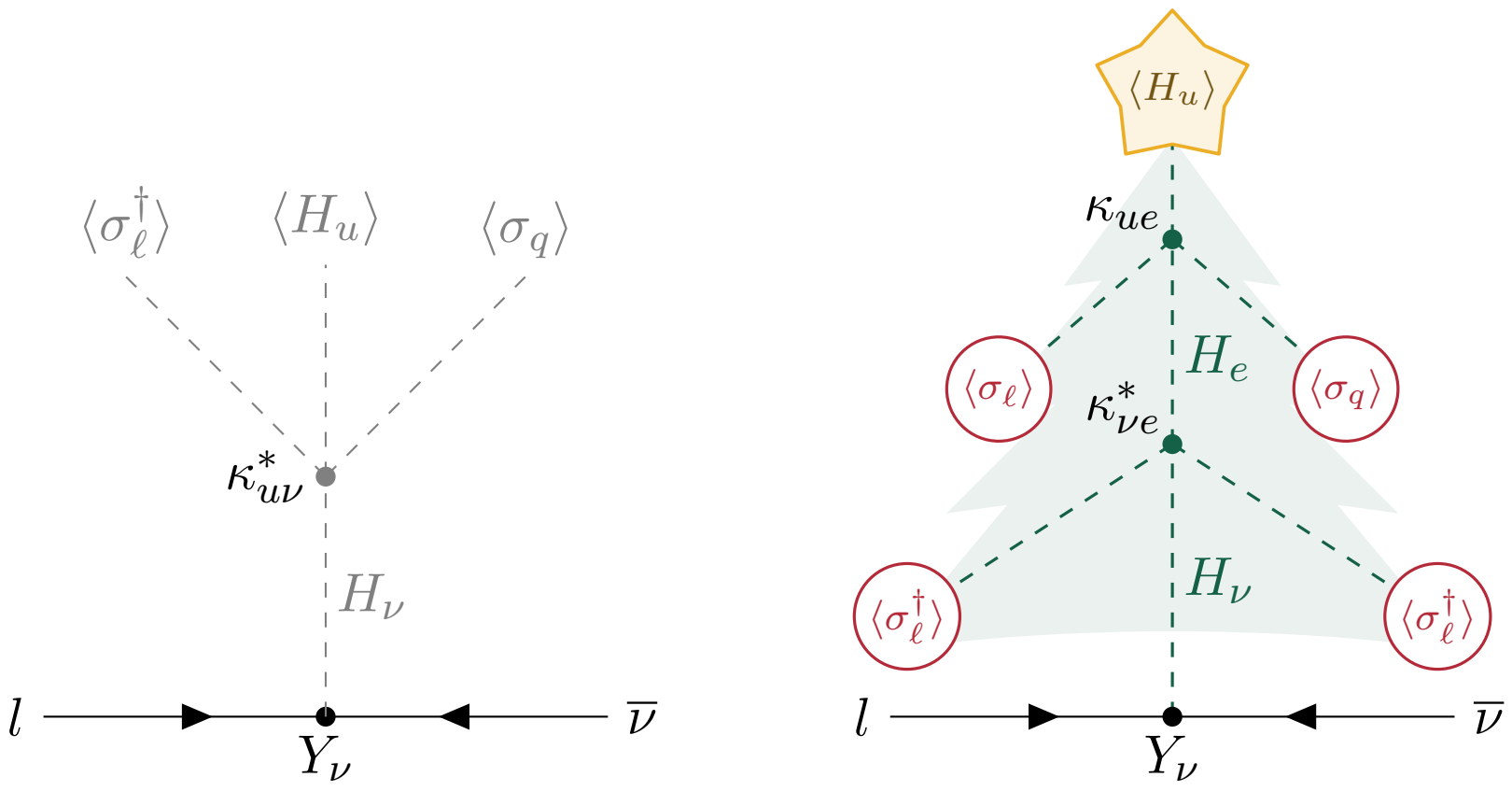
\begin{figure}[t!]
 \centering
  \definecolor{fir}{HTML}{156147}
\definecolor{berry}{HTML}{B42A39}
\definecolor{gold}{HTML}{EDAE27}
\tikzset{
  blackline/.style={thin, draw=black, postaction={decorate},
    decoration={markings, mark=at position 0.6 with {\arrow[black]{triangle 45}}}},
     grayline/.style={thin, draw=gray, postaction={decorate},
    decoration={markings, mark=at position 0.6 with {\arrow[gray]{triangle 45}}}},
    blueline/.style={thin, draw=blue, postaction={decorate},
    decoration={markings, mark=at position 0.6 with {\arrow[blue]{triangle 45}}}},
    redline/.style={thin, draw=red, postaction={decorate},
    decoration={markings, mark=at position 0.6 with {\arrow[red]{triangle 45}}}},
    greenline/.style={thin, draw=green, postaction={decorate},
    decoration={markings, mark=at position 0.6 with {\arrow[green]{triangle 45}}}},    
    graydashed/.style={dashed, draw=gray, postaction={decorate},
    decoration={markings}},
     greendashed/.style={dashed, draw=green, postaction={decorate},
    decoration={markings}},
    browndashed/.style={dashed, draw=brown, postaction={decorate},
    decoration={markings}},
   yellowdashed/.style={dashed, draw=gold, postaction={decorate},
    decoration={markings}},
    photon/.style={decorate, draw=red,
    decoration={coil,amplitude=12pt, aspect=0}},
  gluon/.style={dashed, decorate, draw=black,
    decoration={coil, segment length=5pt, amplitude=8pt}}
  line/.style={thick, draw=black, postaction={decorate},
    decoration={markings}}
}

\begin{tikzpicture}[
    node distance=1cm and 1cm,
    propagator label/.style={right=2pt,inner sep=0pt,text=gray}
]


\coordinate[label=left:$l$] (start) at (0,0);
\coordinate[right=4cm of start,label=right:$\overline{\nu}$] (end);
\coordinate[right=2cm of start,label=below:$Y_\nu$] (vertex);
\coordinate[above=1.7cm of vertex,
    label=left:$\kappa_{u\nu}^*$] (vertex2);
\coordinate[above=1.5cm of vertex2,
    label=above:$\color{gray}\braket{H_u}$] (vertex3);
\coordinate[above left=2cm of vertex2,
    label=above:$\color{gray}\braket{\sigma_\ell^\dagger}$] (vev2);
\coordinate[above right=2cm of vertex2,
    label=above:$\color{gray}\braket{\sigma_q}$] (vev3);

\fill (vertex) circle (2pt);
\fill[gray] (vertex2) circle (2pt);

\draw[blackline] (start) -- (vertex);
\draw[blackline] (end) -- (vertex);
\draw[graydashed] (vertex2) -- (vev2);
\draw[graydashed] (vertex2) -- (vev3);
\draw[graydashed] (vertex) --
    node[midway,propagator label] {$H_\nu$} (vertex2);
\draw[graydashed] (vertex2) -- (vertex3);


\definecolor{fir}{HTML}{156147}
\definecolor{berry}{HTML}{B42A39}
\definecolor{gold}{HTML}{EDAE27}

\begin{scope}[shift={(8,0)},
    scalar/.style={draw=fir,dashed,line width=.6pt}]

    \coordinate[label=left:$l$] (startb) at (-2,0);
    \coordinate[label=right:$\overline{\nu}$] (endb) at (2,0);
    \coordinate[label=below:$Y_\nu$] (vertexb) at (0,0);
    \coordinate (vertex2b) at (0,1.93);
    \coordinate (vertex3b) at (0,3.38);
    \coordinate (vertex4b) at (0,4.44);
    \coordinate (vev2b) at (-1.88,.71);
    \coordinate (vev3b) at ( 1.88,.71);
    \coordinate (vev4b) at (-1.23,2.32);
    \coordinate (vev5b) at ( 1.23,2.32);

    \fill[fir!9]
        (0,4.10) -- (-.77,3.05) -- (-.50,3.09)
        -- (-1.29,2.15) -- (-.83,2.21) -- (-1.60,1.44)
        -- (-1.17,1.50) -- (-2.03,.47)
        .. controls (-.75,.65) and (.75,.65) .. (2.03,.47)
        -- (1.17,1.50) -- (1.60,1.44) -- (.83,2.21)
        -- (1.29,2.15) -- (.50,3.09) -- (.77,3.05)
        -- cycle;

    \draw[blackline] (startb) -- (vertexb);
    \draw[blackline] (endb) -- (vertexb);
    \draw[scalar] (vertexb) --
        node[midway,propagator label,text=fir] {$H_\nu$} (vertex2b);
    \draw[scalar] (vertex2b) --
        node[pos=.42,propagator label,text=fir] {$H_e$} (vertex3b);
    \draw[scalar] (vertex3b) -- (vertex4b);

    \foreach \a/\b in {
        vertex2b/vev2b,vertex2b/vev3b,
        vertex3b/vev4b,vertex3b/vev5b}
        \draw[scalar] (\a) -- (\b);

    \fill (vertexb) circle (2pt);
    \foreach \p in {vertex2b,vertex3b}
        \fill[fir] (\p) circle (2pt);

    \node[above left,inner sep=2pt]
        at (vertex2b) {$\kappa_{\nu e}^*$};
    \node[above left,inner sep=2pt]
        at (vertex3b) {$\kappa_{u e}$};

    \tikzset{bauble/.style={
        circle,draw=berry,fill=white,line width=.6pt,
        text=berry,inner sep=.8pt,minimum size=21pt,
        font=\scriptsize
    }}

    \node[bauble] at (vev2b) {$\langle\sigma_\ell^\dagger\rangle$};
    \node[bauble] at (vev3b) {$\langle\sigma_\ell^\dagger\rangle$};
    \node[bauble] at (vev4b) {$\langle\sigma_\ell\rangle$};
    \node[bauble] at (vev5b) {$\langle\sigma_q\rangle$};

    \begin{scope}[shift={(vertex4b)}]
        \path[fill=gold!14,draw=gold,line width=.7pt,line join=round]
            (90:16pt) \foreach \a in {90,162,234,306,378}
            { -- ({\a+36}:11pt) -- ({\a+72}:16pt) }
            -- cycle;
        \node[text=gold!48!black,font=\scriptsize]
            at (0,0) {$\langle H_u\rangle$};
    \end{scope}

\end{scope}
\end{tikzpicture}
  \caption{Diagrammatic representation of the Type II Seesaw contribution $m_{\nu u}$ to $m_\nu$ from $H_\nu$ exchange \textit{(left)} and the Double Type II Seesaw contribution $m_{\nu e}$ from $H_\nu$ and $H_e$ exchange \textit{(right)}. The impact of closing the possible $\sigma_{\ell}$ loop is discussed in the main text.}
  \label{fig:Tree}
\end{figure}

We undertook a numerical calculation involving the full network of reaction equations from App.~\ref{sec:Boltz} to find  the benchmark point on the right of Tab.~\ref{tab:BMs}. In this section we provide some further analytical insights.

In order to enhance the instanton-induced $m_b$ and the dimension-six coupling $G_6$ we have to rely on tuning the neutrino mass. 
We consider the Type II Seesaw mass to arise from the tuning of the  direct $H_\nu$-mediated Type II Seesaw piece $m_{\nu u}$ and the contribution $m_{\nu e}$ from the Double Type II Seesaw \cite{Gu:2009hu,Gu:2019ogb} \enquote{Christmas tree} diagram mediated by both $H_{\nu}$ and $H_e$ shown in Fig.~\ref{fig:Tree}
\begin{align}
    m_\nu ^\text{T2} = m_{\nu u} + m_{\nu e}.
\end{align}
For simplicity we assume that the $\kappa_{\nu d}$ and $\kappa_{ed}$ couplings are subleading. Our numerical example in the right column of Tab.~\ref{tab:BMs} has $m_{\nu e}\simeq -m_{\nu u}\simeq \SI{0.76}{\giga\electronvolt}$, which requires a fine-tuning of $\mathcal{O}(10^{-5})$ to obtain $m_\nu^\text{T2}\simeq -\SI{8.6}{\kilo\electronvolt}$. Furthermore, we have an instanton-induced mass of $m_\nu^\text{inst.}\simeq \SI{8.6}{\kilo\electronvolt}$, requiring another fine-tuning of $\mathcal{O}(10^{-5})$ between the perturbative and non-perturbative contributions to obtain $m_\nu^\text{T2}+m_\nu^\text{inst.}=\SI{0.05}{\electronvolt}$. We work in a single-generation approximation and assume sufficient alignment of the corresponding mass matrices in flavor space for these cancellations to be possible in the three-generation theory.

The two diagrams in Fig.~\ref{fig:Tree} are themselves related by radiative corrections. Contracting a pair of conjugate $\sigma_\ell$ fields in the diagram on the right generates a logarithmically divergent contribution to $\kappa_{u\nu}$ of order $\kappa_{\nu e}\kappa_{ue}^*/(16\pi^2)$. For our benchmarks the resulting contribution is loop suppressed relative to $m_{\nu e}$, though it can greatly exceed even the residual Type II Seesaw mass in the tuned scenario. We understand the above cancellations to hold between renormalized contributions.

These cancellations do not upset the minimum of the lepto-axion potential at $\theta_b=0$. Recall that it is $m_{\nu e}$, rather than the sum $m_\nu^\text{T2}$, which enters the dominant one-loop diagram in Fig.~\ref{fig:inst}, so that
\begin{align}
    V_b(\theta_b) \propto -\text{Re}\left[m_{\nu e} \left(m_\nu^\text{inst.}\right)^* e^{-2i\theta_b}\right].
\end{align}
Thus the lepto-axion dynamically aligns the instanton contribution with $m_{\nu e}$, while leaving us free to choose $m_{\nu u}$ with the opposite sign and a slightly larger magnitude.

In this scenario both the lepto-axion source term and the reaction producing right-handed neutrinos come from the dimension-six  operator in Eq.~\eqref{eq:phases1} and if it reaches equilibrium the chemical potentials satisfy
\begin{align}\label{eq:DWO-source}
        2\mu_l + \mu_{\overline{\nu}} + \mu_{\overline{e}} + 2 \dot{\theta}_b =0.
\end{align}
Spontaneous leptogenesis from biased scattering via the dimension-five Weinberg operator for Majorana neutrinos  \cite{Weinberg:1979sa} has been thoroughly investigated in Refs.~\cite{Kusenko:2014lra,Kusenko:2014uta,Ibe:2015nfa,Yang:2015ida,Domcke:2020kcp,Co:2020jtv,Barnes:2022ren,Kuckenberg:2026oax}, whereas to the best of our knowledge the dimension-five equivalent for Dirac neutrinos has only been studied in Ref.~\cite{Berbig:2023uzs}.

For simplicity we take the leptons to have generation-independent chemical potentials. 
\begin{itemize}
\item The neutrino Yukawa interaction has the following rate 
\begin{align}
    \Gamma_\nu = \kappa_\nu  \est{\sqrt{2}m_\nu^\text{T2}}{v_u}^2 T,
\end{align}
where in analogy to the charged-lepton rate we took  $\kappa_\nu=\kappa_\tau=1.7\times 10^{-3}$ to account for the weak gauge boson participating in the interaction \cite{Garbrecht:2014kda}. Following the prescription of Ref.~\cite{Domcke:2020kcp} we have to multiply $\Gamma_\nu$ by the factor $c_\nu = 6\times 9/4$ taking into account the internal degrees of freedom of the participating fields and the fact that $H_u$ couples to three generations when comparing to the Hubble rate. We find that the neutrinos come  into chemical equilibrium at the temperature
\begin{align}
T_\nu^\text{in}\simeq \SI{40}{\giga\electronvolt} \est{\left|m_\nu^\text{T2}\right|}{\SI{8.6}{\kilo\electronvolt}}^2 \est{v_\text{EW}}{v_u}^2.
\end{align}
Even with the larger $m_\nu^\text{T2}$ this temperature is too small to be relevant for our high-scale scenario. Strictly speaking the above temperature is already below the range of validity of our estimate involving relativistic electroweak gauge bosons and $H_u$, but the conclusion remains the same.
\item The rate due to the dimension-six four-fermion operator in Eq.~\eqref{eq:phases1} (see also Fig.~\ref{fig:DWO6}) reads
\begin{align}\label{eq:DWO}
    \Gamma_{6} \simeq 0.2786\; G_6^2 T^5.
\end{align}
With the prescription of Ref.~\cite{Domcke:2020kcp} we have to multiply $\Gamma_{6}$ by the factor $c_6 = 6\times 4/3$ taking into account the internal degrees of freedom of the participating fields and the fact that three generations participate. Unlike the sphalerons, this effective interaction decouples gradually and we find the freeze-out temperature of 
\begin{align}
    T_{6}^\text{FO} \simeq \SI{2.9e13}{\giga\electronvolt} \est{\SI{0.76}{\giga\electronvolt}}{m_{\nu e}}^\frac{2}{3} \est{v_e}{\SI{0.9}{\giga\electronvolt}}^\frac{4}{3}  \est{M_{H_e}}{\SI{8.23e14}{\giga\electronvolt}}^\frac{4}{3} \est{g_\rho(T_6^\text{FO})}{113}^\frac{1}{6},
\end{align}
where we assumed decoupling to happen after flavor breaking (see below), hence the chosen value of $g_\rho(T_6^\text{FO})$. 
\end{itemize}

Motivated by the benchmark in the right column of Tab.~\ref{tab:BMs}, we consider the regime in which the dimension-six interaction drops out of equilibrium shortly after the lepton flavor sphalerons decouple,
\begin{align}
  T_{6}^\text{FO} \lesssim  v_3\lesssim   T_\text{RH} ,
\end{align}
with a reheating  temperature around $\SI{e13}{\giga\electronvolt}$ so that initially only the top Yukawa and QCD sphaleron equilibrate. 
Neglecting the asymmetry generated prior to flavor breaking and the slow charged-lepton Yukawa interaction, the dimension-six operator generates equal chemical potentials for $l$, $\bar e$ and $\bar\nu$, as can be seen from the Boltzmann equations in App.~\ref{sec:Boltz}. The evolution equation for the right-handed neutrino asymmetry then reduces to  
\begin{align}
    \frac{\text{d}}{\text{d}t} \frac{ \mu_{\overline{\nu}}}{T} = - 2\Gamma_6 \left(\frac{2\mu_l + \mu_{\overline{\nu}} +\mu_{\overline{e}} + 2\dot{\theta_b}}{T}\right) \simeq - 4 \Gamma_6 \frac{\dot{\theta}_b}{T},
\end{align}
where in the last step we neglected washout, an increasingly good approximation as the Universe cools.
Interestingly, appreciable asymmetry production continues even after the dimension-six interaction drops out of equilibrium. While the rate relative to Hubble decreases as $\Gamma_6/H\propto T^3$, the lepto-axion is picking up speed. During slow roll in radiation domination we have $\dot{\theta}_b/T\simeq -m_b^2\theta_b/(5HT)\propto T^{-3}$. Consequently the asymmetry produced per Hubble time is approximately constant until the onset of oscillations, giving a logarithmic enhancement (see Ref.~\cite{Barnes:2022ren} for a similar scaling),
\begin{align}
    \frac{\mu_{\overline{\nu}}}{T} \simeq   -\int_{v_3}^{T_\text{osc.}} \frac{\text{d}T}{T} \frac{4\Gamma_6 m_b^2 \theta_\text{RH}}{5 H^2 T} =  \frac{4\Gamma_6 m_b^2 \theta_\text{RH}}{5 H^2 T}\Big|_{T=v_3} \log\left(\frac{v_3}{T_\text{osc.}^\text{RD}}\right).
\end{align}
Here we integrated from the decoupling temperature of the flavor  sphalerons $v_3$ until the onset of oscillations at $T_\text{osc.}^\text{RD}$, because $\dot{\theta}_b/T\sim\sqrt{T}$ for a rapidly oscillating lepto-axion so that the source term $\Gamma_6 \dot{\theta_b}/(H T)\sim T^\frac{7}{2}$ decreases with temperature, which shows why production is suppressed after the transition to the oscillatory regime. From these relations the total baryon asymmetry can then be determined to be 
\begin{align}
    Y_B \simeq  -D \times \frac{28}{79} \times \frac{45}{4\pi^2 g_s(T)} \times \frac{4\Gamma_6 m_b^2 \theta_\text{RH}}{5 H^2 T}\Big|_{T=v_3} \log\left(\frac{v_3}{T_\text{osc.}^\text{RD}}\right),
\end{align}
and our parametric estimates read
\begin{align}
    Y_B &\simeq 6\times 10^{-11} \est{D}{0.31} \est{G_6}{\SI{5e-30}{\per\giga\electronvolt\squared}}^2 \est{m_b}{\SI{717}{\peta\electronvolt}}^2 \est{\theta_\text{RH}}{-0.04},\\
    G_6 &\simeq \SI{5e-30}{\per\giga\electronvolt\squared} \est{m_\nu^{\nu e}}{\SI{0.76}{\giga\electronvolt}} \est{\SI{0.9}{\giga\electronvolt}}{v_e}^2 \est{\SI{8.23e14}{\giga\electronvolt}}{M_{H_e}}^2,\\
    D& \simeq \left[1+ 2.245 \estsq{\SI{717}{\peta\electronvolt}}{m_b} \est{f_b}{\SI{9.45e14}{\giga\electronvolt}}\est{Y_b^\text{therm.}+Y_b^\text{cond.}}{(1.76+2.01)\times 10^{-6}}\right]^{-1},
\end{align}
where the expression in the last line evaluates to $D\simeq 0.31$. Such a small amount of entropy  released at  $T_\text{dec.}^b\simeq \SI{1.6}{\tera\electronvolt}$ can bring the right-handed neutrino dark radiation abundance from Sec.~\ref{sec:nuDR} down to $\Delta N_\text{eff}\simeq 0.03$, which is in agreement with all current limits and will be tested by future CMB surveys.

Here the discrepancy between our estimate and the observed $Y_B=8.76\times 10^{-11}$ comes from the analytic expression for $G_6$, where we displayed only the leading parametric dependence in the weak mixing regime (see Eq.~\eqref{eq:G6}), which by itself would amount to $\SI{5e-30}{\per\giga\electronvolt\squared}$, and the correct numerical magnitude of $\SI{6e-30}{\per\giga\electronvolt\squared}$ that reproduces $Y_B$ takes the non-negligible $H_e-H_\nu$ mixing into account. 
Our estimate for the instanton-induced lepto-axion mass reads
\begin{align}
    m_b \simeq \SI{649}{\peta\electronvolt} &\times \estsq{m_{\nu e}}{\SI{0.76}{\giga\electronvolt}} \estsq{m_{\nu}^\text{inst.}}{\SI{8.6}{\kilo\electronvolt}} \est{\SI{0.9}{\giga\electronvolt}}{v_e} \est{\SI{8.23e14}{\giga\electronvolt}}{M_{H_e}}\\ &\times \est{v_3}{\SI{3.15e13}{\giga\electronvolt}}^3 \est{\SI{9.45e14}{\giga\electronvolt}}{f_b}\nonumber,
\end{align}
where the difference to  the required value of 717 PeV can again be understood from the $H_e-H_\nu$ mixing that we neglected in the above expression (see Eq.~\eqref{eq:Ce}). We include this effect in the numerical calculation. Note that for a tuned neutrino mass there exist more loop diagrams compared to the one in Fig.~\ref{fig:inst} with $H_u$ running in the loop, but their contributions are subleading 
\begin{align}
    \frac{\Delta m_b^2}{m_b^2} \simeq \frac{85}{1152\pi^2}
    \begin{cases}
        \frac{2 \kappa_{ue} \kappa_{u \nu}}{\kappa_{\nu e}} \frac{f_a^2}{v_3^2}\\
        \frac{\kappa_{ue}^2 f_a^2 f_b^2}{M_{H_e}^2 v_3^2}\\
        \frac{\kappa_{u \nu}^2 f_a^2 f_b^2}{M_{H_\nu}^2 v_3^2}
    \end{cases} 
     \simeq 
    \begin{cases}
        3 \times 10^{-4}\quad & \text{for}\quad H_\nu-H_u-H_e,\\
        3\times 10^{-4}\quad & \text{for}\quad   H_\nu-H_e-H_u-H_e,\\
        5\times 10^{-5}\quad & \text{for}\quad H_\nu-H_u-H_\nu-H_e,
    \end{cases}
\end{align}
where we used the benchmark points from Tab.~\ref{tab:BMs} and the suppression can be understood from $|\kappa_{u e}|, \kappa_{u \nu}\ll |\kappa_{\nu e}|$.

\begin{figure}[t!]
    \centering
    \includegraphics[width=\linewidth]{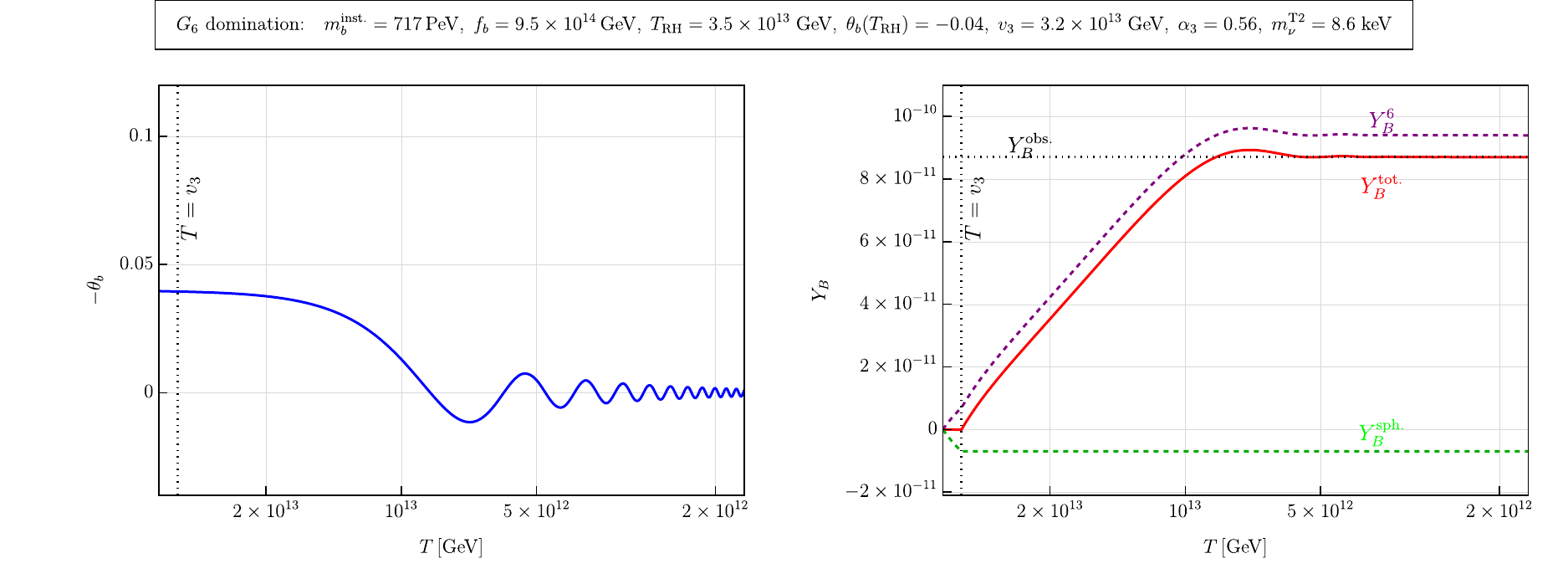}
    \caption{Numerical result for the evolution of the lepto-axion field \textit{(left)} and the evolution of the baryon asymmetry produced predominantly from the $G_6$ operator \textit{(right)}.}
    \label{fig:6}
\end{figure}

In Fig.~\ref{fig:6} we depict the numerical evolution of the lepto-axion condensate and the baryon asymmetry. 
As anticipated, appreciable asymmetry production continues after the dimension-six interaction drops out of equilibrium. The asymmetry grows as the lepto-axion rolls through the minimum of its potential and reaches a maximum around $\SI{7e12}{\giga\electronvolt}$, near the first turning point of the oscillation. The subsequent reversal of the lepto-axion motion partially undoes the asymmetry generated during the first swing. Further oscillations have progressively less effect as both the oscillation amplitude and the scattering rate decrease.
Consequently the asymmetry decreases somewhat again before it freezes at the observed value of $Y_B$ since the absolute value of the lepto-axion velocity in the oscillatory regime decreases with temperature. We also show the small contribution produced from the chain involving the $\text{SU}(3)_H$ sphalerons, which decouples quickly after reheating and has the opposite sign to the asymmetry produced from $G_6$ (see Eq.~\eqref{eq:sign}). The numerical values of all relevant quantities for our benchmark point can be found in the right column of Tab.~\ref{tab:BMs}.

As in the previous scenario the need for a rather large $m_b$ can be partially understood by the entropy release  and $m_b/H$ needed for the rolling, but there exists another scenario-specific reason here: Throughout we take the heavy Higgses to be absent from the thermal bath which requires $M_{H_{e,\nu}}\gg T_\text{RH}$. However, increasing the heavy Higgs masses suppresses $G_6$ and hence the efficiency of asymmetry production. Conversely, enhancing $G_6$ through a larger $m_{\nu e}$ also enhances the instanton-induced lepto-axion mass. We leave an in-depth discussion of the whole parameter space including a later decoupling of the rate from the dimension-six operator and the possibility of a somewhat lighter lepto-axion for future work.

\subsection{Kicked QCD misalignment from baryogenesis}\label{sec:kick}
Could the motion of the lepto-axion also affect the abundance of QCD axion dark matter? At the temperatures relevant for leptogenesis the QCD topological susceptibility is negligible and the QCD axion would ordinarily remain at its initial misalignment angle. However, integrating out the heavy Higgs doublets generates effective Yukawa interactions involving both axions,
\begin{align}
         \frac{m_{\nu}^\text{T2}}{v_u}\; e^{i\frac{a}{f_a}-i\frac{b}{f_b}} \;l H_u \overline{\nu} +  \frac{m_e}{v_u}\; e^{-i\frac{a}{f_a}-i\frac{b}{f_b}} \;l H_u^\dagger \overline{e} + \frac{m_d}{v_u} e^{-2 i \frac{a}{f_a}} \; q H_u^\dagger \overline{d}.
\end{align}
Since the neutrino Yukawa interaction will be too slow even for the larger $m_\nu ^\text{T2}$ in the fine-tuned scenario of Sec.~\ref{sec:DWO}, and the down-type quark Yukawa does not involve the lepto-axion, only the charged-lepton interaction will act as a source term 
\begin{align}
        &\ddot{\theta}_a + 3 H \dot{\theta}_a  =
    -3\Gamma_\tau \frac{T^3}{f_a^2}  \left(\frac{\mu_l -\mu_{H_u}+\mu_{\overline{e}}+\dot{\theta}_b}{T}\right).
\end{align}

Thus the coherent motion of the lepto-axion can drive both fermionic asymmetry production and the motion of the QCD axion, similar to the \enquote{kicked misalignment} scenario of Ref.~\cite{Alonso:2020com} (see also Ref.~\cite{Berbig:2024aee}). This can lead to a post-inflationary displacement whose magnitude we estimate in this section. For our numerical benchmark parameters in Tab.~\ref{tab:BMs} we can again use the fact that the $\tau$ Yukawa is slow, so that 
\begin{align}
    \ddot{\theta}_a + 3 H \dot{\theta}_a \simeq 3 H \dot{\theta}_a \simeq - \frac{3\Gamma_\tau T^2}{f_a^2} \dot{\theta}_b,
\end{align}
where we used the slow-roll approximation for the QCD axion in the first equality. By integrating this relation we obtain
\begin{align}
    \Delta \theta_a \simeq -\kappa_\tau \est{\sqrt{2}m_\tau}{v_u}^2 \frac{3 \sqrt{5}}{2\pi^\frac{3}{2} \sqrt{g_\rho(T_\text{osc.}^\text{RD})}} \times \frac{T_\text{osc.}^\text{RD} M_\text{Pl.} }{f_a^2} \Delta \theta_b^\text{eff.},
\end{align}
where we defined the effective temperature weighted displacement 
\begin{align}
    \Delta \theta_b^\text{eff.} \equiv \int_{\theta_\text{RH}}^{\theta_f} \text{d}\theta_b \frac{T}{T_\text{osc.}^\text{RD}},
\end{align}
since most of the lepto-axion field excursion typically happens before the onset of its oscillations at $T_\text{osc.}^\text{RD}$ defined in Eq.~\eqref{eq:ToscRD}.
For our order-of-magnitude estimate we take $\Delta \theta_b^\text{eff.} \simeq -\theta_\text{RH}$ and find 
\begin{align}
    \Delta \theta_a \simeq 
    \begin{cases}
        10^{-12} \estsq{m_b}{\SI{153}{\peta\electronvolt}} \est{\SI{2.4e17}{\giga\electronvolt}}{f_a}^2 \est{\theta_\text{RH}}{0.1}\quad& \text{SU}(3)_H\;\text{sph. dom.},\\
        -9\times 10^{-13} \estsq{m_b}{\SI{717}{\peta\electronvolt}} \est{\SI{2.4e17}{\giga\electronvolt}}{f_a}^2 \est{\theta_\text{RH}}{-0.04}\quad& G_6\;\text{dom.}\\
    \end{cases}
\end{align}
The relic abundance for a QCD axion with a time-dependent mass due to the temperature-dependent topological susceptibility of QCD in the harmonic regime can be parameterized as \cite{GrillidiCortona:2015jxo,Borsanyi:2016ksw}
\begin{align}\label{eq:Omegaa}
    \frac{\rho_a}{s} \simeq \SI{0.44}{\electronvolt} \times \est{N_\text{DW}^a}{6}^{0.835} \est{f_a}{\SI{2.4e17}{\giga\electronvolt}}^{1.165} \est{\theta_{a,i}+\Delta \theta_a}{3.2\times 10^{-4}}^2,
\end{align}
where we do \textit{not} absorb the color-anomaly factor of 6 for the DFSZ model into the definition of the decay constant $f_a$. For our two benchmark points from Tab.~\ref{tab:BMs} with the reference value of $f_a=\SI{2.4e17}{\giga\electronvolt}$, which is allowed by  the isocurvature constraints from Eq.~\eqref{eq:faIso} in the next section, we obtain the observed relic abundance for $\theta_{a,i}=3.2\times 10^{-4}$. 
It is evident that the displacement due to the lepto-axion source is completely negligible for the relic abundance since $| \Delta \theta_a| \ll \theta_{a,i}$.
The corresponding QCD axion mass is 
\begin{align}
    m_a \simeq \SI{1.4e-10}{\electronvolt} \;\est{\SI{2.4e17}{\giga\electronvolt}}{f_a}.
\end{align}

\subsection{Total isocurvature}
Both axions acquire fluctuations during inflation, which can subsequently give rise to isocurvature perturbations. Neglecting the small kinetic mixing between them, we take their primordial fluctuations to be uncorrelated and add their respective contributions to the isocurvature power spectrum,
\begin{align}
    \mathcal{P}_\text{tot}(k) = \mathcal{P}_b(k) + \mathcal{P}_a.
\end{align}
Fluctuations of the lepto-axion affect both the baryon asymmetry \cite{Turner:1988sq} and, through the kick discussed in Sec.~\ref{sec:kick}, the QCD axion relic abundance. Since these two contributions originate from the same fluctuation, they must be added coherently,
\begin{align}
    \mathcal{P}_b(k) = \left(\frac{2}{\theta_{a,i}+\Delta \theta_a} \frac{\text{d} \Delta\theta_a}{\text{d}\theta_{60}}    +\frac{\Omega_B}{\Omega_\text{DM} Y_B} \frac{\text{d}Y_B}{\text{d}\theta_{60}}\right)^2\est{H_I}{2\pi f_b}^2 S(k).
\end{align}
Here we took  $h^2 \Omega_B = 0.0224$ and $h^2 \Omega_\text{DM} = 0.12$  \cite{Planck:2018vyg}. Since the kick of the QCD axion angle is $\Delta \theta_a \ll\theta_{a,i}$ we can safely neglect the first term and focus on the baryonic piece. The fluctuating angle $\theta_{60}$ is in general different from the angle for baryogenesis due to the inflationary slow roll to $\theta_\text{RH}$ in Eqs.~\eqref{eq:roll1}--\eqref{eq:roll2}. This gives rise to the following total derivative \cite{DeSimone:2016ofp}
\begin{align}
   \frac{1}{Y_B}\frac{\text{d}Y_B}{\text{d}\theta_{60}} \equiv  \frac{1}{Y_B}\left(\frac{\partial Y_B}{\partial \theta_\text{RH}} \frac{\text{d}\theta_
    \text{RH}}{\text{d}\theta_{60}} +  \frac{\partial Y_B}{\partial \dot{\theta}_\text{RH}} \frac{\text{d}\dot{\theta}_
    \text{RH}}{\text{d}\theta_{60}}\right),
\end{align}
where the $\theta_\text{RH}$ dependence arises from $D\times Y_B^i$ because the dilution factor $D$ also depends on $\theta_\text{RH}$ via the condensate yield in Eq.~\eqref{eq:Ybcond}. We evaluate this quantity numerically.
The non-negligible mass of the lepto-axion during inflation also gives rise to a blue tilt in its isocurvature spectrum. Approximating the potential as quadratic and the inflationary Hubble rate as constant, we encode the scale dependence in the function \cite{Chung:2015pga}
\begin{align}
    S(k) \equiv \frac{2^{2\nu_b-1}\Gamma(\nu_b)^2}{\pi} \est{k}{k_*}^{3-2\nu_b} \quad \text{where} \quad \nu_b= \sqrt{\frac{9}{4}-\frac{m_b^2}{H_I^2}}.
\end{align}
We find that the lepto-axion power spectrum is suppressed  compared to the observational limit in Eq.~\eqref{eq:isocDM} 
\begin{align}
       \mathcal{P}_b(k_*)  \simeq S(k_*) 
       \begin{cases}
       4\times 10^{-13}
       \est{ \frac{1}{Y_B}\frac{\text{d}Y_B}{\text{d}\theta_{60}}}{4.45}^2
       \est{H_I}{\SI{8.7e8}{\giga\electronvolt}}^2 \est{\SI{1.8e14}{\giga\electronvolt}}{f_b}^2 
         \; &\text{for}\;\text{SU}(3)_H\;\text{sph.},\\
        1.3\times 10^{-15}
       \est{ \frac{1}{Y_B}\frac{\text{d}Y_B}{\text{d}\theta_{60}}}{-0.58}^2
       \est{H_I}{\SI{2e9}{\giga\electronvolt}}^2 \est{\SI{9.5e14}{\giga\electronvolt}}{f_b}^2 \; &\text{for}\; G_6.
      \end{cases}
\end{align}
The QCD axion piece is approximately scale invariant due to the vanishing mass of the QCD axion during inflation
\begin{align}
    \mathcal{P}_a = \est{2}{\theta_{a,i}+\Delta \theta_a}^2 \est{H_I}{2\pi f_a}^2,
\end{align}
and for our benchmarks we have $\Delta \theta_a \ll\theta_{a,i}$. Since the lepto-axion perturbations are far below the CMB limit we can use the isocurvature constraint to estimate the required $f_a$ for QCD axion dark matter from Eq.~\eqref{eq:Omegaa} by  using  the inflationary Hubble rates for  our two benchmarks in Tab.~\ref{tab:BMs}
\begin{align}\label{eq:faIso}
    f_a \gtrsim
    \begin{cases}
        \SI{2.6e16}{\giga\electronvolt}
        \est{H_I}{\SI{8.7e8}{\giga\electronvolt}}^{2.395}
        \quad &\text{for}\quad \text{SU}(3)_H\;\text{sph. domination},\\
        \SI{1.9e17}{\giga\electronvolt}
        \est{H_I}{\SI{2e9}{\giga\electronvolt}}^{2.395}
        \quad &\text{for}\quad G_6\;\text{domination}.
    \end{cases}
\end{align}
For our common choice of $f_a=\SI{2.4e17}{\giga\electronvolt}$ we obtain isocurvature fractions of approximately $\beta_\text{iso}=0.006$ and $0.03$ for the scenarios dominated by sphalerons and by the dimension-six operator, respectively, both consistent with current constraints. Interestingly, despite the sensitivity of leptogenesis to the initial conditions of the lepto-axion, it is the ordinary QCD axion that dominates the isocurvature signal in both examples. In the latter case the signal is already close to the present observational limit.

\section{Conclusion}

We began by asking how interested we should be in a contribution to the neutrino mass a million times too small to explain it. In one of our examples this is just how much the lepton flavor instantons contribute. We could dispense with them and recover precisely the same neutrino mass by a very small change in a Yukawa coupling. But we would have lost the potential for the lepto-axion, and with it our explanation for all of the dark matter.

The charged leptons have played two rather different roles in this story. Extending the symmetry to the right-handed electron, muon and tau gives us an electromagnetic anomaly and with it a coupling to photons unsuppressed by the smallness of the neutrino mass. The charged leptons are also indispensable in generating the lepto-axion potential. Together with the Type II Seesaw their Yukawa interactions allow us to saturate the lepton flavor instanton zero modes even before electroweak symmetry breaking. We have thus recovered two of the more appealing properties of the QCD axion without ever having had a strong CP problem to solve in the lepton sector.

Having given the quarks and leptons a Peccei--Quinn symmetry apiece we might have expected to be able to identify the two axions independently. But the two sets of Higgses have between them only one neutral Goldstone boson to give to the $Z$. Removing it generically leaves the QCD axion and the lepto-axion kinetically mixed in the basis in which each couples to its own instanton density. We have taken the occasion to give a pedagogical account of how to construct the field space of a multi-axion effective theory from that of a UV model. Given a displacement of the axion, how do the phases of the original scalars change? Conversely, given the phases of the original scalars, what is the value of the axion? For a single axion essentially the same formula answers both questions. For several kinetically mixed axions we need to distinguish a basis of vectors from its dual basis of covectors.

For the QCD axion the decay constant fixes the mass. Even holding fixed $f_b$ and both contributions to the neutrino mass we can vary the lepto-axion mass by varying the scale of lepton flavor breaking. The same choice can determine what dominates the energy density of the Universe when the lepto-axion begins to oscillate. In breaking $SU(3)_H$ to $U(1)_{L_\mu-L_\tau}$ we can produce enough magnetic monopoles of lepton flavor to bring about an early period of matter domination. The subsequent breaking of $U(1)_{L_\mu-L_\tau}$ confines the monopoles, and the entropy released in their annihilation allows a lepto-axion as heavy as $100\,\mathrm{keV}$ to constitute the dark matter.

There is a curious impediment to reheating the Universe by annihilating the monopoles. We rely on the breaking of $U(1)_{L_\mu-L_\tau}$ to confine their magnetic flux into strings and so bring them together. If we are at all efficient at this we threaten to restore the symmetry. The expansion of the Universe then determines how many monopoles we can afford to annihilate. We find that the Universe can pass approximately isothermally from matter domination to radiation domination. The comoving entropy then grows as the cube of the scale factor, diluting the lepto-axion abundance. We might look for a similar epoch whenever a phase transition allows an abundant relic to decay or annihilate and the energy released would suffice to reverse the transition.

We have been rather more demanding of the lepto-axion in asking that it account for the baryon asymmetry. We need its motion to separate lepton number between the right-handed neutrinos and the Standard Model, where the electroweak sphalerons can act on it. In our first example of spontaneous Dirac leptogenesis the rolling lepto-axion biases the $\tau$ Yukawa interaction and the lepton flavor sphalerons rapidly communicate the resulting asymmetry to the right-handed neutrinos. The difficulty is to get the lepto-axion moving appreciably before we break $SU(3)_H$ and lose the sphalerons. For this purpose we have allowed an additional source of explicit LPQ breaking.

The four-fermion interaction from heavy Higgs exchange can continue to transfer lepton number long after the lepton flavor sphalerons have shut off. Here we can use the instanton potential alone. Indeed, increasing the mixing of $H_\nu$ and $H_e$ to speed up the scattering also enhances the potential, since the same four-fermion interaction saturates the fermion zero modes of the instanton. Unfortunately we know a third use for this Higgs mixing. In our example it gives a contribution to the neutrino mass of order a GeV. We cancel this against a second Seesaw contribution and the remainder against the instanton contribution. Whereas in our dark matter example the instantons accounted for one millionth of the neutrino mass, here they give us some hundred thousand times too much.

In both examples all three right-handed neutrinos were in thermal equilibrium. Their perturbative gauge interactions can be very efficient at producing pairs while leaving the asymmetry intact. The pairs do contribute to the radiation density. Fortunately the lepto-axion itself lives long enough to heat the Standard Model plasma preferentially after the right-handed neutrinos decouple, leaving us with $\Delta N_{\rm eff}\simeq 0.03$--$0.05$. In the dark matter example with monopole domination we have an interesting variation on this theme. By the time the monopoles annihilate only the right-handed electron neutrino has decoupled. Thus despite having thermalized all three right-handed neutrinos, we are left with an appreciable contribution to dark radiation from only two of them.

We have made rather good use of the gauge theory of lepton flavor. We have employed its instantons to give mass to the neutrinos and the lepto-axion, its sphalerons to do leptogenesis and its monopoles to reheat the Universe. All this from gauging a symmetry which the Standard Model leptons, supplemented by three right-handed neutrinos, would have enjoyed had we forgotten their Yukawa couplings.

Ordinarily we look for evidence of the breaking of a flavor symmetry in the masses and mixings of the fermions. It is an intriguing possibility that we might also find it in the composition of the Universe.

\section*{Acknowledgements}

The work of SK has been partially supported by the National Science Foundation under grant PHY2412701. 
SK thanks the Instituto de Física Corpuscular (IFIC) and the University of Valencia for their hospitality during the completion of this work.
MB is supported by the Generalitat Valenciana APOSTD/2025 Grant No. CIAPOS/2024/148. In the later stages of this project we made use of the thinking machines ChatGPT and Claude in scrutinizing the phenomenology of the model, improving numerical calculations, exploring the literature, and editing the manuscript. We take full responsibility for the contents of this paper.

\appendix

\section{Network of Boltzmann Equations and pNGB Equations of Motion}\label{sec:Boltz}
We follow Ref.~\cite{Domcke:2020kcp} to obtain the Boltzmann equations governing the evolution of the chemical potentials. We take generation-independent chemical potentials for the leptons, while keeping track of the individual quark generations. The charged-lepton Yukawa rate $\Gamma_\tau$ is defined per generation in the flavor-symmetric phase, whereas $\Gamma_6$ includes the sum over participating flavors. We work in the field basis of Eq.~\eqref{eq:phases1}, in which the axion velocities enter the Yukawa and dimension-six interactions. We obtain:
\begin{align}
\frac{d}{d\ln(T)}\frac{\mu_l}{T}
&=
\frac{2\Gamma_3}{H}A_3
+\frac{3\Gamma_\tau}{H}A_\tau
+\frac{2\Gamma_6}{H}A_6
+\frac{3\Gamma_{\rm WS}}{H}A_{\rm WS},
\\
\frac{d}{d\ln(T)}\frac{\mu_{\bar e}}{T}
&=
\frac{2\Gamma_3}{H}A_3
+\frac{6\Gamma_\tau}{H}A_\tau
+\frac{2\Gamma_6}{H}A_6,
\\
\frac{d}{d\ln(T)}\frac{\mu_{\bar\nu}}{T}
&=
\frac{2\Gamma_3}{H}A_3
+\frac{2\Gamma_6}{H}A_6,
\\
\frac{d}{d\ln(T)}\frac{\mu_{q_i}}{T}
&=
\frac{2\Gamma_{\rm SS}}{H}A_{\rm SS}
+\frac{3\Gamma_{\rm WS}}{H}A_{\rm WS}
+\frac{\Gamma_{u_i}}{H}A_{u_i}
+\frac{\Gamma_{d_i}}{H}A_{d_i},
\\
\frac{d}{d\ln(T)}\frac{\mu_{\bar u_i}}{T}
&=
\frac{2\Gamma_{\rm SS}}{H}A_{\rm SS}
+\frac{2\Gamma_{u_i}}{H}A_{u_i},
\\
\frac{d}{d\ln(T)}\frac{\mu_{\bar d_i}}{T}
&=
\frac{2\Gamma_{\rm SS}}{H}A_{\rm SS}
+\frac{2\Gamma_{d_i}}{H}A_{d_i},
\\
\frac{d}{d\ln(T)}\frac{\mu_{H_u}}{T}
&=
-\frac{9\Gamma_\tau}{2H}A_\tau
+\frac{3}{2H}\sum_{i=1}^{3}
\left[
\Gamma_{u_i}A_{u_i}
-\Gamma_{d_i}A_{d_i}
\right],
\end{align}
in terms of
\begin{align}
A_\tau
&\equiv
\frac{\mu_l+\mu_{\bar e}-\mu_{H_u}
+\dot{\theta}_b+\dot{\theta}_a}{T},
\\
A_3
&\equiv
\frac{2\mu_l+\mu_{\bar\nu}+\mu_{\bar e}}{T},
\\
A_6
&\equiv
\frac{2\mu_l+\mu_{\bar\nu}+\mu_{\bar e}
+2\dot{\theta}_b}{T},
\\
A_{\rm WS}
&\equiv
\frac{3\sum_{i=1}^{3}\mu_{q_i}+3\mu_l}{T},
\\
A_{\rm SS}
&\equiv
\frac{\sum_{i=1}^{3}
(2\mu_{q_i}+\mu_{\bar u_i}+\mu_{\bar d_i})}{T},
\\
A_{u_i}
&\equiv
\frac{\mu_{q_i}+\mu_{\bar u_i}+\mu_{H_u}}{T},
\\
A_{d_i}
&\equiv
\frac{\mu_{q_i}+\mu_{\bar d_i}-\mu_{H_u}
+2\dot{\theta}_a}{T}.
\end{align}

The equations for the conservation of $B-L$ and hypercharge read 
\begin{align}
\mu_{B-L}
&=
\sum_{i=1}^{3}
\left(
2\mu_{q_i}-\mu_{\bar u_i}-\mu_{\bar d_i}
\right)
-3\left(
2\mu_l-\mu_{\bar e}-\mu_{\bar\nu}
\right)=0,
\\
\mu_Y
&=
\sum_{i=1}^{3}
\left(
\mu_{q_i}-2\mu_{\bar u_i}+\mu_{\bar d_i}
\right)
-3\mu_l+3\mu_{\bar e}+2\mu_{H_u}=0.
\end{align}
The pNGB equations of motion are found to be 
\begin{align}
\ddot{\theta}_b
+3H\dot{\theta}_b
+\frac{m_b^2(T)}{N}\sin(N\theta_b)
&=
-\frac{T^3}{f_b^2}
\left[
3\Gamma_\tau A_\tau
+2\Gamma_6 A_6
\right],
\\
\ddot{\theta}_a
+3H\dot{\theta}_a
+\frac{m_a^2(T)}{6}\sin(6\theta_a)
&=
-\frac{T^3}{f_a^2}
\left[
3\Gamma_\tau A_\tau
+2\sum_{i=1}^{3}\Gamma_{d_i}A_{d_i}
\right].
\end{align}
Here $N=6$ for the explicit LPQ breaking scenario of Sec.~\ref{sec:SPh} and $N=2$ for the case with the $\text{SU(3)}_H$ instanton-induced potential in Sec.~\ref{sec:DWO}.

\bibliographystyle{JHEP}
\bibliography{./refs-leptoSphaleron}

\end{document}